\documentclass[aps,prl,reprint,twocolumn,superscriptaddress,nofootinbib,nobibnotes,floatfix,longbibliography]{revtex4-2}
\usepackage{amsmath,amssymb,graphicx}
\usepackage[hidelinks,unicode]{hyperref}
\newcommand{\topic}[1]{\par\indent\textit{#1---}\ignorespaces}

\begin{document}
\title{Kibble--Zurek Scaling at Phase Transitions That Preserve Multipartite Entanglement}
\author{Ximo Wang}
\affiliation{College of Physics and Electronic Engineering, Shanxi University, Taiyuan 030006, China}
\affiliation{Collaborative Innovation Center of Extreme Optics, Shanxi University, Taiyuan 030006, China}
\author{Xi Zhao}
\affiliation{Beijing Academy of Quantum Information Sciences, Beijing 100193, China}
\author{Yichi Zhang}
\email[Contact author: ]{zhangyichi@sxu.edu.cn}
\affiliation{College of Physics and Electronic Engineering, Shanxi University, Taiyuan 030006, China}
\affiliation{Collaborative Innovation Center of Extreme Optics, Shanxi University, Taiyuan 030006, China}
\begin{abstract}
In quantum error correction, logical information is encoded across qubits, and repeated syndrome measurements track errors over time. A quantum-disordered state can carry entanglement even when its spatial order has vanished. We ask which of these properties survive a driven transition in a spin array coupled to a common environment. We give a sufficient criterion for genuine multipartite entanglement throughout the evolution and certify entanglement along a twelve-spin trajectory with spin-density-wave, spin-glass and quantum-disordered correlations. For a linear exchange ramp, the difference between the quasistatic and driven responses of the parallel-pair count to dissipation scales with one less power of the ramp rate than the residual energy. Separate fits to the two observables for 48 and 96 spins give exponent differences close to one. After the full array loses genuine multipartite entanglement, states of depth four can contain a four-atom entangled group within one array or across both. Four-atom pulse simulations give return fidelities above 0.99997 for a Bell pair and four-qubit Greenberger--Horne--Zeilinger (GHZ) and cluster states after the short drive and recovery pulse.
\end{abstract}
\maketitle
\twocolumngrid
As a system approaches a continuous quantum phase transition, its relaxation time grows and correlations cease to follow the control parameter adiabatically. Kibble and Zurek related this loss of adiabaticity to a characteristic correlation length set by the driving rate~\cite{kibble1976,zurek1985}. Quantum simulators now resolve the resulting excitation energy in two dimensions, defect production in spin chains and superfluids, and populations across topological transitions~\cite{schmitt2022,chain2022,fermisuper2024,chernquench}. Zhang, Zhai and coworkers showed that Rydberg arrays retain near-critical scaling even through a rounded transition if the array size and symmetry-breaking perturbation are scaled with the rate~\cite{zhai2025}. Recent work treats tricritical dynamics, rapid driving and crossovers near the critical point~\cite{tricritical2025,fast2023,crossover2026}; subsequent domain coarsening, coherent oscillations and fluctuations also affect the measured correlations and excitation statistics~\cite{coarsening2025,thermalising2025,oscillations2022,largedeviation2023}. A coherent superposition of two distinct longitudinal spin configurations and the corresponding incoherent mixture give identical probabilities in that basis. As the correlation length changes, do all the spins still share entanglement?

In quantum computation and error correction, spatial correlations underpin encoded gates, nonlocal logical operators and resource states for measurement-based computation~\cite{BluvsteinLogical,PostlerUniversal,NeutralArchitecture,NeutralFaultMaterials,IqbalOrder,AndersenBraid,FibonacciBraid,HypergraphResources}. Repeated syndrome measurements track errors in time. Leakage and correlated noise can persist across successive rounds~\cite{KrinnerSurface,AcharyaScale,AcharyaThreshold,SivakRealtime,MiaoLeakage,PhononCorrelations}. In a spin glass, local spin orientations can remain correlated at long times. Temporal order and local conservation laws can also sustain local autocorrelations~\cite{cavityglass,replicaglass,localintegrability,floquetedges,rydbergtime,randomquench}. A quantum-disordered state can lack static spin order. Uncontrolled variations of the phase accumulated in different realizations lead to ensemble dephasing~\cite{ensembledephasing}. Experiments can image spin patterns and reconstruct entanglement in selected subsystems~\cite{chenxy,slidingsdw,frustrationhubbard,mixdstripes,KaramlouEntropy,JoshiHamiltonian}. States with identical spin populations can differ in their entanglement across the array interface. Certifying entanglement across all bipartitions requires sensitivity to coherence as spins exchange excitations with their environment.

We connect these measurements by counting parallel spin pairs in site-resolved measurements without conditioning on jump records. In an array of exchange-coupled dimers the mean count gives the loss of squared fidelity with the ideal state to first order in the dissipation rate. The reduction in the count response relative to its quasistatic value is proportional to the excess work divided by the ramp rate. This relation predicts that the count-response exponent is one lower than the residual-energy exponent and fixes the sign of the dynamical contribution to the entanglement witness. We fit the residual energy and the difference between quasistatic and driven count responses independently. We identify which atoms remain entangled after the full array loses genuine multipartite entanglement and calculate the fidelity with each input after a common recovery pulse.

\begin{figure}[!tbp]
\centering
\includegraphics[width=\columnwidth]{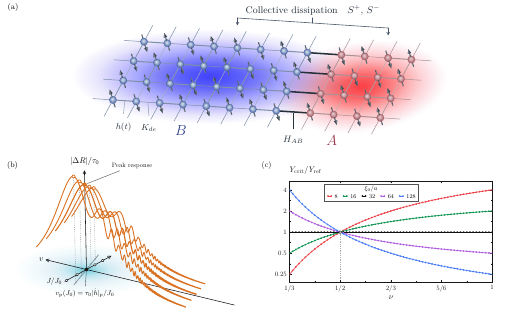}
\caption{Exchange-coupled spin arrays. \textbf{(a)} Interface bonds couple the smaller array $A$ to the larger array $B$. Each collective jump operator sums over the spins of both arrays. \textbf{(b)} Magnitude of the difference between driven and quasistatic count responses for eight spins calculated in the symmetry-reduced dimer basis for $J/J_0=0.8$--$1.2$. Circles mark maxima, the filled circle denotes $J_0$, and the gray line joins their projections. \textbf{(c)} Predicted singular part $Y_{\rm crit}=Y_{\rm sing}$ of the count-response difference versus $\nu$ for five fixed values of $\xi_0/a$, assuming that $\xi_0$ is proportional to the KZ freeze-out length $\hat\xi$. The reference $Y_{\rm ref}$ is $Y_{\rm sing}$ at $\xi_0/a=32$ for the same $\nu$.}
\label{fig:array}
\end{figure}

\topic{Model}
An open square lattice of spin-$1/2$ atoms comprises adjacent regions $A$ and $B$ [Fig.~\ref{fig:array}(a)]. Both regions and their interface obey the nearest-neighbor XXZ Hamiltonian
\begin{equation}
 H(t)=\sum_{\langle ij\rangle}\!\left[J^\perp_{ij}(t)(s_i^x s_j^x+s_i^y s_j^y)
                   +J^z_{ij}(t)s_i^z s_j^z\right].
 \label{eq:H}
\end{equation}
Here $s_i^\alpha=\sigma_i^\alpha/2$ and $N=N_A+N_B$. Programmable exchange, site control and direct preparation of entangled pairs are available in atom and molecule arrays~\cite{bornetlocal,bornetsqueeze,baodipolar,hollanddemand,molecularcoherence}. Each horizontal dimer has transverse exchange $2h(t)$. Longitudinal exchange between dimers conserves each dimer's magnetization under ideal evolution. The couplings $K_{de}$ can have a time-dependent mean and a quenched random component. A positive intradimer Ising coupling favors the two-dimensional subspace of antiparallel spins, where $X_d$ in $hX_d$ exchanges the two orientations. We take $K>0$ as the exchange-energy unit, $\tau_0=\hbar/K$, and $a$ as the dimer-center spacing.

\begin{figure*}[!t]
\centering
\includegraphics[width=.93\textwidth]{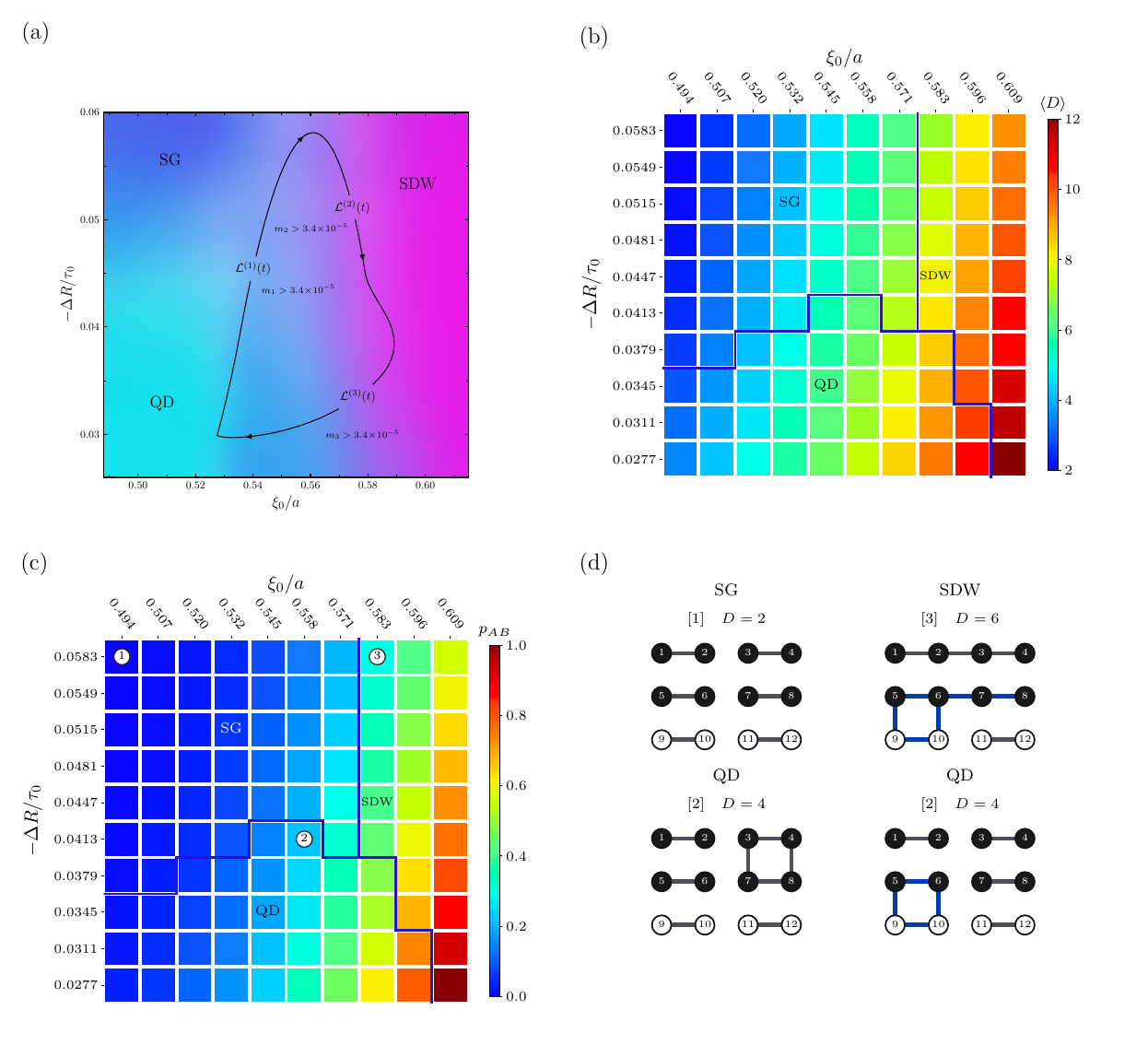}
\caption{Order and entanglement for twelve spins. \textbf{(a)} On the $(\xi_0/a,-\Delta R/\tau_0)$ plane, arrows follow the trajectory, which closes in these two observables. The labels QD, SG and SDW denote quantum-disordered, spin-glass and spin-density-wave correlations. Background colors summarize other preparations at the same observable values. Each trajectory is classified using its staggered correlations, its mean squared spin-pair correlation and its local two-time spin autocorrelation. The autocorrelations are averaged over time differences $[2,6]$ and $[4,12]$ in units of $\tau_0$. The labels $m_1,m_2,m_3$ give the minimum fidelity excess $m_{\min}$ on each of the three successive segments. All twelve disorder realizations give $m_{\min}>3.42\times10^{-5}$ at $\Gamma\tau_0=10^{-3}$. \textbf{(b)} For weakly coupled groups, each cell gives the mean entanglement depth over 32 bond configurations, weighted by their probabilities. The depth scale runs from 2 to 12. Staircase lines separate the three regimes. Qiskit calculations reproduced the reference observables in all 100 cells. \textbf{(c)} $p_{AB}$ is the probability that two atoms drawn uniformly, one from each array, belong to the same entangled group averaged over the recorded bond configurations. \textbf{(d)} Entanglement groups for individual preparations from the numbered cells. Black and white spheres denote the larger array $B$ and the smaller array $A$, respectively. Blue links connect members of the same group across arrays.}
\label{fig:structure}
\end{figure*}

Both regions couple to the same collective raising and lowering operators $L_\pm=\sqrt{\Gamma/(2N)}\sum_i s_i^\pm$, with equal dissipation rates. Collective emission, bright and dark states, and engineered reservoirs provide experimental settings for collective dissipation~\cite{superradiantarrays,brighdark,matterradiance,engineeredbath}. Geometry and mode selection can strongly redistribute decay rates~\cite{freespace2023,directionalsr2024,cavitysr2025,waveguide2023,subradiance2025,decayscaling2026}. Site-resolved measurements along the quantization axis count the dimers with parallel spins. We denote the corresponding operator by $Q$ and its expectation value by $\langle Q\rangle$. In the disorder-free array, only $h$ varies in time. In the disordered array, the mean longitudinal coupling can also vary while the random part of each bond remains fixed. Staggered correlations detect spatial order. The mean squared spin-pair correlation and the local two-time spin autocorrelation probe spin freezing~\cite{glasscritical,glass5000,frustrated2024,annealclassical2025}.

At fixed $\hbar|\dot h|/J^2$ and dimensionless endpoints, rescaling every exchange coupling by $J/J_0$ preserves the isolated dynamics. The dimensional ramp rate at the response maximum thus scales as $J^2$, and the ramp duration as $1/J$ [Fig.~\ref{fig:array}(b)]. When $\xi_0$ tracks the Kibble--Zurek length, Eq.~\eqref{eq:kz} gives a singular response proportional to $(\xi_0/a)^{1/\nu-2}$ in two dimensions. The intersection in Fig.~\ref{fig:array}(c) marks the sign change of this exponent.

\begin{figure*}[!t]
\centering
\includegraphics[width=.95\textwidth]{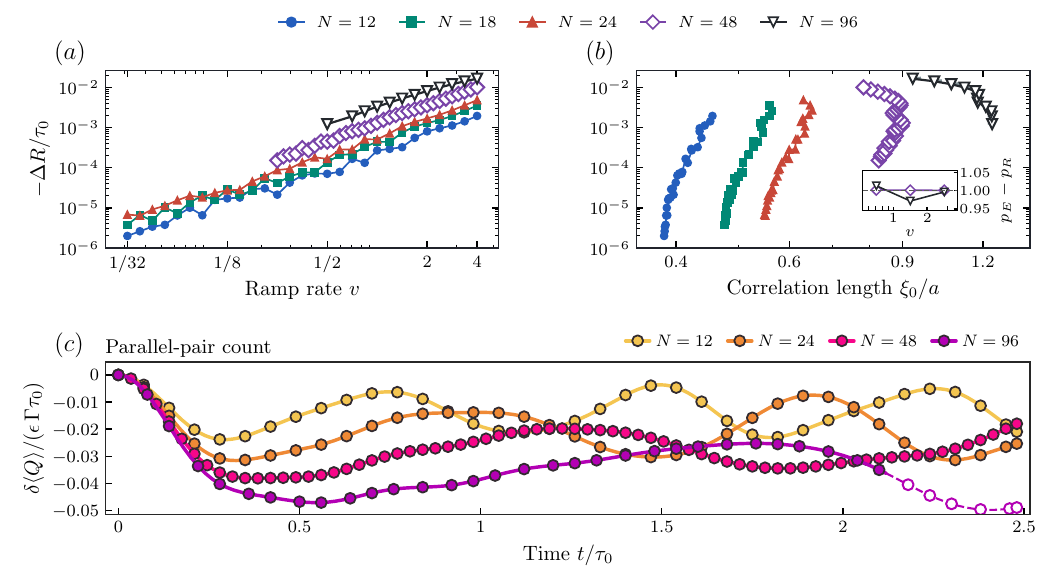}
\caption{Driven and quasistatic responses of the parallel-pair count. \textbf{(a,b)} $-\Delta R/\tau_0$ versus the rate of change of the exchange coupling and staggered correlation length. We evolve the state in the subspace with zero magnetization on each dimer for $N\le24$ and two $N=48$ points. For the other points, we evolve matrix product states using the two-site time-dependent variational principle. Inset in (b), independent fits to the residual energy and count response give $p_E-p_R=(1.002,1.001,1.001)$ for 48 spins and $(1.013,0.971,0.996)$ for 96 over successive rate intervals bounded by $0.5,1,2,4$. \textbf{(c)} Change in the mean pair count after a weak pulse, calculated from the full spectra (12, 24 spins), Krylov subspace propagation (48), and tensor networks (96). Open symbols indicate times beyond the convergence interval for the two bond dimensions and time steps tested.}
\label{fig:scaling}
\end{figure*}

\begin{figure*}[!t]
\centering
\includegraphics[width=.93\textwidth]{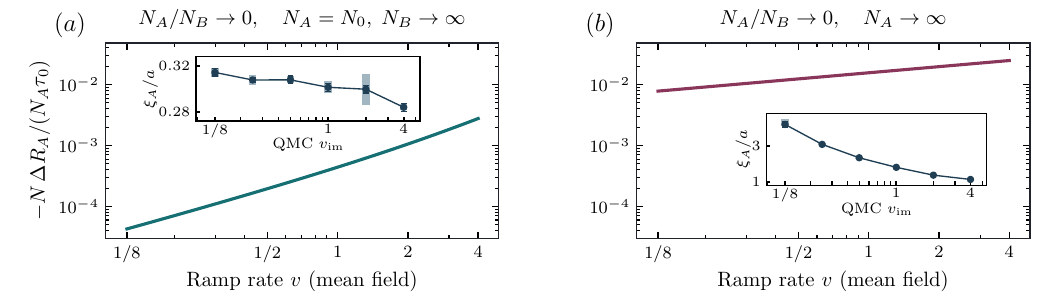}
\caption{Response of the parallel-spin-pair count in the two limits $N_A/N_B\to0$. Main panels show the mean-field response per $A$ spin, $-N\Delta R_A/(N_A\tau_0)$, versus the exchange ramp rate $v$. \textbf{(a)} $N_A=8$ while $N_B\to\infty$. Shading spans two boundary estimates. \textbf{(b)} The numbers of spins in both arrays tend to infinity, with $N_A/N_B\to0$. Insets show the staggered correlation length $\xi_A/a$ from independent projector quantum Monte Carlo calculations with imaginary-time ramp rate $v_{\rm im}$.}
\label{fig:limits}
\end{figure*}

\topic{Entanglement protection and the correction to Kibble--Zurek scaling}
Let $P(t)$ project onto the pure state evolved without dissipation under the same drive. We use squared fidelity, $F_{\rm id}=\operatorname{Tr}[P(t)\rho(t)]$, for the unconditional density matrix $\rho(t)$. Across each bipartition the largest squared overlap with a product state is the square of the largest Schmidt coefficient. Convexity extends the maximum over cuts to mixtures whose components factorize across different bipartitions. Hence all $N$ atoms share genuine multipartite entanglement (GME) throughout the passage if
\begin{equation}
\begin{aligned}
 b(t)&=\max_{\emptyset\ne C\subsetneq [N]}\lambda_{\max}\!\left(\operatorname{Tr}_{\bar C}P(t)\right),\\
 m_{\min}&=\min_{0\le t\le T}\big[F_{\rm id}(t)-b(t)\big]>0 .
\end{aligned}
\label{eq:margin}
\end{equation}
For the witness $W(t)=b(t)I-P(t)$, a negative expectation value certifies GME. Complementary witnesses use moments of collective spin operators or local measurements~\cite{ImaiCollective,DetectionLength,GMEImperfect,DIWitness,FiniteCopies,ScalableNetwork}. Alternatively, write $d_i=\|\rho(0)-P(0)\|_1/2$ and evaluate the dissipative generator $\mathcal L_{\rm dis}$ on the ideal trajectory. A sufficient condition at every time is
\begin{equation}
 d_i+\frac12\int_0^t\!\left\|\mathcal L_{\rm dis}(s)[P(s)]\right\|_1\,ds<1-b(t).
\label{eq:bathbudget}
\end{equation}
Variation of constants and trace-distance contraction bound $1-F_{\rm id}(t)$ by the left-hand side. The Schmidt coefficients of the evolving ideal state fix the fidelity-loss threshold $1-b(t)$ at each time. Spatial correlations and local spin autocorrelations can change while the actual loss stays below this threshold. In Fig.~\ref{fig:structure}(a) the minimum of $F_{\rm id}(t)-b(t)$ exceeds $3.42\times10^{-5}$ for every disorder realization throughout the drive. In a separate twelve-spin scan, 12,288 independent disorder realizations confirm that, at three parameter settings with the same preparation and dissipation rate, increasing the maximum time separation between spin measurements from $12\tau_0$ to $96\tau_0$ changes the classification from a spin-glass signature to a quantum-disordered signature. The measured change comes from the decay of the local spin autocorrelation with the time separation between measurements.

Measurements can also reorganize entanglement in spin arrays and enable teleportation on a noisy processor~\cite{NoelMeasurement,NoisyTeleport}. The entanglement depth $D$ is the smallest $k$ for which the density matrix is a convex mixture of states that factorize into groups of at most $k$ atoms. In a separate preparation with weak coupling between groups, the pattern of bonds retained in each run specifies a partition. Separability with respect to that partition gives an upper bound on $D$. GME of the largest group gives the matching lower bound. The initial state has weak coherence between groups. At zero coupling between groups the collective bath averages over common rotations. After a finite evolution time the state lies inside the set of states separable across these groups. The bounds persist for sufficiently weak positive coupling. At the same QD parameters, two preparations give the same entanglement depth, and only one contains a four-atom group spanning the interface [Fig.~\ref{fig:structure}(d)]. At a fixed bond probability of $0.7$, all three regimes occur at different times with the same mean depth $7.771$ and probability $p_{AB}=0.377$ [Fig.~\ref{fig:structure}(b,c)].

Consider a linear decrease in $h$ from the ground state in the subspace with antiparallel spins in each dimer, with other couplings fixed. A collective spin flip creates one dimer with parallel spins in a sector orthogonal to the ideal state. Exchange conserves the count, so the single-jump probability determines both the mean count and the fidelity loss to first order in the dissipation rate. Define the count response $R=\partial_\Gamma\langle Q\rangle|_{0^+}$ at fixed drive and duration. Evaluating the jump rate in the instantaneous ground state throughout the same drive gives $R_{\rm qs}$.

Writing $X=\sum_d X_d$, the instantaneous jump rate divided by $\Gamma$ is $(N/2+\langle X\rangle)/N$ in the subspace occupied during ideal evolution. The flip amplitudes add for a dimer triplet with zero magnetization and cancel for a singlet. Subtracting the ground-state jump rate removes the constant, leaving the difference in $\langle X\rangle$ that determines excess power through $\partial_t H=\dot hX$. Integrating at constant dimensionless ramp rate $v=\tau_0|\dot h|/K$ relates the count to the closed-system energy above the endpoint ground state,
\begin{equation}
 -\frac{\Delta R}{\tau_0}
 =\frac{R_{\rm qs}-R}{\tau_0}
 =\frac{E_{\rm exc}^{(0)}}{NKv}.
 \label{eq:transfer}
\end{equation}
The inverse power of the ramp rate in Eq.~\eqref{eq:transfer} gives $p_R=p_E-1$, even at finite size. At a fixed scaled distance from criticality, the singular excess energy density scales as $\hat\xi^{-(d+z)}$, with $\hat\xi/a\propto v^{-\nu/(1+z\nu)}$~\cite{schmitt2022,zhai2025}. In two spatial dimensions this gives
\begin{equation}
 \left[-\frac{\Delta R}{\tau_0}\right]_{\rm sing}
 \propto v^{(2\nu-1)/(1+z\nu)} .
 \label{eq:kz}
\end{equation}
Here $\nu$ and $z$ are the correlation-length and dynamical exponents. The scaling regime requires $a\ll\hat\xi\ll L$ for array width $L$ [Fig.~\ref{fig:scaling}]. For 96 spins we decrease the exchange coupling linearly from $h_i/K=4.2$ to $h_f/K=3.04438-0.5v^{1/1.63}$ at twelve rates in $1/2\le v\le4$. Independent fits give $p_R=1.280$ for $(R_{\rm qs}-R)/\tau_0$ and $p_E=2.269$ for the residual energy density $E_{\rm exc}^{(0)}/(NK)$, a difference of $0.988$ [Fig.~\ref{fig:scaling}(a,b)]. An independent calculation using a second-order Suzuki--Trotter decomposition gives a difference of $1.036$ upon extrapolation to zero time step. The estimate of $m_{\min}$ from time-dependent nearest-neighbor correlations is positive at all twelve rates (Supplemental Material). Equation~\eqref{eq:kz} additionally requires bulk energy hyperscaling. At fixed exchange a weak pulse excites several frequencies whose interference is visible in the count [Fig.~\ref{fig:scaling}(c)]. As $N_A/N_B\to0$, the interface contributes at fixed $N_A$. When $A$ grows in both directions its boundary fraction vanishes and the symmetric mean-field response scales as $v^{1/3}$ [Fig.~\ref{fig:limits}(a,b)].

For initial states with antiparallel spins in every dimer $F_{\rm id}=1-\Gamma R+O(\Gamma^2)$, so the dynamical correction increases $F_{\rm id}-b$ at the measurement time by $\Gamma(R_{\rm qs}-R)$ relative to the quasistatic estimate. Equation~\eqref{eq:margin} tests whether GME persists throughout the evolution.

\begin{figure}[!t]
\centering
\includegraphics[width=\columnwidth]{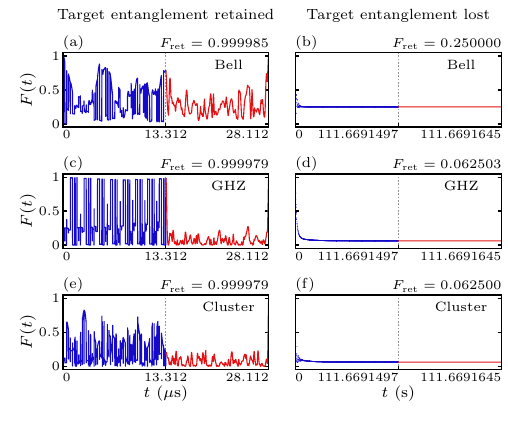}
\caption{Input-state fidelity from Lindblad evolution with four-atom Pulser Hamiltonians. Blue curves show the evolution as the exchange passes through the critical coupling of the infinite array. Red curves show the subsequent evolution under the common $14.800\,\mu\mathrm{s}$ recovery pulse. Each segment uses its own linear time scale. At the same dissipation rate, target entanglement survives the $13.312\,\mu\mathrm{s}$ passage (left) and is lost during the $111.669\,\mathrm{s}$ passage (right, sampled at selected cycle ends). Final fidelities for the left and right columns are \textbf{(a,b)} $0.999985,0.250000$ for the reduced two-atom state relative to the input Bell state, \textbf{(c,d)} $0.999979,0.062503$ for the four-atom GHZ state, and \textbf{(e,f)} $0.999979,0.062500$ for the four-atom cluster state.}
\label{fig:fidelity}
\end{figure}

\topic{Fidelity protection}
Counterdiabatic driving can suppress coherent excitations as the system crosses a critical point~\cite{counterdiabatic2026}. A quantum echo can distinguish a coherent change in the state from a loss of purity~\cite{manybodyreverse,asymmetricecho,interferenceecho}. Along the ideal forward trajectory of a pure input $\psi$, integrate $(\mathrm{Var}\,S_x+\mathrm{Var}\,S_y)/N$ over time to obtain $R_\psi$, where $S_\alpha=\sum_i\sigma_i^\alpha/2$. Collective raising and lowering at equal rates give the same dissipator as two Hermitian jump operators proportional to $S_x$ and $S_y$. The integrated variance sets the leading loss, with $R_\psi=R$ for initially antiparallel dimers. Reversing the Hamiltonian in sign and time order makes the return channel the adjoint of the forward channel when the collective raising and lowering rates are equal. The fidelity of the final state with the pure input then satisfies
\begin{equation}
 F_{\rm ret}=\operatorname{Tr}\rho(T)^2,\qquad
 1-F_{\rm ret}\le 2\Gamma R_\psi .
 \label{eq:echo}
\end{equation}
Exact reversal of the Hamiltonian evolution gives $1-F_{\rm ret}=2\Gamma R_\psi+O(\Gamma^2)$, twice the first-order loss of fidelity with the ideal state at the end of forward evolution. We tested nine drive schedules with the fixed recovery pulse in Fig.~\ref{fig:fidelity}. Among those that preserve the target entanglement and keep the closed-system return infidelity below $5\times10^{-5}$ for each input, we minimized the largest $R_\psi$ across the three inputs. The drive crosses the bulk critical coupling. For the cluster input the fidelity falls to $0.185$ during the short crossing despite persistent four-party entanglement. Its return above $0.99997$ under the common pulse identifies this loss of overlap as predominantly coherent. For a longer evolution at the same dissipation rate the final overlaps approach those of the maximally mixed pair and four-atom states.

\topic{Discussion}
Along the twelve-spin trajectory, staggered correlations and the persistence of local spin autocorrelations distinguish spin-density-wave, spin-glass and quantum-disordered signatures over the observation times. All twelve spins remain genuinely multipartite entangled because, throughout this rearrangement, the fidelity with the state evolved under the same drive without dissipation stays above the maximum attainable by any biseparable state despite collective dissipation.

For initially antiparallel dimers, one collective spin flip creates a parallel pair and takes the state into a subspace orthogonal to the ideal state. Under a linear exchange ramp, the reduction in the pair-count response from its quasistatic value scales as the residual energy divided by the ramp rate. Its Kibble--Zurek exponent is therefore one lower than the energy exponent, and to first order in the dissipation rate, the same reduction determines the decrease in fidelity loss relative to the quasistatic estimate. A neutral-atom simulator could test this link by comparing counts during the crossing with the return fidelity after reversing the Hamiltonian evolution in separate runs. For quantum error correction, the pair count could help compare drive protocols for preserving an entangled ancilla before syndrome extraction.
\begin{acknowledgments}
\textit{Acknowledgments---}This work was supported by the National Natural Science Foundation of China (Nos. 12574375 and 12004231), the Fundamental Research Program of Shanxi Province (Grant No. 202203021211301), and the Research Project Supported by Shanxi Scholarship Council of China (Nos. 2023-028 and 2022-014). We used GPT-6.2 to correct grammar, polish the wording, and refine parts of the code. AI tools also assisted with drafting, translation, and figure preparation.
\end{acknowledgments}
\bibliographystyle{apsrev4-2}
\bibliography{references}

\begin{thebibliography}{72}%
\makeatletter
\providecommand \@ifxundefined [1]{%
 \@ifx{#1\undefined}
}%
\providecommand \@ifnum [1]{%
 \ifnum #1\expandafter \@firstoftwo
 \else \expandafter \@secondoftwo
 \fi
}%
\providecommand \@ifx [1]{%
 \ifx #1\expandafter \@firstoftwo
 \else \expandafter \@secondoftwo
 \fi
}%
\providecommand \natexlab [1]{#1}%
\providecommand \enquote  [1]{``#1''}%
\providecommand \bibnamefont  [1]{#1}%
\providecommand \bibfnamefont [1]{#1}%
\providecommand \citenamefont [1]{#1}%
\providecommand \href@noop [0]{\@secondoftwo}%
\providecommand \href [0]{\begingroup \@sanitize@url \@href}%
\providecommand \@href[1]{\@@startlink{#1}\@@href}%
\providecommand \@@href[1]{\endgroup#1\@@endlink}%
\providecommand \@sanitize@url [0]{\catcode `\\12\catcode `\$12\catcode
  `\&12\catcode `\#12\catcode `\^12\catcode `\_12\catcode `\%12\relax}%
\providecommand \@@startlink[1]{}%
\providecommand \@@endlink[0]{}%
\providecommand \url  [0]{\begingroup\@sanitize@url \@url }%
\providecommand \@url [1]{\endgroup\@href {#1}{\urlprefix }}%
\providecommand \urlprefix  [0]{URL }%
\providecommand \Eprint [0]{\href }%
\providecommand \doibase [0]{https://doi.org/}%
\providecommand \selectlanguage [0]{\@gobble}%
\providecommand \bibinfo  [0]{\@secondoftwo}%
\providecommand \bibfield  [0]{\@secondoftwo}%
\providecommand \translation [1]{[#1]}%
\providecommand \BibitemOpen [0]{}%
\providecommand \bibitemStop [0]{}%
\providecommand \bibitemNoStop [0]{.\EOS\space}%
\providecommand \EOS [0]{\spacefactor3000\relax}%
\providecommand \BibitemShut  [1]{\csname bibitem#1\endcsname}%
\let\auto@bib@innerbib\@empty
\bibitem [{\citenamefont {Kibble}(1976)}]{kibble1976}%
  \BibitemOpen
  \bibfield  {author} {\bibinfo {author} {\bibfnamefont {T.~W.~B.}\
  \bibnamefont {Kibble}},\ }\href {https://doi.org/10.1088/0305-4470/9/8/029}
  {\bibfield  {journal} {\bibinfo  {journal} {J. Phys. A: Math. Gen.}\ }\textbf
  {\bibinfo {volume} {9}},\ \bibinfo {pages} {1387} (\bibinfo {year}
  {1976})}\BibitemShut {NoStop}%
\bibitem [{\citenamefont {Zurek}(1985)}]{zurek1985}%
  \BibitemOpen
  \bibfield  {author} {\bibinfo {author} {\bibfnamefont {W.~H.}\ \bibnamefont
  {Zurek}},\ }\href {https://doi.org/10.1038/317505a0} {\bibfield  {journal}
  {\bibinfo  {journal} {Nature}\ }\textbf {\bibinfo {volume} {317}},\ \bibinfo
  {pages} {505} (\bibinfo {year} {1985})}\BibitemShut {NoStop}%
\bibitem [{\citenamefont {Schmitt}\ \emph {et~al.}(2022)\citenamefont
  {Schmitt}, \citenamefont {Rams}, \citenamefont {Dziarmaga}, \citenamefont
  {Heyl},\ and\ \citenamefont {Zurek}}]{schmitt2022}%
  \BibitemOpen
  \bibfield  {author} {\bibinfo {author} {\bibfnamefont {M.}~\bibnamefont
  {Schmitt}}, \bibinfo {author} {\bibfnamefont {M.~M.}\ \bibnamefont {Rams}},
  \bibinfo {author} {\bibfnamefont {J.}~\bibnamefont {Dziarmaga}}, \bibinfo
  {author} {\bibfnamefont {M.}~\bibnamefont {Heyl}},\ and\ \bibinfo {author}
  {\bibfnamefont {W.~H.}\ \bibnamefont {Zurek}},\ }\href
  {https://doi.org/10.1126/sciadv.abl6850} {\bibfield  {journal} {\bibinfo
  {journal} {Sci. Adv.}\ }\textbf {\bibinfo {volume} {8}},\ \bibinfo {pages}
  {eabl6850} (\bibinfo {year} {2022})}\BibitemShut {NoStop}%
\bibitem [{\citenamefont {King}\ \emph {et~al.}(2022)\citenamefont {King},
  \citenamefont {Suzuki}, \citenamefont {Raymond}, \citenamefont {Zucca},
  \citenamefont {Lanting}, \citenamefont {Altomare}, \citenamefont {Berkley},
  \citenamefont {Ejtemaee}, \citenamefont {Hoskinson}, \citenamefont {Huang}
  \emph {et~al.}}]{chain2022}%
  \BibitemOpen
  \bibfield  {author} {\bibinfo {author} {\bibfnamefont {A.~D.}\ \bibnamefont
  {King}}, \bibinfo {author} {\bibfnamefont {S.}~\bibnamefont {Suzuki}},
  \bibinfo {author} {\bibfnamefont {J.}~\bibnamefont {Raymond}}, \bibinfo
  {author} {\bibfnamefont {A.}~\bibnamefont {Zucca}}, \bibinfo {author}
  {\bibfnamefont {T.}~\bibnamefont {Lanting}}, \bibinfo {author} {\bibfnamefont
  {F.}~\bibnamefont {Altomare}}, \bibinfo {author} {\bibfnamefont {A.~J.}\
  \bibnamefont {Berkley}}, \bibinfo {author} {\bibfnamefont {S.}~\bibnamefont
  {Ejtemaee}}, \bibinfo {author} {\bibfnamefont {E.}~\bibnamefont {Hoskinson}},
  \bibinfo {author} {\bibfnamefont {S.}~\bibnamefont {Huang}}, \emph {et~al.},\
  }\href {https://doi.org/10.1038/s41567-022-01741-6} {\bibfield  {journal}
  {\bibinfo  {journal} {Nat. Phys.}\ }\textbf {\bibinfo {volume} {18}},\
  \bibinfo {pages} {1324} (\bibinfo {year} {2022})}\BibitemShut {NoStop}%
\bibitem [{\citenamefont {Lee}\ \emph {et~al.}(2024)\citenamefont {Lee},
  \citenamefont {Kim}, \citenamefont {Kim},\ and\ \citenamefont
  {Shin}}]{fermisuper2024}%
  \BibitemOpen
  \bibfield  {author} {\bibinfo {author} {\bibfnamefont {K.}~\bibnamefont
  {Lee}}, \bibinfo {author} {\bibfnamefont {S.}~\bibnamefont {Kim}}, \bibinfo
  {author} {\bibfnamefont {T.}~\bibnamefont {Kim}},\ and\ \bibinfo {author}
  {\bibfnamefont {Y.}~\bibnamefont {Shin}},\ }\href
  {https://doi.org/10.1038/s41567-024-02592-z} {\bibfield  {journal} {\bibinfo
  {journal} {Nat. Phys.}\ }\textbf {\bibinfo {volume} {20}},\ \bibinfo {pages}
  {1570} (\bibinfo {year} {2024})}\BibitemShut {NoStop}%
\bibitem [{\citenamefont {Yuan}\ \emph {et~al.}(2025)\citenamefont {Yuan},
  \citenamefont {Yi}, \citenamefont {Guo}, \citenamefont {Cheng}, \citenamefont
  {Jiao}, \citenamefont {Zhang}, \citenamefont {Chen},\ and\ \citenamefont
  {Pan}}]{chernquench}%
  \BibitemOpen
  \bibfield  {author} {\bibinfo {author} {\bibfnamefont {H.}~\bibnamefont
  {Yuan}}, \bibinfo {author} {\bibfnamefont {C.-R.}\ \bibnamefont {Yi}},
  \bibinfo {author} {\bibfnamefont {J.-Y.}\ \bibnamefont {Guo}}, \bibinfo
  {author} {\bibfnamefont {X.-C.}\ \bibnamefont {Cheng}}, \bibinfo {author}
  {\bibfnamefont {R.-H.}\ \bibnamefont {Jiao}}, \bibinfo {author}
  {\bibfnamefont {J.}~\bibnamefont {Zhang}}, \bibinfo {author} {\bibfnamefont
  {S.}~\bibnamefont {Chen}},\ and\ \bibinfo {author} {\bibfnamefont {J.-W.}\
  \bibnamefont {Pan}},\ }\href {https://doi.org/10.1103/5j5s-946k} {\bibfield
  {journal} {\bibinfo  {journal} {Phys. Rev. Lett.}\ }\textbf {\bibinfo
  {volume} {135}},\ \bibinfo {pages} {063403} (\bibinfo {year}
  {2025})}\BibitemShut {NoStop}%
\bibitem [{\citenamefont {Zhang}\ \emph {et~al.}(2025)\citenamefont {Zhang},
  \citenamefont {Wang}, \citenamefont {Zhang}, \citenamefont {Wang},
  \citenamefont {Du}, \citenamefont {Li}, \citenamefont {Wu}, \citenamefont
  {Li}, \citenamefont {Hu}, \citenamefont {Zhai} \emph {et~al.}}]{zhai2025}%
  \BibitemOpen
  \bibfield  {author} {\bibinfo {author} {\bibfnamefont {T.}~\bibnamefont
  {Zhang}}, \bibinfo {author} {\bibfnamefont {H.}~\bibnamefont {Wang}},
  \bibinfo {author} {\bibfnamefont {W.}~\bibnamefont {Zhang}}, \bibinfo
  {author} {\bibfnamefont {Y.}~\bibnamefont {Wang}}, \bibinfo {author}
  {\bibfnamefont {A.}~\bibnamefont {Du}}, \bibinfo {author} {\bibfnamefont
  {Z.}~\bibnamefont {Li}}, \bibinfo {author} {\bibfnamefont {Y.}~\bibnamefont
  {Wu}}, \bibinfo {author} {\bibfnamefont {C.}~\bibnamefont {Li}}, \bibinfo
  {author} {\bibfnamefont {J.}~\bibnamefont {Hu}}, \bibinfo {author}
  {\bibfnamefont {H.}~\bibnamefont {Zhai}}, \emph {et~al.},\ }\href
  {https://doi.org/10.1103/2gwz-65w1} {\bibfield  {journal} {\bibinfo
  {journal} {Phys. Rev. Lett.}\ }\textbf {\bibinfo {volume} {135}},\ \bibinfo
  {pages} {093403} (\bibinfo {year} {2025})}\BibitemShut {NoStop}%
\bibitem [{\citenamefont {Wang}\ \emph {et~al.}(2025)\citenamefont {Wang},
  \citenamefont {Li},\ and\ \citenamefont {Li}}]{tricritical2025}%
  \BibitemOpen
  \bibfield  {author} {\bibinfo {author} {\bibfnamefont {H.}~\bibnamefont
  {Wang}}, \bibinfo {author} {\bibfnamefont {X.}~\bibnamefont {Li}},\ and\
  \bibinfo {author} {\bibfnamefont {C.}~\bibnamefont {Li}},\ }\href
  {https://doi.org/10.1038/s41467-025-65652-9} {\bibfield  {journal} {\bibinfo
  {journal} {Nat. Commun.}\ }\textbf {\bibinfo {volume} {16}},\ \bibinfo
  {pages} {10584} (\bibinfo {year} {2025})}\BibitemShut {NoStop}%
\bibitem [{\citenamefont {Zeng}\ \emph {et~al.}(2023)\citenamefont {Zeng},
  \citenamefont {Xia},\ and\ \citenamefont {del Campo}}]{fast2023}%
  \BibitemOpen
  \bibfield  {author} {\bibinfo {author} {\bibfnamefont {H.-B.}\ \bibnamefont
  {Zeng}}, \bibinfo {author} {\bibfnamefont {C.-Y.}\ \bibnamefont {Xia}},\ and\
  \bibinfo {author} {\bibfnamefont {A.}~\bibnamefont {del Campo}},\ }\href
  {https://doi.org/10.1103/PhysRevLett.130.060402} {\bibfield  {journal}
  {\bibinfo  {journal} {Phys. Rev. Lett.}\ }\textbf {\bibinfo {volume} {130}},\
  \bibinfo {pages} {060402} (\bibinfo {year} {2023})}\BibitemShut {NoStop}%
\bibitem [{\citenamefont {Yang}\ \emph {et~al.}(2026)\citenamefont {Yang},
  \citenamefont {Xia}, \citenamefont {Grieninger}, \citenamefont {Zeng},\ and\
  \citenamefont {Baggioli}}]{crossover2026}%
  \BibitemOpen
  \bibfield  {author} {\bibinfo {author} {\bibfnamefont {P.}~\bibnamefont
  {Yang}}, \bibinfo {author} {\bibfnamefont {C.-Y.}\ \bibnamefont {Xia}},
  \bibinfo {author} {\bibfnamefont {S.}~\bibnamefont {Grieninger}}, \bibinfo
  {author} {\bibfnamefont {H.-B.}\ \bibnamefont {Zeng}},\ and\ \bibinfo
  {author} {\bibfnamefont {M.}~\bibnamefont {Baggioli}},\ }\href
  {https://doi.org/10.1103/clvs-yk7v} {\bibfield  {journal} {\bibinfo
  {journal} {Phys. Rev. Lett.}\ }\textbf {\bibinfo {volume} {136}},\ \bibinfo
  {pages} {051602} (\bibinfo {year} {2026})}\BibitemShut {NoStop}%
\bibitem [{\citenamefont {Manovitz}\ \emph {et~al.}(2025)\citenamefont
  {Manovitz}, \citenamefont {Li}, \citenamefont {Ebadi}, \citenamefont
  {Samajdar}, \citenamefont {Geim}, \citenamefont {Evered}, \citenamefont
  {Bluvstein}, \citenamefont {Zhou}, \citenamefont {Koyluoglu}, \citenamefont
  {Feldmeier} \emph {et~al.}}]{coarsening2025}%
  \BibitemOpen
  \bibfield  {author} {\bibinfo {author} {\bibfnamefont {T.}~\bibnamefont
  {Manovitz}}, \bibinfo {author} {\bibfnamefont {S.~H.}\ \bibnamefont {Li}},
  \bibinfo {author} {\bibfnamefont {S.}~\bibnamefont {Ebadi}}, \bibinfo
  {author} {\bibfnamefont {R.}~\bibnamefont {Samajdar}}, \bibinfo {author}
  {\bibfnamefont {A.~A.}\ \bibnamefont {Geim}}, \bibinfo {author}
  {\bibfnamefont {S.~J.}\ \bibnamefont {Evered}}, \bibinfo {author}
  {\bibfnamefont {D.}~\bibnamefont {Bluvstein}}, \bibinfo {author}
  {\bibfnamefont {H.}~\bibnamefont {Zhou}}, \bibinfo {author} {\bibfnamefont
  {N.~U.}\ \bibnamefont {Koyluoglu}}, \bibinfo {author} {\bibfnamefont
  {J.}~\bibnamefont {Feldmeier}}, \emph {et~al.},\ }\href
  {https://doi.org/10.1038/s41586-024-08353-5} {\bibfield  {journal} {\bibinfo
  {journal} {Nature}\ }\textbf {\bibinfo {volume} {638}},\ \bibinfo {pages}
  {86} (\bibinfo {year} {2025})}\BibitemShut {NoStop}%
\bibitem [{\citenamefont {Andersen}\ \emph {et~al.}(2025)\citenamefont
  {Andersen}, \citenamefont {Astrakhantsev}, \citenamefont {Karamlou},
  \citenamefont {Berndtsson}, \citenamefont {Motruk}, \citenamefont {Szasz},
  \citenamefont {Gross}, \citenamefont {Schuckert}, \citenamefont {Westerhout},
  \citenamefont {Zhang} \emph {et~al.}}]{thermalising2025}%
  \BibitemOpen
  \bibfield  {author} {\bibinfo {author} {\bibfnamefont {T.~I.}\ \bibnamefont
  {Andersen}}, \bibinfo {author} {\bibfnamefont {N.}~\bibnamefont
  {Astrakhantsev}}, \bibinfo {author} {\bibfnamefont {A.~H.}\ \bibnamefont
  {Karamlou}}, \bibinfo {author} {\bibfnamefont {J.}~\bibnamefont
  {Berndtsson}}, \bibinfo {author} {\bibfnamefont {J.}~\bibnamefont {Motruk}},
  \bibinfo {author} {\bibfnamefont {A.}~\bibnamefont {Szasz}}, \bibinfo
  {author} {\bibfnamefont {J.~A.}\ \bibnamefont {Gross}}, \bibinfo {author}
  {\bibfnamefont {A.}~\bibnamefont {Schuckert}}, \bibinfo {author}
  {\bibfnamefont {T.}~\bibnamefont {Westerhout}}, \bibinfo {author}
  {\bibfnamefont {Y.}~\bibnamefont {Zhang}}, \emph {et~al.},\ }\href
  {https://doi.org/10.1038/s41586-024-08460-3} {\bibfield  {journal} {\bibinfo
  {journal} {Nature}\ }\textbf {\bibinfo {volume} {638}},\ \bibinfo {pages}
  {79} (\bibinfo {year} {2025})}\BibitemShut {NoStop}%
\bibitem [{\citenamefont {Dziarmaga}\ \emph {et~al.}(2022)\citenamefont
  {Dziarmaga}, \citenamefont {Rams},\ and\ \citenamefont
  {Zurek}}]{oscillations2022}%
  \BibitemOpen
  \bibfield  {author} {\bibinfo {author} {\bibfnamefont {J.}~\bibnamefont
  {Dziarmaga}}, \bibinfo {author} {\bibfnamefont {M.~M.}\ \bibnamefont
  {Rams}},\ and\ \bibinfo {author} {\bibfnamefont {W.~H.}\ \bibnamefont
  {Zurek}},\ }\href {https://doi.org/10.1103/PhysRevLett.129.260407} {\bibfield
   {journal} {\bibinfo  {journal} {Phys. Rev. Lett.}\ }\textbf {\bibinfo
  {volume} {129}},\ \bibinfo {pages} {260407} (\bibinfo {year}
  {2022})}\BibitemShut {NoStop}%
\bibitem [{\citenamefont {Balducci}\ \emph {et~al.}(2023)\citenamefont
  {Balducci}, \citenamefont {Beau}, \citenamefont {Yang}, \citenamefont
  {Gambassi},\ and\ \citenamefont {del Campo}}]{largedeviation2023}%
  \BibitemOpen
  \bibfield  {author} {\bibinfo {author} {\bibfnamefont {F.}~\bibnamefont
  {Balducci}}, \bibinfo {author} {\bibfnamefont {M.}~\bibnamefont {Beau}},
  \bibinfo {author} {\bibfnamefont {J.}~\bibnamefont {Yang}}, \bibinfo {author}
  {\bibfnamefont {A.}~\bibnamefont {Gambassi}},\ and\ \bibinfo {author}
  {\bibfnamefont {A.}~\bibnamefont {del Campo}},\ }\href
  {https://doi.org/10.1103/PhysRevLett.131.230401} {\bibfield  {journal}
  {\bibinfo  {journal} {Phys. Rev. Lett.}\ }\textbf {\bibinfo {volume} {131}},\
  \bibinfo {pages} {230401} (\bibinfo {year} {2023})}\BibitemShut {NoStop}%
\bibitem [{\citenamefont {Bluvstein}\ \emph {et~al.}(2024)\citenamefont
  {Bluvstein}, \citenamefont {Evered}, \citenamefont {Geim}, \citenamefont
  {Li}, \citenamefont {Zhou}, \citenamefont {Manovitz}, \citenamefont {Ebadi},
  \citenamefont {Cain}, \citenamefont {Kalinowski}, \citenamefont {Hangleiter}
  \emph {et~al.}}]{BluvsteinLogical}%
  \BibitemOpen
  \bibfield  {author} {\bibinfo {author} {\bibfnamefont {D.}~\bibnamefont
  {Bluvstein}}, \bibinfo {author} {\bibfnamefont {S.~J.}\ \bibnamefont
  {Evered}}, \bibinfo {author} {\bibfnamefont {A.~A.}\ \bibnamefont {Geim}},
  \bibinfo {author} {\bibfnamefont {S.~H.}\ \bibnamefont {Li}}, \bibinfo
  {author} {\bibfnamefont {H.}~\bibnamefont {Zhou}}, \bibinfo {author}
  {\bibfnamefont {T.}~\bibnamefont {Manovitz}}, \bibinfo {author}
  {\bibfnamefont {S.}~\bibnamefont {Ebadi}}, \bibinfo {author} {\bibfnamefont
  {M.}~\bibnamefont {Cain}}, \bibinfo {author} {\bibfnamefont {M.}~\bibnamefont
  {Kalinowski}}, \bibinfo {author} {\bibfnamefont {D.}~\bibnamefont
  {Hangleiter}}, \emph {et~al.},\ }\href
  {https://doi.org/10.1038/s41586-023-06927-3} {\bibfield  {journal} {\bibinfo
  {journal} {Nature}\ }\textbf {\bibinfo {volume} {626}},\ \bibinfo {pages}
  {58} (\bibinfo {year} {2024})}\BibitemShut {NoStop}%
\bibitem [{\citenamefont {Postler}\ \emph {et~al.}(2022)\citenamefont
  {Postler}, \citenamefont {Heu{\ensuremath{\beta}}en}, \citenamefont
  {Pogorelov}, \citenamefont {Rispler}, \citenamefont {Feldker}, \citenamefont
  {Meth}, \citenamefont {Marciniak}, \citenamefont {Stricker}, \citenamefont
  {Ringbauer}, \citenamefont {Blatt} \emph {et~al.}}]{PostlerUniversal}%
  \BibitemOpen
  \bibfield  {author} {\bibinfo {author} {\bibfnamefont {L.}~\bibnamefont
  {Postler}}, \bibinfo {author} {\bibfnamefont {S.}~\bibnamefont
  {Heu{\ensuremath{\beta}}en}}, \bibinfo {author} {\bibfnamefont
  {I.}~\bibnamefont {Pogorelov}}, \bibinfo {author} {\bibfnamefont
  {M.}~\bibnamefont {Rispler}}, \bibinfo {author} {\bibfnamefont
  {T.}~\bibnamefont {Feldker}}, \bibinfo {author} {\bibfnamefont
  {M.}~\bibnamefont {Meth}}, \bibinfo {author} {\bibfnamefont {C.~D.}\
  \bibnamefont {Marciniak}}, \bibinfo {author} {\bibfnamefont {R.}~\bibnamefont
  {Stricker}}, \bibinfo {author} {\bibfnamefont {M.}~\bibnamefont {Ringbauer}},
  \bibinfo {author} {\bibfnamefont {R.}~\bibnamefont {Blatt}}, \emph {et~al.},\
  }\href {https://doi.org/10.1038/s41586-022-04721-1} {\bibfield  {journal}
  {\bibinfo  {journal} {Nature}\ }\textbf {\bibinfo {volume} {605}},\ \bibinfo
  {pages} {675} (\bibinfo {year} {2022})}\BibitemShut {NoStop}%
\bibitem [{\citenamefont {Bluvstein}\ \emph {et~al.}(2026)\citenamefont
  {Bluvstein}, \citenamefont {Geim}, \citenamefont {Li}, \citenamefont
  {Evered}, \citenamefont {Bonilla~Ataides}, \citenamefont {Baranes},
  \citenamefont {Gu}, \citenamefont {Manovitz}, \citenamefont {Xu},
  \citenamefont {Kalinowski} \emph {et~al.}}]{NeutralArchitecture}%
  \BibitemOpen
  \bibfield  {author} {\bibinfo {author} {\bibfnamefont {D.}~\bibnamefont
  {Bluvstein}}, \bibinfo {author} {\bibfnamefont {A.~A.}\ \bibnamefont {Geim}},
  \bibinfo {author} {\bibfnamefont {S.~H.}\ \bibnamefont {Li}}, \bibinfo
  {author} {\bibfnamefont {S.~J.}\ \bibnamefont {Evered}}, \bibinfo {author}
  {\bibfnamefont {J.~P.}\ \bibnamefont {Bonilla~Ataides}}, \bibinfo {author}
  {\bibfnamefont {G.}~\bibnamefont {Baranes}}, \bibinfo {author} {\bibfnamefont
  {A.}~\bibnamefont {Gu}}, \bibinfo {author} {\bibfnamefont {T.}~\bibnamefont
  {Manovitz}}, \bibinfo {author} {\bibfnamefont {M.}~\bibnamefont {Xu}},
  \bibinfo {author} {\bibfnamefont {M.}~\bibnamefont {Kalinowski}}, \emph
  {et~al.},\ }\href {https://doi.org/10.1038/s41586-025-09848-5} {\bibfield
  {journal} {\bibinfo  {journal} {Nature}\ }\textbf {\bibinfo {volume} {649}},\
  \bibinfo {pages} {39} (\bibinfo {year} {2026})}\BibitemShut {NoStop}%
\bibitem [{\citenamefont {Chung}\ \emph {et~al.}(2025)\citenamefont {Chung},
  \citenamefont {Cole}, \citenamefont {Gokhale}, \citenamefont {Jones},
  \citenamefont {Kuper}, \citenamefont {Mason}, \citenamefont {Omole},
  \citenamefont {Radnaev}, \citenamefont {Rines}, \citenamefont {Teo} \emph
  {et~al.}}]{NeutralFaultMaterials}%
  \BibitemOpen
  \bibfield  {author} {\bibinfo {author} {\bibfnamefont {W.~C.}\ \bibnamefont
  {Chung}}, \bibinfo {author} {\bibfnamefont {D.~C.}\ \bibnamefont {Cole}},
  \bibinfo {author} {\bibfnamefont {P.}~\bibnamefont {Gokhale}}, \bibinfo
  {author} {\bibfnamefont {E.~B.}\ \bibnamefont {Jones}}, \bibinfo {author}
  {\bibfnamefont {K.~W.}\ \bibnamefont {Kuper}}, \bibinfo {author}
  {\bibfnamefont {D.}~\bibnamefont {Mason}}, \bibinfo {author} {\bibfnamefont
  {V.}~\bibnamefont {Omole}}, \bibinfo {author} {\bibfnamefont {A.~G.}\
  \bibnamefont {Radnaev}}, \bibinfo {author} {\bibfnamefont {R.}~\bibnamefont
  {Rines}}, \bibinfo {author} {\bibfnamefont {M.~H.}\ \bibnamefont {Teo}},
  \emph {et~al.},\ }\href {https://doi.org/10.1038/s41534-025-01095-w}
  {\bibfield  {journal} {\bibinfo  {journal} {npj Quantum Inf.}\ }\textbf
  {\bibinfo {volume} {11}},\ \bibinfo {pages} {193} (\bibinfo {year}
  {2025})}\BibitemShut {NoStop}%
\bibitem [{\citenamefont {Iqbal}\ \emph {et~al.}(2024)\citenamefont {Iqbal},
  \citenamefont {Tantivasadakarn}, \citenamefont {Verresen}, \citenamefont
  {Campbell}, \citenamefont {Dreiling}, \citenamefont {Figgatt}, \citenamefont
  {Gaebler}, \citenamefont {Johansen}, \citenamefont {Mills}, \citenamefont
  {Moses} \emph {et~al.}}]{IqbalOrder}%
  \BibitemOpen
  \bibfield  {author} {\bibinfo {author} {\bibfnamefont {M.}~\bibnamefont
  {Iqbal}}, \bibinfo {author} {\bibfnamefont {N.}~\bibnamefont
  {Tantivasadakarn}}, \bibinfo {author} {\bibfnamefont {R.}~\bibnamefont
  {Verresen}}, \bibinfo {author} {\bibfnamefont {S.~L.}\ \bibnamefont
  {Campbell}}, \bibinfo {author} {\bibfnamefont {J.~M.}\ \bibnamefont
  {Dreiling}}, \bibinfo {author} {\bibfnamefont {C.}~\bibnamefont {Figgatt}},
  \bibinfo {author} {\bibfnamefont {J.~P.}\ \bibnamefont {Gaebler}}, \bibinfo
  {author} {\bibfnamefont {J.}~\bibnamefont {Johansen}}, \bibinfo {author}
  {\bibfnamefont {M.}~\bibnamefont {Mills}}, \bibinfo {author} {\bibfnamefont
  {S.~A.}\ \bibnamefont {Moses}}, \emph {et~al.},\ }\href
  {https://doi.org/10.1038/s41586-023-06934-4} {\bibfield  {journal} {\bibinfo
  {journal} {Nature}\ }\textbf {\bibinfo {volume} {626}},\ \bibinfo {pages}
  {505} (\bibinfo {year} {2024})}\BibitemShut {NoStop}%
\bibitem [{\citenamefont {{Google Quantum AI and
  Collaborators}}(2023{\natexlab{a}})}]{AndersenBraid}%
  \BibitemOpen
  \bibfield  {author} {\bibinfo {author} {\bibnamefont {{Google Quantum AI and
  Collaborators}}},\ }\href {https://doi.org/10.1038/s41586-023-05954-4}
  {\bibfield  {journal} {\bibinfo  {journal} {Nature}\ }\textbf {\bibinfo
  {volume} {618}},\ \bibinfo {pages} {264} (\bibinfo {year}
  {2023}{\natexlab{a}})}\BibitemShut {NoStop}%
\bibitem [{\citenamefont {Xu}\ \emph {et~al.}(2024)\citenamefont {Xu},
  \citenamefont {Sun}, \citenamefont {Wang}, \citenamefont {Li}, \citenamefont
  {Zhu}, \citenamefont {Dong}, \citenamefont {Deng}, \citenamefont {Zhang},
  \citenamefont {Chen}, \citenamefont {Wu} \emph {et~al.}}]{FibonacciBraid}%
  \BibitemOpen
  \bibfield  {author} {\bibinfo {author} {\bibfnamefont {S.}~\bibnamefont
  {Xu}}, \bibinfo {author} {\bibfnamefont {Z.-Z.}\ \bibnamefont {Sun}},
  \bibinfo {author} {\bibfnamefont {K.}~\bibnamefont {Wang}}, \bibinfo {author}
  {\bibfnamefont {H.}~\bibnamefont {Li}}, \bibinfo {author} {\bibfnamefont
  {Z.}~\bibnamefont {Zhu}}, \bibinfo {author} {\bibfnamefont {H.}~\bibnamefont
  {Dong}}, \bibinfo {author} {\bibfnamefont {J.}~\bibnamefont {Deng}}, \bibinfo
  {author} {\bibfnamefont {X.}~\bibnamefont {Zhang}}, \bibinfo {author}
  {\bibfnamefont {J.}~\bibnamefont {Chen}}, \bibinfo {author} {\bibfnamefont
  {Y.}~\bibnamefont {Wu}}, \emph {et~al.},\ }\href
  {https://doi.org/10.1038/s41567-024-02529-6} {\bibfield  {journal} {\bibinfo
  {journal} {Nat. Phys.}\ }\textbf {\bibinfo {volume} {20}},\ \bibinfo {pages}
  {1469} (\bibinfo {year} {2024})}\BibitemShut {NoStop}%
\bibitem [{\citenamefont {Huang}\ \emph {et~al.}(2024)\citenamefont {Huang},
  \citenamefont {Li}, \citenamefont {Chen}, \citenamefont {Zhai}, \citenamefont
  {Zheng}, \citenamefont {Chi}, \citenamefont {Li}, \citenamefont {He},
  \citenamefont {Gong},\ and\ \citenamefont {Wang}}]{HypergraphResources}%
  \BibitemOpen
  \bibfield  {author} {\bibinfo {author} {\bibfnamefont {J.}~\bibnamefont
  {Huang}}, \bibinfo {author} {\bibfnamefont {X.}~\bibnamefont {Li}}, \bibinfo
  {author} {\bibfnamefont {X.}~\bibnamefont {Chen}}, \bibinfo {author}
  {\bibfnamefont {C.}~\bibnamefont {Zhai}}, \bibinfo {author} {\bibfnamefont
  {Y.}~\bibnamefont {Zheng}}, \bibinfo {author} {\bibfnamefont
  {Y.}~\bibnamefont {Chi}}, \bibinfo {author} {\bibfnamefont {Y.}~\bibnamefont
  {Li}}, \bibinfo {author} {\bibfnamefont {Q.}~\bibnamefont {He}}, \bibinfo
  {author} {\bibfnamefont {Q.}~\bibnamefont {Gong}},\ and\ \bibinfo {author}
  {\bibfnamefont {J.}~\bibnamefont {Wang}},\ }\href
  {https://doi.org/10.1038/s41467-024-46830-7} {\bibfield  {journal} {\bibinfo
  {journal} {Nat. Commun.}\ }\textbf {\bibinfo {volume} {15}},\ \bibinfo
  {pages} {2601} (\bibinfo {year} {2024})}\BibitemShut {NoStop}%
\bibitem [{\citenamefont {Krinner}\ \emph {et~al.}(2022)\citenamefont
  {Krinner}, \citenamefont {Lacroix}, \citenamefont {Remm}, \citenamefont
  {Di~Paolo}, \citenamefont {Genois}, \citenamefont {Leroux}, \citenamefont
  {Hellings}, \citenamefont {Lazar}, \citenamefont {Swiadek}, \citenamefont
  {Herrmann} \emph {et~al.}}]{KrinnerSurface}%
  \BibitemOpen
  \bibfield  {author} {\bibinfo {author} {\bibfnamefont {S.}~\bibnamefont
  {Krinner}}, \bibinfo {author} {\bibfnamefont {N.}~\bibnamefont {Lacroix}},
  \bibinfo {author} {\bibfnamefont {A.}~\bibnamefont {Remm}}, \bibinfo {author}
  {\bibfnamefont {A.}~\bibnamefont {Di~Paolo}}, \bibinfo {author}
  {\bibfnamefont {E.}~\bibnamefont {Genois}}, \bibinfo {author} {\bibfnamefont
  {C.}~\bibnamefont {Leroux}}, \bibinfo {author} {\bibfnamefont
  {C.}~\bibnamefont {Hellings}}, \bibinfo {author} {\bibfnamefont
  {S.}~\bibnamefont {Lazar}}, \bibinfo {author} {\bibfnamefont
  {F.}~\bibnamefont {Swiadek}}, \bibinfo {author} {\bibfnamefont
  {J.}~\bibnamefont {Herrmann}}, \emph {et~al.},\ }\href
  {https://doi.org/10.1038/s41586-022-04566-8} {\bibfield  {journal} {\bibinfo
  {journal} {Nature}\ }\textbf {\bibinfo {volume} {605}},\ \bibinfo {pages}
  {669} (\bibinfo {year} {2022})}\BibitemShut {NoStop}%
\bibitem [{\citenamefont {{Google Quantum AI}}(2023)}]{AcharyaScale}%
  \BibitemOpen
  \bibfield  {author} {\bibinfo {author} {\bibnamefont {{Google Quantum AI}}},\
  }\href {https://doi.org/10.1038/s41586-022-05434-1} {\bibfield  {journal}
  {\bibinfo  {journal} {Nature}\ }\textbf {\bibinfo {volume} {614}},\ \bibinfo
  {pages} {676} (\bibinfo {year} {2023})}\BibitemShut {NoStop}%
\bibitem [{\citenamefont {{Google Quantum AI and
  Collaborators}}(2025{\natexlab{a}})}]{AcharyaThreshold}%
  \BibitemOpen
  \bibfield  {author} {\bibinfo {author} {\bibnamefont {{Google Quantum AI and
  Collaborators}}},\ }\href {https://doi.org/10.1038/s41586-024-08449-y}
  {\bibfield  {journal} {\bibinfo  {journal} {Nature}\ }\textbf {\bibinfo
  {volume} {638}},\ \bibinfo {pages} {920} (\bibinfo {year}
  {2025}{\natexlab{a}})}\BibitemShut {NoStop}%
\bibitem [{\citenamefont {Sivak}\ \emph {et~al.}(2023)\citenamefont {Sivak},
  \citenamefont {Eickbusch}, \citenamefont {Royer}, \citenamefont {Singh},
  \citenamefont {Tsioutsios}, \citenamefont {Ganjam}, \citenamefont {Miano},
  \citenamefont {Brock}, \citenamefont {Ding}, \citenamefont {Frunzio} \emph
  {et~al.}}]{SivakRealtime}%
  \BibitemOpen
  \bibfield  {author} {\bibinfo {author} {\bibfnamefont {V.~V.}\ \bibnamefont
  {Sivak}}, \bibinfo {author} {\bibfnamefont {A.}~\bibnamefont {Eickbusch}},
  \bibinfo {author} {\bibfnamefont {B.}~\bibnamefont {Royer}}, \bibinfo
  {author} {\bibfnamefont {S.}~\bibnamefont {Singh}}, \bibinfo {author}
  {\bibfnamefont {I.}~\bibnamefont {Tsioutsios}}, \bibinfo {author}
  {\bibfnamefont {S.}~\bibnamefont {Ganjam}}, \bibinfo {author} {\bibfnamefont
  {A.}~\bibnamefont {Miano}}, \bibinfo {author} {\bibfnamefont {B.~L.}\
  \bibnamefont {Brock}}, \bibinfo {author} {\bibfnamefont {A.~Z.}\ \bibnamefont
  {Ding}}, \bibinfo {author} {\bibfnamefont {L.}~\bibnamefont {Frunzio}}, \emph
  {et~al.},\ }\href {https://doi.org/10.1038/s41586-023-05782-6} {\bibfield
  {journal} {\bibinfo  {journal} {Nature}\ }\textbf {\bibinfo {volume} {616}},\
  \bibinfo {pages} {50} (\bibinfo {year} {2023})}\BibitemShut {NoStop}%
\bibitem [{\citenamefont {Miao}\ \emph {et~al.}(2023)\citenamefont {Miao},
  \citenamefont {McEwen}, \citenamefont {Atalaya}, \citenamefont {Kafri},
  \citenamefont {Pryadko}, \citenamefont {Bengtsson}, \citenamefont {Opremcak},
  \citenamefont {Satzinger}, \citenamefont {Chen}, \citenamefont {Klimov} \emph
  {et~al.}}]{MiaoLeakage}%
  \BibitemOpen
  \bibfield  {author} {\bibinfo {author} {\bibfnamefont {K.~C.}\ \bibnamefont
  {Miao}}, \bibinfo {author} {\bibfnamefont {M.}~\bibnamefont {McEwen}},
  \bibinfo {author} {\bibfnamefont {J.}~\bibnamefont {Atalaya}}, \bibinfo
  {author} {\bibfnamefont {D.}~\bibnamefont {Kafri}}, \bibinfo {author}
  {\bibfnamefont {L.~P.}\ \bibnamefont {Pryadko}}, \bibinfo {author}
  {\bibfnamefont {A.}~\bibnamefont {Bengtsson}}, \bibinfo {author}
  {\bibfnamefont {A.}~\bibnamefont {Opremcak}}, \bibinfo {author}
  {\bibfnamefont {K.~J.}\ \bibnamefont {Satzinger}}, \bibinfo {author}
  {\bibfnamefont {Z.}~\bibnamefont {Chen}}, \bibinfo {author} {\bibfnamefont
  {P.~V.}\ \bibnamefont {Klimov}}, \emph {et~al.},\ }\href
  {https://doi.org/10.1038/s41567-023-02226-w} {\bibfield  {journal} {\bibinfo
  {journal} {Nat. Phys.}\ }\textbf {\bibinfo {volume} {19}},\ \bibinfo {pages}
  {1780} (\bibinfo {year} {2023})}\BibitemShut {NoStop}%
\bibitem [{\citenamefont {Iaia}\ \emph {et~al.}(2022)\citenamefont {Iaia},
  \citenamefont {Ku}, \citenamefont {Ballard}, \citenamefont {Larson},
  \citenamefont {Yelton}, \citenamefont {Liu}, \citenamefont {Patel},
  \citenamefont {McDermott},\ and\ \citenamefont
  {Plourde}}]{PhononCorrelations}%
  \BibitemOpen
  \bibfield  {author} {\bibinfo {author} {\bibfnamefont {V.}~\bibnamefont
  {Iaia}}, \bibinfo {author} {\bibfnamefont {J.}~\bibnamefont {Ku}}, \bibinfo
  {author} {\bibfnamefont {A.}~\bibnamefont {Ballard}}, \bibinfo {author}
  {\bibfnamefont {C.~P.}\ \bibnamefont {Larson}}, \bibinfo {author}
  {\bibfnamefont {E.}~\bibnamefont {Yelton}}, \bibinfo {author} {\bibfnamefont
  {C.~H.}\ \bibnamefont {Liu}}, \bibinfo {author} {\bibfnamefont
  {S.}~\bibnamefont {Patel}}, \bibinfo {author} {\bibfnamefont
  {R.}~\bibnamefont {McDermott}},\ and\ \bibinfo {author} {\bibfnamefont
  {B.~L.~T.}\ \bibnamefont {Plourde}},\ }\href
  {https://doi.org/10.1038/s41467-022-33997-0} {\bibfield  {journal} {\bibinfo
  {journal} {Nat. Commun.}\ }\textbf {\bibinfo {volume} {13}},\ \bibinfo
  {pages} {6425} (\bibinfo {year} {2022})}\BibitemShut {NoStop}%
\bibitem [{\citenamefont {Marsh}\ \emph {et~al.}(2025)\citenamefont {Marsh},
  \citenamefont {Schuller}, \citenamefont {Ji}, \citenamefont {Hunt},
  \citenamefont {Socolof}, \citenamefont {Bowman}, \citenamefont {Keeling},\
  and\ \citenamefont {Lev}}]{cavityglass}%
  \BibitemOpen
  \bibfield  {author} {\bibinfo {author} {\bibfnamefont {B.~P.}\ \bibnamefont
  {Marsh}}, \bibinfo {author} {\bibfnamefont {D.~A.}\ \bibnamefont {Schuller}},
  \bibinfo {author} {\bibfnamefont {Y.}~\bibnamefont {Ji}}, \bibinfo {author}
  {\bibfnamefont {H.~S.}\ \bibnamefont {Hunt}}, \bibinfo {author}
  {\bibfnamefont {G.~Z.}\ \bibnamefont {Socolof}}, \bibinfo {author}
  {\bibfnamefont {D.~P.}\ \bibnamefont {Bowman}}, \bibinfo {author}
  {\bibfnamefont {J.}~\bibnamefont {Keeling}},\ and\ \bibinfo {author}
  {\bibfnamefont {B.~L.}\ \bibnamefont {Lev}},\ }\href
  {https://doi.org/10.1103/x19r-pzyb} {\bibfield  {journal} {\bibinfo
  {journal} {Phys. Rev. Lett.}\ }\textbf {\bibinfo {volume} {135}},\ \bibinfo
  {pages} {160403} (\bibinfo {year} {2025})}\BibitemShut {NoStop}%
\bibitem [{\citenamefont {Kroeze}\ \emph {et~al.}(2025)\citenamefont {Kroeze},
  \citenamefont {Marsh}, \citenamefont {Atri~Schuller}, \citenamefont {Hunt},
  \citenamefont {Bourzutschky}, \citenamefont {Winer}, \citenamefont
  {Gopalakrishnan}, \citenamefont {Keeling},\ and\ \citenamefont
  {Lev}}]{replicaglass}%
  \BibitemOpen
  \bibfield  {author} {\bibinfo {author} {\bibfnamefont {R.~M.}\ \bibnamefont
  {Kroeze}}, \bibinfo {author} {\bibfnamefont {B.~P.}\ \bibnamefont {Marsh}},
  \bibinfo {author} {\bibfnamefont {D.}~\bibnamefont {Atri~Schuller}}, \bibinfo
  {author} {\bibfnamefont {H.~S.}\ \bibnamefont {Hunt}}, \bibinfo {author}
  {\bibfnamefont {A.~N.}\ \bibnamefont {Bourzutschky}}, \bibinfo {author}
  {\bibfnamefont {M.}~\bibnamefont {Winer}}, \bibinfo {author} {\bibfnamefont
  {S.}~\bibnamefont {Gopalakrishnan}}, \bibinfo {author} {\bibfnamefont
  {J.}~\bibnamefont {Keeling}},\ and\ \bibinfo {author} {\bibfnamefont {B.~L.}\
  \bibnamefont {Lev}},\ }\href {https://doi.org/10.1126/science.adu7710}
  {\bibfield  {journal} {\bibinfo  {journal} {Science}\ }\textbf {\bibinfo
  {volume} {389}},\ \bibinfo {pages} {1122} (\bibinfo {year}
  {2025})}\BibitemShut {NoStop}%
\bibitem [{\citenamefont {Shtanko}\ \emph {et~al.}(2025)\citenamefont
  {Shtanko}, \citenamefont {Wang}, \citenamefont {Zhang}, \citenamefont
  {Harle}, \citenamefont {Seif}, \citenamefont {Movassagh},\ and\ \citenamefont
  {Minev}}]{localintegrability}%
  \BibitemOpen
  \bibfield  {author} {\bibinfo {author} {\bibfnamefont {O.}~\bibnamefont
  {Shtanko}}, \bibinfo {author} {\bibfnamefont {D.~S.}\ \bibnamefont {Wang}},
  \bibinfo {author} {\bibfnamefont {H.}~\bibnamefont {Zhang}}, \bibinfo
  {author} {\bibfnamefont {N.}~\bibnamefont {Harle}}, \bibinfo {author}
  {\bibfnamefont {A.}~\bibnamefont {Seif}}, \bibinfo {author} {\bibfnamefont
  {R.}~\bibnamefont {Movassagh}},\ and\ \bibinfo {author} {\bibfnamefont
  {Z.}~\bibnamefont {Minev}},\ }\href
  {https://doi.org/10.1038/s41467-025-57623-x} {\bibfield  {journal} {\bibinfo
  {journal} {Nat. Commun.}\ }\textbf {\bibinfo {volume} {16}},\ \bibinfo
  {pages} {2552} (\bibinfo {year} {2025})}\BibitemShut {NoStop}%
\bibitem [{\citenamefont {Zhang}\ \emph
  {et~al.}(2022{\natexlab{a}})\citenamefont {Zhang}, \citenamefont {Jiang},
  \citenamefont {Deng}, \citenamefont {Wang}, \citenamefont {Chen},
  \citenamefont {Zhang}, \citenamefont {Ren}, \citenamefont {Dong},
  \citenamefont {Xu}, \citenamefont {Gao} \emph {et~al.}}]{floquetedges}%
  \BibitemOpen
  \bibfield  {author} {\bibinfo {author} {\bibfnamefont {X.}~\bibnamefont
  {Zhang}}, \bibinfo {author} {\bibfnamefont {W.}~\bibnamefont {Jiang}},
  \bibinfo {author} {\bibfnamefont {J.}~\bibnamefont {Deng}}, \bibinfo {author}
  {\bibfnamefont {K.}~\bibnamefont {Wang}}, \bibinfo {author} {\bibfnamefont
  {J.}~\bibnamefont {Chen}}, \bibinfo {author} {\bibfnamefont {P.}~\bibnamefont
  {Zhang}}, \bibinfo {author} {\bibfnamefont {W.}~\bibnamefont {Ren}}, \bibinfo
  {author} {\bibfnamefont {H.}~\bibnamefont {Dong}}, \bibinfo {author}
  {\bibfnamefont {S.}~\bibnamefont {Xu}}, \bibinfo {author} {\bibfnamefont
  {Y.}~\bibnamefont {Gao}}, \emph {et~al.},\ }\href
  {https://doi.org/10.1038/s41586-022-04854-3} {\bibfield  {journal} {\bibinfo
  {journal} {Nature}\ }\textbf {\bibinfo {volume} {607}},\ \bibinfo {pages}
  {468} (\bibinfo {year} {2022}{\natexlab{a}})}\BibitemShut {NoStop}%
\bibitem [{\citenamefont {Wu}\ \emph {et~al.}(2024)\citenamefont {Wu},
  \citenamefont {Wang}, \citenamefont {Yang}, \citenamefont {Gao},
  \citenamefont {Liang}, \citenamefont {Tey}, \citenamefont {Li}, \citenamefont
  {Pohl},\ and\ \citenamefont {You}}]{rydbergtime}%
  \BibitemOpen
  \bibfield  {author} {\bibinfo {author} {\bibfnamefont {X.}~\bibnamefont
  {Wu}}, \bibinfo {author} {\bibfnamefont {Z.}~\bibnamefont {Wang}}, \bibinfo
  {author} {\bibfnamefont {F.}~\bibnamefont {Yang}}, \bibinfo {author}
  {\bibfnamefont {R.}~\bibnamefont {Gao}}, \bibinfo {author} {\bibfnamefont
  {C.}~\bibnamefont {Liang}}, \bibinfo {author} {\bibfnamefont {M.~K.}\
  \bibnamefont {Tey}}, \bibinfo {author} {\bibfnamefont {X.}~\bibnamefont
  {Li}}, \bibinfo {author} {\bibfnamefont {T.}~\bibnamefont {Pohl}},\ and\
  \bibinfo {author} {\bibfnamefont {L.}~\bibnamefont {You}},\ }\href
  {https://doi.org/10.1038/s41567-024-02542-9} {\bibfield  {journal} {\bibinfo
  {journal} {Nat. Phys.}\ }\textbf {\bibinfo {volume} {20}},\ \bibinfo {pages}
  {1389} (\bibinfo {year} {2024})}\BibitemShut {NoStop}%
\bibitem [{\citenamefont {Li}\ \emph {et~al.}(2024)\citenamefont {Li},
  \citenamefont {Zhou}, \citenamefont {Wu}, \citenamefont {Peng}, \citenamefont
  {Zhang}, \citenamefont {Fu}, \citenamefont {Zhang}, \citenamefont {Zheng},
  \citenamefont {Zhang}, \citenamefont {Zhai} \emph {et~al.}}]{randomquench}%
  \BibitemOpen
  \bibfield  {author} {\bibinfo {author} {\bibfnamefont {Y.}~\bibnamefont
  {Li}}, \bibinfo {author} {\bibfnamefont {T.-G.}\ \bibnamefont {Zhou}},
  \bibinfo {author} {\bibfnamefont {Z.}~\bibnamefont {Wu}}, \bibinfo {author}
  {\bibfnamefont {P.}~\bibnamefont {Peng}}, \bibinfo {author} {\bibfnamefont
  {S.}~\bibnamefont {Zhang}}, \bibinfo {author} {\bibfnamefont
  {R.}~\bibnamefont {Fu}}, \bibinfo {author} {\bibfnamefont {R.}~\bibnamefont
  {Zhang}}, \bibinfo {author} {\bibfnamefont {W.}~\bibnamefont {Zheng}},
  \bibinfo {author} {\bibfnamefont {P.}~\bibnamefont {Zhang}}, \bibinfo
  {author} {\bibfnamefont {H.}~\bibnamefont {Zhai}}, \emph {et~al.},\ }\href
  {https://doi.org/10.1038/s41567-024-02664-0} {\bibfield  {journal} {\bibinfo
  {journal} {Nat. Phys.}\ }\textbf {\bibinfo {volume} {20}},\ \bibinfo {pages}
  {1966} (\bibinfo {year} {2024})}\BibitemShut {NoStop}%
\bibitem [{\citenamefont {Manetsch}\ \emph {et~al.}(2025)\citenamefont
  {Manetsch}, \citenamefont {Nomura}, \citenamefont {Bataille}, \citenamefont
  {Lv}, \citenamefont {Leung},\ and\ \citenamefont
  {Endres}}]{ensembledephasing}%
  \BibitemOpen
  \bibfield  {author} {\bibinfo {author} {\bibfnamefont {H.~J.}\ \bibnamefont
  {Manetsch}}, \bibinfo {author} {\bibfnamefont {G.}~\bibnamefont {Nomura}},
  \bibinfo {author} {\bibfnamefont {E.}~\bibnamefont {Bataille}}, \bibinfo
  {author} {\bibfnamefont {X.}~\bibnamefont {Lv}}, \bibinfo {author}
  {\bibfnamefont {K.~H.}\ \bibnamefont {Leung}},\ and\ \bibinfo {author}
  {\bibfnamefont {M.}~\bibnamefont {Endres}},\ }\href
  {https://doi.org/10.1038/s41586-025-09641-4} {\bibfield  {journal} {\bibinfo
  {journal} {Nature}\ }\textbf {\bibinfo {volume} {647}},\ \bibinfo {pages}
  {60} (\bibinfo {year} {2025})}\BibitemShut {NoStop}%
\bibitem [{\citenamefont {Chen}\ \emph {et~al.}(2023)\citenamefont {Chen},
  \citenamefont {Bornet}, \citenamefont {Bintz}, \citenamefont {Emperauger},
  \citenamefont {Leclerc}, \citenamefont {Liu}, \citenamefont {Scholl},
  \citenamefont {Barredo}, \citenamefont {Hauschild}, \citenamefont
  {Chatterjee} \emph {et~al.}}]{chenxy}%
  \BibitemOpen
  \bibfield  {author} {\bibinfo {author} {\bibfnamefont {C.}~\bibnamefont
  {Chen}}, \bibinfo {author} {\bibfnamefont {G.}~\bibnamefont {Bornet}},
  \bibinfo {author} {\bibfnamefont {M.}~\bibnamefont {Bintz}}, \bibinfo
  {author} {\bibfnamefont {G.}~\bibnamefont {Emperauger}}, \bibinfo {author}
  {\bibfnamefont {L.}~\bibnamefont {Leclerc}}, \bibinfo {author} {\bibfnamefont
  {V.~S.}\ \bibnamefont {Liu}}, \bibinfo {author} {\bibfnamefont
  {P.}~\bibnamefont {Scholl}}, \bibinfo {author} {\bibfnamefont
  {D.}~\bibnamefont {Barredo}}, \bibinfo {author} {\bibfnamefont
  {J.}~\bibnamefont {Hauschild}}, \bibinfo {author} {\bibfnamefont
  {S.}~\bibnamefont {Chatterjee}}, \emph {et~al.},\ }\href
  {https://doi.org/10.1038/s41586-023-05859-2} {\bibfield  {journal} {\bibinfo
  {journal} {Nature}\ }\textbf {\bibinfo {volume} {616}},\ \bibinfo {pages}
  {691} (\bibinfo {year} {2023})}\BibitemShut {NoStop}%
\bibitem [{\citenamefont {Labeyrie}\ \emph {et~al.}(2024)\citenamefont
  {Labeyrie}, \citenamefont {Walker}, \citenamefont {Robb}, \citenamefont
  {Kaiser},\ and\ \citenamefont {Ackemann}}]{slidingsdw}%
  \BibitemOpen
  \bibfield  {author} {\bibinfo {author} {\bibfnamefont {G.}~\bibnamefont
  {Labeyrie}}, \bibinfo {author} {\bibfnamefont {J.~G.~M.}\ \bibnamefont
  {Walker}}, \bibinfo {author} {\bibfnamefont {G.~R.~M.}\ \bibnamefont {Robb}},
  \bibinfo {author} {\bibfnamefont {R.}~\bibnamefont {Kaiser}},\ and\ \bibinfo
  {author} {\bibfnamefont {T.}~\bibnamefont {Ackemann}},\ }\href
  {https://doi.org/10.1103/PhysRevLett.132.143402} {\bibfield  {journal}
  {\bibinfo  {journal} {Phys. Rev. Lett.}\ }\textbf {\bibinfo {volume} {132}},\
  \bibinfo {pages} {143402} (\bibinfo {year} {2024})}\BibitemShut {NoStop}%
\bibitem [{\citenamefont {Xu}\ \emph {et~al.}(2023)\citenamefont {Xu},
  \citenamefont {Kendrick}, \citenamefont {Kale}, \citenamefont {Gang},
  \citenamefont {Ji}, \citenamefont {Scalettar}, \citenamefont {Lebrat},\ and\
  \citenamefont {Greiner}}]{frustrationhubbard}%
  \BibitemOpen
  \bibfield  {author} {\bibinfo {author} {\bibfnamefont {M.}~\bibnamefont
  {Xu}}, \bibinfo {author} {\bibfnamefont {L.~H.}\ \bibnamefont {Kendrick}},
  \bibinfo {author} {\bibfnamefont {A.}~\bibnamefont {Kale}}, \bibinfo {author}
  {\bibfnamefont {Y.}~\bibnamefont {Gang}}, \bibinfo {author} {\bibfnamefont
  {G.}~\bibnamefont {Ji}}, \bibinfo {author} {\bibfnamefont {R.~T.}\
  \bibnamefont {Scalettar}}, \bibinfo {author} {\bibfnamefont {M.}~\bibnamefont
  {Lebrat}},\ and\ \bibinfo {author} {\bibfnamefont {M.}~\bibnamefont
  {Greiner}},\ }\href {https://doi.org/10.1038/s41586-023-06280-5} {\bibfield
  {journal} {\bibinfo  {journal} {Nature}\ }\textbf {\bibinfo {volume} {620}},\
  \bibinfo {pages} {971} (\bibinfo {year} {2023})}\BibitemShut {NoStop}%
\bibitem [{\citenamefont {Bourgund}\ \emph {et~al.}(2025)\citenamefont
  {Bourgund}, \citenamefont {Chalopin}, \citenamefont {Bojovi{\'{c}}},
  \citenamefont {Schl{\"{o}}mer}, \citenamefont {Wang}, \citenamefont {Franz},
  \citenamefont {Hirthe}, \citenamefont {Bohrdt}, \citenamefont {Grusdt},
  \citenamefont {Bloch} \emph {et~al.}}]{mixdstripes}%
  \BibitemOpen
  \bibfield  {author} {\bibinfo {author} {\bibfnamefont {D.}~\bibnamefont
  {Bourgund}}, \bibinfo {author} {\bibfnamefont {T.}~\bibnamefont {Chalopin}},
  \bibinfo {author} {\bibfnamefont {P.}~\bibnamefont {Bojovi{\'{c}}}}, \bibinfo
  {author} {\bibfnamefont {H.}~\bibnamefont {Schl{\"{o}}mer}}, \bibinfo
  {author} {\bibfnamefont {S.}~\bibnamefont {Wang}}, \bibinfo {author}
  {\bibfnamefont {T.}~\bibnamefont {Franz}}, \bibinfo {author} {\bibfnamefont
  {S.}~\bibnamefont {Hirthe}}, \bibinfo {author} {\bibfnamefont
  {A.}~\bibnamefont {Bohrdt}}, \bibinfo {author} {\bibfnamefont
  {F.}~\bibnamefont {Grusdt}}, \bibinfo {author} {\bibfnamefont
  {I.}~\bibnamefont {Bloch}}, \emph {et~al.},\ }\href
  {https://doi.org/10.1038/s41586-024-08270-7} {\bibfield  {journal} {\bibinfo
  {journal} {Nature}\ }\textbf {\bibinfo {volume} {637}},\ \bibinfo {pages}
  {57} (\bibinfo {year} {2025})}\BibitemShut {NoStop}%
\bibitem [{\citenamefont {Karamlou}\ \emph {et~al.}(2024)\citenamefont
  {Karamlou}, \citenamefont {Rosen}, \citenamefont {Muschinske}, \citenamefont
  {Barrett}, \citenamefont {Di~Paolo}, \citenamefont {Ding}, \citenamefont
  {Harrington}, \citenamefont {Hays}, \citenamefont {Das}, \citenamefont {Kim}
  \emph {et~al.}}]{KaramlouEntropy}%
  \BibitemOpen
  \bibfield  {author} {\bibinfo {author} {\bibfnamefont {A.~H.}\ \bibnamefont
  {Karamlou}}, \bibinfo {author} {\bibfnamefont {I.~T.}\ \bibnamefont {Rosen}},
  \bibinfo {author} {\bibfnamefont {S.~E.}\ \bibnamefont {Muschinske}},
  \bibinfo {author} {\bibfnamefont {C.~N.}\ \bibnamefont {Barrett}}, \bibinfo
  {author} {\bibfnamefont {A.}~\bibnamefont {Di~Paolo}}, \bibinfo {author}
  {\bibfnamefont {L.}~\bibnamefont {Ding}}, \bibinfo {author} {\bibfnamefont
  {P.~M.}\ \bibnamefont {Harrington}}, \bibinfo {author} {\bibfnamefont
  {M.}~\bibnamefont {Hays}}, \bibinfo {author} {\bibfnamefont {R.}~\bibnamefont
  {Das}}, \bibinfo {author} {\bibfnamefont {D.~K.}\ \bibnamefont {Kim}}, \emph
  {et~al.},\ }\href {https://doi.org/10.1038/s41586-024-07325-z} {\bibfield
  {journal} {\bibinfo  {journal} {Nature}\ }\textbf {\bibinfo {volume} {629}},\
  \bibinfo {pages} {561} (\bibinfo {year} {2024})}\BibitemShut {NoStop}%
\bibitem [{\citenamefont {Joshi}\ \emph {et~al.}(2023)\citenamefont {Joshi},
  \citenamefont {Kokail}, \citenamefont {van Bijnen}, \citenamefont {Kranzl},
  \citenamefont {Zache}, \citenamefont {Blatt}, \citenamefont {Roos},\ and\
  \citenamefont {Zoller}}]{JoshiHamiltonian}%
  \BibitemOpen
  \bibfield  {author} {\bibinfo {author} {\bibfnamefont {M.~K.}\ \bibnamefont
  {Joshi}}, \bibinfo {author} {\bibfnamefont {C.}~\bibnamefont {Kokail}},
  \bibinfo {author} {\bibfnamefont {R.}~\bibnamefont {van Bijnen}}, \bibinfo
  {author} {\bibfnamefont {F.}~\bibnamefont {Kranzl}}, \bibinfo {author}
  {\bibfnamefont {T.~V.}\ \bibnamefont {Zache}}, \bibinfo {author}
  {\bibfnamefont {R.}~\bibnamefont {Blatt}}, \bibinfo {author} {\bibfnamefont
  {C.~F.}\ \bibnamefont {Roos}},\ and\ \bibinfo {author} {\bibfnamefont
  {P.}~\bibnamefont {Zoller}},\ }\href
  {https://doi.org/10.1038/s41586-023-06768-0} {\bibfield  {journal} {\bibinfo
  {journal} {Nature}\ }\textbf {\bibinfo {volume} {624}},\ \bibinfo {pages}
  {539} (\bibinfo {year} {2023})}\BibitemShut {NoStop}%
\bibitem [{\citenamefont {Bornet}\ \emph {et~al.}(2024)\citenamefont {Bornet},
  \citenamefont {Emperauger}, \citenamefont {Chen}, \citenamefont {Machado},
  \citenamefont {Chern}, \citenamefont {Leclerc}, \citenamefont {G{\'{e}}ly},
  \citenamefont {Chew}, \citenamefont {Barredo}, \citenamefont {Lahaye} \emph
  {et~al.}}]{bornetlocal}%
  \BibitemOpen
  \bibfield  {author} {\bibinfo {author} {\bibfnamefont {G.}~\bibnamefont
  {Bornet}}, \bibinfo {author} {\bibfnamefont {G.}~\bibnamefont {Emperauger}},
  \bibinfo {author} {\bibfnamefont {C.}~\bibnamefont {Chen}}, \bibinfo {author}
  {\bibfnamefont {F.}~\bibnamefont {Machado}}, \bibinfo {author} {\bibfnamefont
  {S.}~\bibnamefont {Chern}}, \bibinfo {author} {\bibfnamefont
  {L.}~\bibnamefont {Leclerc}}, \bibinfo {author} {\bibfnamefont
  {B.}~\bibnamefont {G{\'{e}}ly}}, \bibinfo {author} {\bibfnamefont {Y.~T.}\
  \bibnamefont {Chew}}, \bibinfo {author} {\bibfnamefont {D.}~\bibnamefont
  {Barredo}}, \bibinfo {author} {\bibfnamefont {T.}~\bibnamefont {Lahaye}},
  \emph {et~al.},\ }\href {https://doi.org/10.1103/PhysRevLett.132.263601}
  {\bibfield  {journal} {\bibinfo  {journal} {Phys. Rev. Lett.}\ }\textbf
  {\bibinfo {volume} {132}},\ \bibinfo {pages} {263601} (\bibinfo {year}
  {2024})}\BibitemShut {NoStop}%
\bibitem [{\citenamefont {Bornet}\ \emph {et~al.}(2023)\citenamefont {Bornet},
  \citenamefont {Emperauger}, \citenamefont {Chen}, \citenamefont {Ye},
  \citenamefont {Block}, \citenamefont {Bintz}, \citenamefont {Boyd},
  \citenamefont {Barredo}, \citenamefont {Comparin}, \citenamefont {Mezzacapo}
  \emph {et~al.}}]{bornetsqueeze}%
  \BibitemOpen
  \bibfield  {author} {\bibinfo {author} {\bibfnamefont {G.}~\bibnamefont
  {Bornet}}, \bibinfo {author} {\bibfnamefont {G.}~\bibnamefont {Emperauger}},
  \bibinfo {author} {\bibfnamefont {C.}~\bibnamefont {Chen}}, \bibinfo {author}
  {\bibfnamefont {B.}~\bibnamefont {Ye}}, \bibinfo {author} {\bibfnamefont
  {M.}~\bibnamefont {Block}}, \bibinfo {author} {\bibfnamefont
  {M.}~\bibnamefont {Bintz}}, \bibinfo {author} {\bibfnamefont {J.~A.}\
  \bibnamefont {Boyd}}, \bibinfo {author} {\bibfnamefont {D.}~\bibnamefont
  {Barredo}}, \bibinfo {author} {\bibfnamefont {T.}~\bibnamefont {Comparin}},
  \bibinfo {author} {\bibfnamefont {F.}~\bibnamefont {Mezzacapo}}, \emph
  {et~al.},\ }\href {https://doi.org/10.1038/s41586-023-06414-9} {\bibfield
  {journal} {\bibinfo  {journal} {Nature}\ }\textbf {\bibinfo {volume} {621}},\
  \bibinfo {pages} {728} (\bibinfo {year} {2023})}\BibitemShut {NoStop}%
\bibitem [{\citenamefont {Bao}\ \emph {et~al.}(2023)\citenamefont {Bao},
  \citenamefont {Yu}, \citenamefont {Anderegg}, \citenamefont {Chae},
  \citenamefont {Ketterle}, \citenamefont {Ni},\ and\ \citenamefont
  {Doyle}}]{baodipolar}%
  \BibitemOpen
  \bibfield  {author} {\bibinfo {author} {\bibfnamefont {Y.}~\bibnamefont
  {Bao}}, \bibinfo {author} {\bibfnamefont {S.~S.}\ \bibnamefont {Yu}},
  \bibinfo {author} {\bibfnamefont {L.}~\bibnamefont {Anderegg}}, \bibinfo
  {author} {\bibfnamefont {E.}~\bibnamefont {Chae}}, \bibinfo {author}
  {\bibfnamefont {W.}~\bibnamefont {Ketterle}}, \bibinfo {author}
  {\bibfnamefont {K.-K.}\ \bibnamefont {Ni}},\ and\ \bibinfo {author}
  {\bibfnamefont {J.~M.}\ \bibnamefont {Doyle}},\ }\href
  {https://doi.org/10.1126/science.adf8999} {\bibfield  {journal} {\bibinfo
  {journal} {Science}\ }\textbf {\bibinfo {volume} {382}},\ \bibinfo {pages}
  {1138} (\bibinfo {year} {2023})}\BibitemShut {NoStop}%
\bibitem [{\citenamefont {Holland}\ \emph {et~al.}(2023)\citenamefont
  {Holland}, \citenamefont {Lu},\ and\ \citenamefont {Cheuk}}]{hollanddemand}%
  \BibitemOpen
  \bibfield  {author} {\bibinfo {author} {\bibfnamefont {C.~M.}\ \bibnamefont
  {Holland}}, \bibinfo {author} {\bibfnamefont {Y.}~\bibnamefont {Lu}},\ and\
  \bibinfo {author} {\bibfnamefont {L.~W.}\ \bibnamefont {Cheuk}},\ }\href
  {https://doi.org/10.1126/science.adf4272} {\bibfield  {journal} {\bibinfo
  {journal} {Science}\ }\textbf {\bibinfo {volume} {382}},\ \bibinfo {pages}
  {1143} (\bibinfo {year} {2023})}\BibitemShut {NoStop}%
\bibitem [{\citenamefont {Ruttley}\ \emph {et~al.}(2025)\citenamefont
  {Ruttley}, \citenamefont {Hepworth}, \citenamefont {Guttridge},\ and\
  \citenamefont {Cornish}}]{molecularcoherence}%
  \BibitemOpen
  \bibfield  {author} {\bibinfo {author} {\bibfnamefont {D.~K.}\ \bibnamefont
  {Ruttley}}, \bibinfo {author} {\bibfnamefont {T.~R.}\ \bibnamefont
  {Hepworth}}, \bibinfo {author} {\bibfnamefont {A.}~\bibnamefont
  {Guttridge}},\ and\ \bibinfo {author} {\bibfnamefont {S.~L.}\ \bibnamefont
  {Cornish}},\ }\href {https://doi.org/10.1038/s41586-024-08365-1} {\bibfield
  {journal} {\bibinfo  {journal} {Nature}\ }\textbf {\bibinfo {volume} {637}},\
  \bibinfo {pages} {827} (\bibinfo {year} {2025})}\BibitemShut {NoStop}%
\bibitem [{\citenamefont {Masson}\ and\ \citenamefont
  {Asenjo-Garcia}(2022)}]{superradiantarrays}%
  \BibitemOpen
  \bibfield  {author} {\bibinfo {author} {\bibfnamefont {S.~J.}\ \bibnamefont
  {Masson}}\ and\ \bibinfo {author} {\bibfnamefont {A.}~\bibnamefont
  {Asenjo-Garcia}},\ }\href {https://doi.org/10.1038/s41467-022-29805-4}
  {\bibfield  {journal} {\bibinfo  {journal} {Nat. Commun.}\ }\textbf {\bibinfo
  {volume} {13}},\ \bibinfo {pages} {2285} (\bibinfo {year}
  {2022})}\BibitemShut {NoStop}%
\bibitem [{\citenamefont {Pennetta}\ \emph {et~al.}(2022)\citenamefont
  {Pennetta}, \citenamefont {Lechner}, \citenamefont {Blaha}, \citenamefont
  {Rauschenbeutel}, \citenamefont {Schneeweiss},\ and\ \citenamefont
  {Volz}}]{brighdark}%
  \BibitemOpen
  \bibfield  {author} {\bibinfo {author} {\bibfnamefont {R.}~\bibnamefont
  {Pennetta}}, \bibinfo {author} {\bibfnamefont {D.}~\bibnamefont {Lechner}},
  \bibinfo {author} {\bibfnamefont {M.}~\bibnamefont {Blaha}}, \bibinfo
  {author} {\bibfnamefont {A.}~\bibnamefont {Rauschenbeutel}}, \bibinfo
  {author} {\bibfnamefont {P.}~\bibnamefont {Schneeweiss}},\ and\ \bibinfo
  {author} {\bibfnamefont {J.}~\bibnamefont {Volz}},\ }\href
  {https://doi.org/10.1103/PhysRevLett.128.203601} {\bibfield  {journal}
  {\bibinfo  {journal} {Phys. Rev. Lett.}\ }\textbf {\bibinfo {volume} {128}},\
  \bibinfo {pages} {203601} (\bibinfo {year} {2022})}\BibitemShut {NoStop}%
\bibitem [{\citenamefont {Kim}\ \emph {et~al.}(2025{\natexlab{a}})\citenamefont
  {Kim}, \citenamefont {Lanuza},\ and\ \citenamefont
  {Schneble}}]{matterradiance}%
  \BibitemOpen
  \bibfield  {author} {\bibinfo {author} {\bibfnamefont {Y.}~\bibnamefont
  {Kim}}, \bibinfo {author} {\bibfnamefont {A.}~\bibnamefont {Lanuza}},\ and\
  \bibinfo {author} {\bibfnamefont {D.}~\bibnamefont {Schneble}},\ }\href
  {https://doi.org/10.1038/s41567-024-02676-w} {\bibfield  {journal} {\bibinfo
  {journal} {Nat. Phys.}\ }\textbf {\bibinfo {volume} {21}},\ \bibinfo {pages}
  {70} (\bibinfo {year} {2025}{\natexlab{a}})}\BibitemShut {NoStop}%
\bibitem [{\citenamefont {Sun}\ \emph {et~al.}(2025)\citenamefont {Sun},
  \citenamefont {Kang}, \citenamefont {Nuomin}, \citenamefont {Schwartz},
  \citenamefont {Beratan}, \citenamefont {Brown},\ and\ \citenamefont
  {Kim}}]{engineeredbath}%
  \BibitemOpen
  \bibfield  {author} {\bibinfo {author} {\bibfnamefont {K.}~\bibnamefont
  {Sun}}, \bibinfo {author} {\bibfnamefont {M.}~\bibnamefont {Kang}}, \bibinfo
  {author} {\bibfnamefont {H.}~\bibnamefont {Nuomin}}, \bibinfo {author}
  {\bibfnamefont {G.}~\bibnamefont {Schwartz}}, \bibinfo {author}
  {\bibfnamefont {D.~N.}\ \bibnamefont {Beratan}}, \bibinfo {author}
  {\bibfnamefont {K.~R.}\ \bibnamefont {Brown}},\ and\ \bibinfo {author}
  {\bibfnamefont {J.}~\bibnamefont {Kim}},\ }\href
  {https://doi.org/10.1038/s41467-025-59296-y} {\bibfield  {journal} {\bibinfo
  {journal} {Nat. Commun.}\ }\textbf {\bibinfo {volume} {16}},\ \bibinfo
  {pages} {4042} (\bibinfo {year} {2025})}\BibitemShut {NoStop}%
\bibitem [{\citenamefont {Ferioli}\ \emph {et~al.}(2023)\citenamefont
  {Ferioli}, \citenamefont {Glicenstein}, \citenamefont {Ferrier-Barbut},\ and\
  \citenamefont {Browaeys}}]{freespace2023}%
  \BibitemOpen
  \bibfield  {author} {\bibinfo {author} {\bibfnamefont {G.}~\bibnamefont
  {Ferioli}}, \bibinfo {author} {\bibfnamefont {A.}~\bibnamefont
  {Glicenstein}}, \bibinfo {author} {\bibfnamefont {I.}~\bibnamefont
  {Ferrier-Barbut}},\ and\ \bibinfo {author} {\bibfnamefont {A.}~\bibnamefont
  {Browaeys}},\ }\href {https://doi.org/10.1038/s41567-023-02064-w} {\bibfield
  {journal} {\bibinfo  {journal} {Nat. Phys.}\ }\textbf {\bibinfo {volume}
  {19}},\ \bibinfo {pages} {1345} (\bibinfo {year} {2023})}\BibitemShut
  {NoStop}%
\bibitem [{\citenamefont {Agarwal}\ \emph {et~al.}(2024)\citenamefont
  {Agarwal}, \citenamefont {Chaparro}, \citenamefont {Barberena}, \citenamefont
  {Pi{\~{n}}eiro~Orioli}, \citenamefont {Ferioli}, \citenamefont {Pancaldi},
  \citenamefont {Ferrier-Barbut}, \citenamefont {Browaeys},\ and\ \citenamefont
  {Rey}}]{directionalsr2024}%
  \BibitemOpen
  \bibfield  {author} {\bibinfo {author} {\bibfnamefont {S.}~\bibnamefont
  {Agarwal}}, \bibinfo {author} {\bibfnamefont {E.}~\bibnamefont {Chaparro}},
  \bibinfo {author} {\bibfnamefont {D.}~\bibnamefont {Barberena}}, \bibinfo
  {author} {\bibfnamefont {A.}~\bibnamefont {Pi{\~{n}}eiro~Orioli}}, \bibinfo
  {author} {\bibfnamefont {G.}~\bibnamefont {Ferioli}}, \bibinfo {author}
  {\bibfnamefont {S.}~\bibnamefont {Pancaldi}}, \bibinfo {author}
  {\bibfnamefont {I.}~\bibnamefont {Ferrier-Barbut}}, \bibinfo {author}
  {\bibfnamefont {A.}~\bibnamefont {Browaeys}},\ and\ \bibinfo {author}
  {\bibfnamefont {A.}~\bibnamefont {Rey}},\ }\href
  {https://doi.org/10.1103/PRXQuantum.5.040335} {\bibfield  {journal} {\bibinfo
   {journal} {PRX Quantum}\ }\textbf {\bibinfo {volume} {5}},\ \bibinfo {pages}
  {040335} (\bibinfo {year} {2024})}\BibitemShut {NoStop}%
\bibitem [{\citenamefont {Song}\ \emph {et~al.}(2025)\citenamefont {Song},
  \citenamefont {Barberena}, \citenamefont {Young}, \citenamefont {Chaparro},
  \citenamefont {Chu}, \citenamefont {Agarwal}, \citenamefont {Niu},
  \citenamefont {Young}, \citenamefont {Rey},\ and\ \citenamefont
  {Thompson}}]{cavitysr2025}%
  \BibitemOpen
  \bibfield  {author} {\bibinfo {author} {\bibfnamefont {E.~Y.}\ \bibnamefont
  {Song}}, \bibinfo {author} {\bibfnamefont {D.}~\bibnamefont {Barberena}},
  \bibinfo {author} {\bibfnamefont {D.~J.}\ \bibnamefont {Young}}, \bibinfo
  {author} {\bibfnamefont {E.}~\bibnamefont {Chaparro}}, \bibinfo {author}
  {\bibfnamefont {A.}~\bibnamefont {Chu}}, \bibinfo {author} {\bibfnamefont
  {S.}~\bibnamefont {Agarwal}}, \bibinfo {author} {\bibfnamefont
  {Z.}~\bibnamefont {Niu}}, \bibinfo {author} {\bibfnamefont {J.~T.}\
  \bibnamefont {Young}}, \bibinfo {author} {\bibfnamefont {A.~M.}\ \bibnamefont
  {Rey}},\ and\ \bibinfo {author} {\bibfnamefont {J.~K.}\ \bibnamefont
  {Thompson}},\ }\href {https://doi.org/10.1126/sciadv.adu5799} {\bibfield
  {journal} {\bibinfo  {journal} {Sci. Adv.}\ }\textbf {\bibinfo {volume}
  {11}},\ \bibinfo {pages} {eadu5799} (\bibinfo {year} {2025})}\BibitemShut
  {NoStop}%
\bibitem [{\citenamefont {Cardenas-Lopez}\ \emph {et~al.}(2023)\citenamefont
  {Cardenas-Lopez}, \citenamefont {Masson}, \citenamefont {Zager},\ and\
  \citenamefont {Asenjo-Garcia}}]{waveguide2023}%
  \BibitemOpen
  \bibfield  {author} {\bibinfo {author} {\bibfnamefont {S.}~\bibnamefont
  {Cardenas-Lopez}}, \bibinfo {author} {\bibfnamefont {S.~J.}\ \bibnamefont
  {Masson}}, \bibinfo {author} {\bibfnamefont {Z.}~\bibnamefont {Zager}},\ and\
  \bibinfo {author} {\bibfnamefont {A.}~\bibnamefont {Asenjo-Garcia}},\ }\href
  {https://doi.org/10.1103/PhysRevLett.131.033605} {\bibfield  {journal}
  {\bibinfo  {journal} {Phys. Rev. Lett.}\ }\textbf {\bibinfo {volume} {131}},\
  \bibinfo {pages} {033605} (\bibinfo {year} {2023})}\BibitemShut {NoStop}%
\bibitem [{\citenamefont {Kim}\ \emph {et~al.}(2025{\natexlab{b}})\citenamefont
  {Kim}, \citenamefont {Lee}, \citenamefont {Jeon}, \citenamefont {Park},
  \citenamefont {Park}, \citenamefont {Song}, \citenamefont {Lee},\ and\
  \citenamefont {Kim}}]{subradiance2025}%
  \BibitemOpen
  \bibfield  {author} {\bibinfo {author} {\bibfnamefont {K.-Y.}\ \bibnamefont
  {Kim}}, \bibinfo {author} {\bibfnamefont {J.~H.}\ \bibnamefont {Lee}},
  \bibinfo {author} {\bibfnamefont {W.~B.}\ \bibnamefont {Jeon}}, \bibinfo
  {author} {\bibfnamefont {D.~H.}\ \bibnamefont {Park}}, \bibinfo {author}
  {\bibfnamefont {S.~I.}\ \bibnamefont {Park}}, \bibinfo {author}
  {\bibfnamefont {J.~D.}\ \bibnamefont {Song}}, \bibinfo {author}
  {\bibfnamefont {C.}~\bibnamefont {Lee}},\ and\ \bibinfo {author}
  {\bibfnamefont {J.-H.}\ \bibnamefont {Kim}},\ }\href
  {https://doi.org/10.1038/s41467-025-61629-w} {\bibfield  {journal} {\bibinfo
  {journal} {Nat. Commun.}\ }\textbf {\bibinfo {volume} {16}},\ \bibinfo
  {pages} {6346} (\bibinfo {year} {2025}{\natexlab{b}})}\BibitemShut {NoStop}%
\bibitem [{\citenamefont {Mok}\ \emph {et~al.}(2026)\citenamefont {Mok},
  \citenamefont {Poddar}, \citenamefont {Sierra}, \citenamefont {Rusconi},
  \citenamefont {Preskill},\ and\ \citenamefont
  {Asenjo-Garcia}}]{decayscaling2026}%
  \BibitemOpen
  \bibfield  {author} {\bibinfo {author} {\bibfnamefont {W.-K.}\ \bibnamefont
  {Mok}}, \bibinfo {author} {\bibfnamefont {A.}~\bibnamefont {Poddar}},
  \bibinfo {author} {\bibfnamefont {E.}~\bibnamefont {Sierra}}, \bibinfo
  {author} {\bibfnamefont {C.~C.}\ \bibnamefont {Rusconi}}, \bibinfo {author}
  {\bibfnamefont {J.}~\bibnamefont {Preskill}},\ and\ \bibinfo {author}
  {\bibfnamefont {A.}~\bibnamefont {Asenjo-Garcia}},\ }\href
  {https://doi.org/10.1038/s41567-026-03448-4} {\bibfield  {journal} {\bibinfo
  {journal} {Nat. Phys.}\ }\textbf {\bibinfo {volume} {22}},\ \bibinfo {pages}
  {1691} (\bibinfo {year} {2026})}\BibitemShut {NoStop}%
\bibitem [{\citenamefont {Bernaschi}\ \emph {et~al.}(2024)\citenamefont
  {Bernaschi}, \citenamefont {Gonz{\'{a}}lez-Adalid~Pemart{\'{i}}n},
  \citenamefont {Mart{\'{i}}n-Mayor},\ and\ \citenamefont
  {Parisi}}]{glasscritical}%
  \BibitemOpen
  \bibfield  {author} {\bibinfo {author} {\bibfnamefont {M.}~\bibnamefont
  {Bernaschi}}, \bibinfo {author} {\bibfnamefont {I.}~\bibnamefont
  {Gonz{\'{a}}lez-Adalid~Pemart{\'{i}}n}}, \bibinfo {author} {\bibfnamefont
  {V.}~\bibnamefont {Mart{\'{i}}n-Mayor}},\ and\ \bibinfo {author}
  {\bibfnamefont {G.}~\bibnamefont {Parisi}},\ }\href
  {https://doi.org/10.1038/s41586-024-07647-y} {\bibfield  {journal} {\bibinfo
  {journal} {Nature}\ }\textbf {\bibinfo {volume} {631}},\ \bibinfo {pages}
  {749} (\bibinfo {year} {2024})}\BibitemShut {NoStop}%
\bibitem [{\citenamefont {King}\ \emph {et~al.}(2023)\citenamefont {King},
  \citenamefont {Raymond}, \citenamefont {Lanting}, \citenamefont {Harris},
  \citenamefont {Zucca}, \citenamefont {Altomare}, \citenamefont {Berkley},
  \citenamefont {Boothby}, \citenamefont {Ejtemaee}, \citenamefont {Enderud}
  \emph {et~al.}}]{glass5000}%
  \BibitemOpen
  \bibfield  {author} {\bibinfo {author} {\bibfnamefont {A.~D.}\ \bibnamefont
  {King}}, \bibinfo {author} {\bibfnamefont {J.}~\bibnamefont {Raymond}},
  \bibinfo {author} {\bibfnamefont {T.}~\bibnamefont {Lanting}}, \bibinfo
  {author} {\bibfnamefont {R.}~\bibnamefont {Harris}}, \bibinfo {author}
  {\bibfnamefont {A.}~\bibnamefont {Zucca}}, \bibinfo {author} {\bibfnamefont
  {F.}~\bibnamefont {Altomare}}, \bibinfo {author} {\bibfnamefont {A.~J.}\
  \bibnamefont {Berkley}}, \bibinfo {author} {\bibfnamefont {K.}~\bibnamefont
  {Boothby}}, \bibinfo {author} {\bibfnamefont {S.}~\bibnamefont {Ejtemaee}},
  \bibinfo {author} {\bibfnamefont {C.}~\bibnamefont {Enderud}}, \emph
  {et~al.},\ }\href {https://doi.org/10.1038/s41586-023-05867-2} {\bibfield
  {journal} {\bibinfo  {journal} {Nature}\ }\textbf {\bibinfo {volume} {617}},\
  \bibinfo {pages} {61} (\bibinfo {year} {2023})}\BibitemShut {NoStop}%
\bibitem [{\citenamefont {Ali}\ \emph {et~al.}(2024)\citenamefont {Ali},
  \citenamefont {Xu}, \citenamefont {Bernoudy}, \citenamefont {Nocera},
  \citenamefont {King},\ and\ \citenamefont {Banerjee}}]{frustrated2024}%
  \BibitemOpen
  \bibfield  {author} {\bibinfo {author} {\bibfnamefont {A.}~\bibnamefont
  {Ali}}, \bibinfo {author} {\bibfnamefont {H.}~\bibnamefont {Xu}}, \bibinfo
  {author} {\bibfnamefont {W.}~\bibnamefont {Bernoudy}}, \bibinfo {author}
  {\bibfnamefont {A.}~\bibnamefont {Nocera}}, \bibinfo {author} {\bibfnamefont
  {A.~D.}\ \bibnamefont {King}},\ and\ \bibinfo {author} {\bibfnamefont
  {A.}~\bibnamefont {Banerjee}},\ }\href
  {https://doi.org/10.1038/s41467-024-54701-4} {\bibfield  {journal} {\bibinfo
  {journal} {Nat. Commun.}\ }\textbf {\bibinfo {volume} {15}},\ \bibinfo
  {pages} {10756} (\bibinfo {year} {2024})}\BibitemShut {NoStop}%
\bibitem [{\citenamefont {Sathe}\ \emph {et~al.}(2026)\citenamefont {Sathe},
  \citenamefont {King}, \citenamefont {Mniszewski}, \citenamefont {Coffrin},
  \citenamefont {Nisoli},\ and\ \citenamefont
  {Caravelli}}]{annealclassical2025}%
  \BibitemOpen
  \bibfield  {author} {\bibinfo {author} {\bibfnamefont {P.}~\bibnamefont
  {Sathe}}, \bibinfo {author} {\bibfnamefont {A.~D.}\ \bibnamefont {King}},
  \bibinfo {author} {\bibfnamefont {S.~M.}\ \bibnamefont {Mniszewski}},
  \bibinfo {author} {\bibfnamefont {C.}~\bibnamefont {Coffrin}}, \bibinfo
  {author} {\bibfnamefont {C.}~\bibnamefont {Nisoli}},\ and\ \bibinfo {author}
  {\bibfnamefont {F.}~\bibnamefont {Caravelli}},\ }\href
  {https://doi.org/10.1038/s41467-025-67568-w} {\bibfield  {journal} {\bibinfo
  {journal} {Nat. Commun.}\ }\textbf {\bibinfo {volume} {17}},\ \bibinfo
  {pages} {856} (\bibinfo {year} {2026})}\BibitemShut {NoStop}%
\bibitem [{\citenamefont {Imai}\ \emph {et~al.}(2024)\citenamefont {Imai},
  \citenamefont {T{\'{o}}th},\ and\ \citenamefont
  {G{\"{u}}hne}}]{ImaiCollective}%
  \BibitemOpen
  \bibfield  {author} {\bibinfo {author} {\bibfnamefont {S.}~\bibnamefont
  {Imai}}, \bibinfo {author} {\bibfnamefont {G.}~\bibnamefont {T{\'{o}}th}},\
  and\ \bibinfo {author} {\bibfnamefont {O.}~\bibnamefont {G{\"{u}}hne}},\
  }\href {https://doi.org/10.1103/PhysRevLett.133.060203} {\bibfield  {journal}
  {\bibinfo  {journal} {Phys. Rev. Lett.}\ }\textbf {\bibinfo {volume} {133}},\
  \bibinfo {pages} {060203} (\bibinfo {year} {2024})}\BibitemShut {NoStop}%
\bibitem [{\citenamefont {Shi}\ \emph {et~al.}(2025)\citenamefont {Shi},
  \citenamefont {Chen}, \citenamefont {Chiribella},\ and\ \citenamefont
  {Zhao}}]{DetectionLength}%
  \BibitemOpen
  \bibfield  {author} {\bibinfo {author} {\bibfnamefont {F.}~\bibnamefont
  {Shi}}, \bibinfo {author} {\bibfnamefont {L.}~\bibnamefont {Chen}}, \bibinfo
  {author} {\bibfnamefont {G.}~\bibnamefont {Chiribella}},\ and\ \bibinfo
  {author} {\bibfnamefont {Q.}~\bibnamefont {Zhao}},\ }\href
  {https://doi.org/10.1103/PhysRevLett.134.050201} {\bibfield  {journal}
  {\bibinfo  {journal} {Phys. Rev. Lett.}\ }\textbf {\bibinfo {volume} {134}},\
  \bibinfo {pages} {050201} (\bibinfo {year} {2025})}\BibitemShut {NoStop}%
\bibitem [{\citenamefont {Cao}\ \emph {et~al.}(2024)\citenamefont {Cao},
  \citenamefont {Morelli}, \citenamefont {Rozema}, \citenamefont {Zhang},
  \citenamefont {Tavakoli},\ and\ \citenamefont {Walther}}]{GMEImperfect}%
  \BibitemOpen
  \bibfield  {author} {\bibinfo {author} {\bibfnamefont {H.}~\bibnamefont
  {Cao}}, \bibinfo {author} {\bibfnamefont {S.}~\bibnamefont {Morelli}},
  \bibinfo {author} {\bibfnamefont {L.~A.}\ \bibnamefont {Rozema}}, \bibinfo
  {author} {\bibfnamefont {C.}~\bibnamefont {Zhang}}, \bibinfo {author}
  {\bibfnamefont {A.}~\bibnamefont {Tavakoli}},\ and\ \bibinfo {author}
  {\bibfnamefont {P.}~\bibnamefont {Walther}},\ }\href
  {https://doi.org/10.1103/PhysRevLett.133.150201} {\bibfield  {journal}
  {\bibinfo  {journal} {Phys. Rev. Lett.}\ }\textbf {\bibinfo {volume} {133}},\
  \bibinfo {pages} {150201} (\bibinfo {year} {2024})}\BibitemShut {NoStop}%
\bibitem [{\citenamefont {Zhang}\ \emph
  {et~al.}(2022{\natexlab{b}})\citenamefont {Zhang}, \citenamefont {Zhang},
  \citenamefont {Sekatski}, \citenamefont {Bancal}, \citenamefont {Zwerger},
  \citenamefont {Yin}, \citenamefont {Li}, \citenamefont {Peng}, \citenamefont
  {Chen}, \citenamefont {Han} \emph {et~al.}}]{DIWitness}%
  \BibitemOpen
  \bibfield  {author} {\bibinfo {author} {\bibfnamefont {C.}~\bibnamefont
  {Zhang}}, \bibinfo {author} {\bibfnamefont {W.-H.}\ \bibnamefont {Zhang}},
  \bibinfo {author} {\bibfnamefont {P.}~\bibnamefont {Sekatski}}, \bibinfo
  {author} {\bibfnamefont {J.-D.}\ \bibnamefont {Bancal}}, \bibinfo {author}
  {\bibfnamefont {M.}~\bibnamefont {Zwerger}}, \bibinfo {author} {\bibfnamefont
  {P.}~\bibnamefont {Yin}}, \bibinfo {author} {\bibfnamefont {G.-C.}\
  \bibnamefont {Li}}, \bibinfo {author} {\bibfnamefont {X.-X.}\ \bibnamefont
  {Peng}}, \bibinfo {author} {\bibfnamefont {L.}~\bibnamefont {Chen}}, \bibinfo
  {author} {\bibfnamefont {Y.-J.}\ \bibnamefont {Han}}, \emph {et~al.},\ }\href
  {https://doi.org/10.1103/PhysRevLett.129.190503} {\bibfield  {journal}
  {\bibinfo  {journal} {Phys. Rev. Lett.}\ }\textbf {\bibinfo {volume} {129}},\
  \bibinfo {pages} {190503} (\bibinfo {year} {2022}{\natexlab{b}})}\BibitemShut
  {NoStop}%
\bibitem [{\citenamefont {Cie{\'{s}}li{\'{n}}ski}\ \emph
  {et~al.}(2024)\citenamefont {Cie{\'{s}}li{\'{n}}ski}, \citenamefont
  {Dziewior}, \citenamefont {Knips}, \citenamefont {K{\l}obus}, \citenamefont
  {Meinecke}, \citenamefont {Paterek}, \citenamefont {Weinfurter},\ and\
  \citenamefont {Laskowski}}]{FiniteCopies}%
  \BibitemOpen
  \bibfield  {author} {\bibinfo {author} {\bibfnamefont {P.}~\bibnamefont
  {Cie{\'{s}}li{\'{n}}ski}}, \bibinfo {author} {\bibfnamefont {J.}~\bibnamefont
  {Dziewior}}, \bibinfo {author} {\bibfnamefont {L.}~\bibnamefont {Knips}},
  \bibinfo {author} {\bibfnamefont {W.}~\bibnamefont {K{\l}obus}}, \bibinfo
  {author} {\bibfnamefont {J.}~\bibnamefont {Meinecke}}, \bibinfo {author}
  {\bibfnamefont {T.}~\bibnamefont {Paterek}}, \bibinfo {author} {\bibfnamefont
  {H.}~\bibnamefont {Weinfurter}},\ and\ \bibinfo {author} {\bibfnamefont
  {W.}~\bibnamefont {Laskowski}},\ }\href
  {https://doi.org/10.1038/s41534-024-00810-3} {\bibfield  {journal} {\bibinfo
  {journal} {npj Quantum Inf.}\ }\textbf {\bibinfo {volume} {10}},\ \bibinfo
  {pages} {14} (\bibinfo {year} {2024})}\BibitemShut {NoStop}%
\bibitem [{\citenamefont {Kao}\ \emph {et~al.}(2024)\citenamefont {Kao},
  \citenamefont {Huang}, \citenamefont {Tsai}, \citenamefont {Chen},
  \citenamefont {Sun}, \citenamefont {Li}, \citenamefont {Liao}, \citenamefont
  {Chuu}, \citenamefont {Lu},\ and\ \citenamefont {Li}}]{ScalableNetwork}%
  \BibitemOpen
  \bibfield  {author} {\bibinfo {author} {\bibfnamefont {W.-T.}\ \bibnamefont
  {Kao}}, \bibinfo {author} {\bibfnamefont {C.-Y.}\ \bibnamefont {Huang}},
  \bibinfo {author} {\bibfnamefont {T.-J.}\ \bibnamefont {Tsai}}, \bibinfo
  {author} {\bibfnamefont {S.-H.}\ \bibnamefont {Chen}}, \bibinfo {author}
  {\bibfnamefont {S.-Y.}\ \bibnamefont {Sun}}, \bibinfo {author} {\bibfnamefont
  {Y.-C.}\ \bibnamefont {Li}}, \bibinfo {author} {\bibfnamefont {T.-L.}\
  \bibnamefont {Liao}}, \bibinfo {author} {\bibfnamefont {C.-S.}\ \bibnamefont
  {Chuu}}, \bibinfo {author} {\bibfnamefont {H.}~\bibnamefont {Lu}},\ and\
  \bibinfo {author} {\bibfnamefont {C.-M.}\ \bibnamefont {Li}},\ }\href
  {https://doi.org/10.1038/s41534-024-00867-0} {\bibfield  {journal} {\bibinfo
  {journal} {npj Quantum Inf.}\ }\textbf {\bibinfo {volume} {10}},\ \bibinfo
  {pages} {73} (\bibinfo {year} {2024})}\BibitemShut {NoStop}%
\bibitem [{\citenamefont {Noel}\ \emph {et~al.}(2022)\citenamefont {Noel},
  \citenamefont {Niroula}, \citenamefont {Zhu}, \citenamefont {Risinger},
  \citenamefont {Egan}, \citenamefont {Biswas}, \citenamefont {Cetina},
  \citenamefont {Gorshkov}, \citenamefont {Gullans}, \citenamefont {Huse} \emph
  {et~al.}}]{NoelMeasurement}%
  \BibitemOpen
  \bibfield  {author} {\bibinfo {author} {\bibfnamefont {C.}~\bibnamefont
  {Noel}}, \bibinfo {author} {\bibfnamefont {P.}~\bibnamefont {Niroula}},
  \bibinfo {author} {\bibfnamefont {D.}~\bibnamefont {Zhu}}, \bibinfo {author}
  {\bibfnamefont {A.}~\bibnamefont {Risinger}}, \bibinfo {author}
  {\bibfnamefont {L.}~\bibnamefont {Egan}}, \bibinfo {author} {\bibfnamefont
  {D.}~\bibnamefont {Biswas}}, \bibinfo {author} {\bibfnamefont
  {M.}~\bibnamefont {Cetina}}, \bibinfo {author} {\bibfnamefont {A.~V.}\
  \bibnamefont {Gorshkov}}, \bibinfo {author} {\bibfnamefont {M.~J.}\
  \bibnamefont {Gullans}}, \bibinfo {author} {\bibfnamefont {D.~A.}\
  \bibnamefont {Huse}}, \emph {et~al.},\ }\href
  {https://doi.org/10.1038/s41567-022-01619-7} {\bibfield  {journal} {\bibinfo
  {journal} {Nat. Phys.}\ }\textbf {\bibinfo {volume} {18}},\ \bibinfo {pages}
  {760} (\bibinfo {year} {2022})}\BibitemShut {NoStop}%
\bibitem [{\citenamefont {{Google Quantum AI and
  Collaborators}}(2023{\natexlab{b}})}]{NoisyTeleport}%
  \BibitemOpen
  \bibfield  {author} {\bibinfo {author} {\bibnamefont {{Google Quantum AI and
  Collaborators}}},\ }\href {https://doi.org/10.1038/s41586-023-06505-7}
  {\bibfield  {journal} {\bibinfo  {journal} {Nature}\ }\textbf {\bibinfo
  {volume} {622}},\ \bibinfo {pages} {481} (\bibinfo {year}
  {2023}{\natexlab{b}})}\BibitemShut {NoStop}%
\bibitem [{\citenamefont {Visuri}\ \emph {et~al.}(2026)\citenamefont {Visuri},
  \citenamefont {Gomez~Cadavid}, \citenamefont {Bhargava}, \citenamefont
  {Romero}, \citenamefont {Grabarits}, \citenamefont {Chandarana},
  \citenamefont {Solano}, \citenamefont {del Campo},\ and\ \citenamefont
  {Hegade}}]{counterdiabatic2026}%
  \BibitemOpen
  \bibfield  {author} {\bibinfo {author} {\bibfnamefont {A.-M.}\ \bibnamefont
  {Visuri}}, \bibinfo {author} {\bibfnamefont {A.}~\bibnamefont
  {Gomez~Cadavid}}, \bibinfo {author} {\bibfnamefont {B.~A.}\ \bibnamefont
  {Bhargava}}, \bibinfo {author} {\bibfnamefont {S.~V.}\ \bibnamefont
  {Romero}}, \bibinfo {author} {\bibfnamefont {A.}~\bibnamefont {Grabarits}},
  \bibinfo {author} {\bibfnamefont {P.}~\bibnamefont {Chandarana}}, \bibinfo
  {author} {\bibfnamefont {E.}~\bibnamefont {Solano}}, \bibinfo {author}
  {\bibfnamefont {A.}~\bibnamefont {del Campo}},\ and\ \bibinfo {author}
  {\bibfnamefont {N.~N.}\ \bibnamefont {Hegade}},\ }\href
  {https://doi.org/10.1038/s41534-026-01208-z} {\bibfield  {journal} {\bibinfo
  {journal} {npj Quantum Inf.}\ }\textbf {\bibinfo {volume} {12}},\ \bibinfo
  {pages} {47} (\bibinfo {year} {2026})}\BibitemShut {NoStop}%
\bibitem [{\citenamefont {Colombo}\ \emph {et~al.}(2022)\citenamefont
  {Colombo}, \citenamefont {Pedrozo-Pe{\~{n}}afiel}, \citenamefont
  {Adiyatullin}, \citenamefont {Li}, \citenamefont {Mendez}, \citenamefont
  {Shu},\ and\ \citenamefont {Vuleti{\'{c}}}}]{manybodyreverse}%
  \BibitemOpen
  \bibfield  {author} {\bibinfo {author} {\bibfnamefont {S.}~\bibnamefont
  {Colombo}}, \bibinfo {author} {\bibfnamefont {E.}~\bibnamefont
  {Pedrozo-Pe{\~{n}}afiel}}, \bibinfo {author} {\bibfnamefont {A.~F.}\
  \bibnamefont {Adiyatullin}}, \bibinfo {author} {\bibfnamefont
  {Z.}~\bibnamefont {Li}}, \bibinfo {author} {\bibfnamefont {E.}~\bibnamefont
  {Mendez}}, \bibinfo {author} {\bibfnamefont {C.}~\bibnamefont {Shu}},\ and\
  \bibinfo {author} {\bibfnamefont {V.}~\bibnamefont {Vuleti{\'{c}}}},\ }\href
  {https://doi.org/10.1038/s41567-022-01653-5} {\bibfield  {journal} {\bibinfo
  {journal} {Nat. Phys.}\ }\textbf {\bibinfo {volume} {18}},\ \bibinfo {pages}
  {925} (\bibinfo {year} {2022})}\BibitemShut {NoStop}%
\bibitem [{\citenamefont {Gao}\ \emph {et~al.}(2025)\citenamefont {Gao},
  \citenamefont {Martin}, \citenamefont {Hughes}, \citenamefont {Leitao},
  \citenamefont {Put}, \citenamefont {Zhou}, \citenamefont {Koyluoglu},
  \citenamefont {Meynell}, \citenamefont {Jayich}, \citenamefont {Park} \emph
  {et~al.}}]{asymmetricecho}%
  \BibitemOpen
  \bibfield  {author} {\bibinfo {author} {\bibfnamefont {H.}~\bibnamefont
  {Gao}}, \bibinfo {author} {\bibfnamefont {L.~S.}\ \bibnamefont {Martin}},
  \bibinfo {author} {\bibfnamefont {L.~B.}\ \bibnamefont {Hughes}}, \bibinfo
  {author} {\bibfnamefont {N.~T.}\ \bibnamefont {Leitao}}, \bibinfo {author}
  {\bibfnamefont {P.}~\bibnamefont {Put}}, \bibinfo {author} {\bibfnamefont
  {H.}~\bibnamefont {Zhou}}, \bibinfo {author} {\bibfnamefont {N.~U.}\
  \bibnamefont {Koyluoglu}}, \bibinfo {author} {\bibfnamefont {S.~A.}\
  \bibnamefont {Meynell}}, \bibinfo {author} {\bibfnamefont {A.~C.~B.}\
  \bibnamefont {Jayich}}, \bibinfo {author} {\bibfnamefont {H.}~\bibnamefont
  {Park}}, \emph {et~al.},\ }\href {https://doi.org/10.1038/s41586-025-09452-7}
  {\bibfield  {journal} {\bibinfo  {journal} {Nature}\ }\textbf {\bibinfo
  {volume} {646}},\ \bibinfo {pages} {68} (\bibinfo {year} {2025})}\BibitemShut
  {NoStop}%
\bibitem [{\citenamefont {{Google Quantum AI and
  Collaborators}}(2025{\natexlab{b}})}]{interferenceecho}%
  \BibitemOpen
  \bibfield  {author} {\bibinfo {author} {\bibnamefont {{Google Quantum AI and
  Collaborators}}},\ }\href {https://doi.org/10.1038/s41586-025-09526-6}
  {\bibfield  {journal} {\bibinfo  {journal} {Nature}\ }\textbf {\bibinfo
  {volume} {646}},\ \bibinfo {pages} {825} (\bibinfo {year}
  {2025}{\natexlab{b}})}\BibitemShut {NoStop}%
\end{thebibliography}%


\begin{thebibliography}{3}%
\makeatletter
\providecommand \@ifxundefined [1]{%
 \@ifx{#1\undefined}
}%
\providecommand \@ifnum [1]{%
 \ifnum #1\expandafter \@firstoftwo
 \else \expandafter \@secondoftwo
 \fi
}%
\providecommand \@ifx [1]{%
 \ifx #1\expandafter \@firstoftwo
 \else \expandafter \@secondoftwo
 \fi
}%
\providecommand \natexlab [1]{#1}%
\providecommand \enquote  [1]{``#1''}%
\providecommand \bibnamefont  [1]{#1}%
\providecommand \bibfnamefont [1]{#1}%
\providecommand \citenamefont [1]{#1}%
\providecommand \href@noop [0]{\@secondoftwo}%
\providecommand \href [0]{\begingroup \@sanitize@url \@href}%
\providecommand \@href[1]{\@@startlink{#1}\@@href}%
\providecommand \@@href[1]{\endgroup#1\@@endlink}%
\providecommand \@sanitize@url [0]{\catcode `\\12\catcode `\$12\catcode
  `\&12\catcode `\#12\catcode `\^12\catcode `\_12\catcode `\%12\relax}%
\providecommand \@@startlink[1]{}%
\providecommand \@@endlink[0]{}%
\providecommand \url  [0]{\begingroup\@sanitize@url \@url }%
\providecommand \@url [1]{\endgroup\@href {#1}{\urlprefix }}%
\providecommand \urlprefix  [0]{URL }%
\providecommand \Eprint [0]{\href }%
\providecommand \doibase [0]{https://doi.org/}%
\providecommand \selectlanguage [0]{\@gobble}%
\providecommand \bibinfo  [0]{\@secondoftwo}%
\providecommand \bibfield  [0]{\@secondoftwo}%
\providecommand \translation [1]{[#1]}%
\providecommand \BibitemOpen [0]{}%
\providecommand \bibitemStop [0]{}%
\providecommand \bibitemNoStop [0]{.\EOS\space}%
\providecommand \EOS [0]{\spacefactor3000\relax}%
\providecommand \BibitemShut  [1]{\csname bibitem#1\endcsname}%
\let\auto@bib@innerbib\@empty
\bibitem [{\citenamefont {Schmitt}\ \emph {et~al.}(2022)\citenamefont
  {Schmitt}, \citenamefont {Rams}, \citenamefont {Dziarmaga}, \citenamefont
  {Heyl},\ and\ \citenamefont {Zurek}}]{schmitt2022}%
  \BibitemOpen
  \bibfield  {author} {\bibinfo {author} {\bibfnamefont {M.}~\bibnamefont
  {Schmitt}}, \bibinfo {author} {\bibfnamefont {M.~M.}\ \bibnamefont {Rams}},
  \bibinfo {author} {\bibfnamefont {J.}~\bibnamefont {Dziarmaga}}, \bibinfo
  {author} {\bibfnamefont {M.}~\bibnamefont {Heyl}},\ and\ \bibinfo {author}
  {\bibfnamefont {W.~H.}\ \bibnamefont {Zurek}},\ }\href
  {https://doi.org/10.1126/sciadv.abl6850} {\bibfield  {journal} {\bibinfo
  {journal} {Sci. Adv.}\ }\textbf {\bibinfo {volume} {8}},\ \bibinfo {pages}
  {eabl6850} (\bibinfo {year} {2022})}\BibitemShut {NoStop}%
\bibitem [{\citenamefont {Zhang}\ \emph {et~al.}(2025)\citenamefont {Zhang},
  \citenamefont {Wang}, \citenamefont {Zhang}, \citenamefont {Wang},
  \citenamefont {Du}, \citenamefont {Li}, \citenamefont {Wu}, \citenamefont
  {Li}, \citenamefont {Hu}, \citenamefont {Zhai} \emph {et~al.}}]{zhai2025}%
  \BibitemOpen
  \bibfield  {author} {\bibinfo {author} {\bibfnamefont {T.}~\bibnamefont
  {Zhang}}, \bibinfo {author} {\bibfnamefont {H.}~\bibnamefont {Wang}},
  \bibinfo {author} {\bibfnamefont {W.}~\bibnamefont {Zhang}}, \bibinfo
  {author} {\bibfnamefont {Y.}~\bibnamefont {Wang}}, \bibinfo {author}
  {\bibfnamefont {A.}~\bibnamefont {Du}}, \bibinfo {author} {\bibfnamefont
  {Z.}~\bibnamefont {Li}}, \bibinfo {author} {\bibfnamefont {Y.}~\bibnamefont
  {Wu}}, \bibinfo {author} {\bibfnamefont {C.}~\bibnamefont {Li}}, \bibinfo
  {author} {\bibfnamefont {J.}~\bibnamefont {Hu}}, \bibinfo {author}
  {\bibfnamefont {H.}~\bibnamefont {Zhai}}, \emph {et~al.},\ }\href
  {https://doi.org/10.1103/2gwz-65w1} {\bibfield  {journal} {\bibinfo
  {journal} {Phys. Rev. Lett.}\ }\textbf {\bibinfo {volume} {135}},\ \bibinfo
  {pages} {093403} (\bibinfo {year} {2025})}\BibitemShut {NoStop}%
\bibitem [{\citenamefont {Gurvits}\ and\ \citenamefont
  {Barnum}(2002)}]{smgurvits}%
  \BibitemOpen
  \bibfield  {author} {\bibinfo {author} {\bibfnamefont {L.}~\bibnamefont
  {Gurvits}}\ and\ \bibinfo {author} {\bibfnamefont {H.}~\bibnamefont
  {Barnum}},\ }\href {https://doi.org/10.1103/PhysRevA.66.062311} {\bibfield
  {journal} {\bibinfo  {journal} {Phys. Rev. A}\ }\textbf {\bibinfo {volume}
  {66}},\ \bibinfo {pages} {062311} (\bibinfo {year} {2002})}\BibitemShut
  {NoStop}%
\end{thebibliography}%
\end{document}


\title{Supplemental Material for\\ Kibble--Zurek Scaling at Phase Transitions That Preserve Multipartite Entanglement}
\author{Ximo Wang}
\affiliation{College of Physics and Electronic Engineering, Shanxi University, Taiyuan 030006, China}
\affiliation{Collaborative Innovation Center of Extreme Optics, Shanxi University, Taiyuan 030006, China}
\author{Xi Zhao}
\affiliation{Beijing Academy of Quantum Information Sciences, Beijing 100193, China}
\author{Yichi Zhang}
\email{zhangyichi@sxu.edu.cn}
\affiliation{College of Physics and Electronic Engineering, Shanxi University, Taiyuan 030006, China}
\affiliation{Collaborative Innovation Center of Extreme Optics, Shanxi University, Taiyuan 030006, China}
\maketitle
The spin Hamiltonian and the operator $Q$ that counts dimers whose two spins are parallel along the measurement axis are defined in Eqs.~\eqref{sm:physical}--\eqref{sm:q}. The derivation of Eqs.~(2)--(3) of the Letter uses Schmidt decomposition and contractivity of the trace distance under quantum channels. Equations~\eqref{eq:sm-work} and~\eqref{eq:sm-bulk} relate the parallel-pair count response to the residual energy and give its critical scaling. Equation~\eqref{eq:s-echo-purity} relates the fidelity after reversal of the Hamiltonian evolution to the purity at the end of forward evolution.

\section{Physical spins, dimer variables, and measured observables}
The physical sites occupy two adjacent regions of a single-layer square lattice with open boundaries. The exchange on a bond within either region or across their common boundary enters the same Hamiltonian,
\begin{equation}
 H(t)=\sum_{\langle ij\rangle}
 \left[\frac{J^\perp_{ij}(t)}2\big(s_i^+s_j^-+s_i^-s_j^+\big)
       +J^z_{ij}(t)s_i^zs_j^z\right],\qquad N=N_A+N_B .
 \label{sm:physical}
\end{equation}
Each site carries a spin $1/2$, with $s^\alpha=\sigma^\alpha/2$ and Pauli operators $\sigma^\alpha$. Partition the sites into $M=N/2$ horizontal dimers and set $m_d=s^z_{d1}+s^z_{d2}$. With transverse exchange confined to dimers and longitudinal exchange between dimers, $[H(t),m_d]=0$ for every $d$. In the two-dimensional $m_d=0$ subspace, use $|{+}\rangle_d=|\uparrow\downarrow\rangle$ and $|{-}\rangle_d=|\downarrow\uparrow\rangle$. Effective Pauli operators are denoted $X_d,Z_d$. If $P_0$ projects onto the tensor product of these subspaces, then
\begin{align}
 P_0s^z_{d\mu}P_0&=\tfrac12\eta_\mu Z_dP_0,\qquad (\eta_1,\eta_2)=(1,-1),\\
 P_0H(t)P_0&=\left[E_{\rm off}+h(t)\sum_dX_d+\sum_{d<e}K_{de}Z_dZ_e\right]P_0,\quad
 K_{de}=\frac14\sum_{\mu,\lambda}\eta_\mu\eta_\lambda J^z_{d\mu,e\lambda}.
 \label{sm:project}
\end{align}
Here $J^\perp_{d1,d2}=2h$ and $E_{\rm off}=-\sum_d J^z_{d1,d2}/4$. Selecting which physical ends of two dimers share a bond fixes its sign in the effective array. The clean bipartite model admits the usual sublattice rotation from staggered to uniform Ising order. A separate change of basis may reverse the sign of $X_d$; the physical exchange and jump operators must then be transformed together. Figs.~1--4 of the Letter use $a$ for the dimer-center spacing, $K$ for the reference exchange energy, $\tau_0=\hbar/K$, and $v=\tau_0|\dot h|/K$ for the dimensionless rate of change of the intradimer exchange. We label the smaller array $A$ and the larger array $B$, with spin populations $N_A$ and $N_B$, respectively.

Let $S_\alpha=\sum_i s_i^\alpha$, $S_\pm=S_x\pm iS_y$, and $\mathcal D[J]\rho=J\rho J^\dagger-\{J^\dagger J,\rho\}/2$. The unconditional Lindblad master equation and the number operator for parallel spin pairs within dimers are
\begin{align}
 \dot\rho&=-i[H(t),\rho]/\hbar+\frac{\Gamma}{2N}(\mathcal D[S_+]+\mathcal D[S_-])\rho,\\
 Q&=\sum_d q_d,\qquad q_d=(1+\sigma^z_{d1}\sigma^z_{d2})/2.
 \label{sm:q}
\end{align}
Each collective jump operator, $\sqrt{\Gamma/(2N)}S_\pm$, contains spins from both arrays. The dissipative generator consequently contains products of spin operators from different arrays. In the subspace onto which $P_0$ projects, $Q=0$ and $[H,Q]=0$ on the full Hilbert space. For any state in this subspace, each nonzero post-jump vector lies in the $Q=1$ eigenspace. This observation allows the ideal evolution to be computed with $M$ effective spins while the bath acts on all $N$ physical spins. To measure $\langle Q\rangle$, one counts dimers with parallel spins along $z$ in each site-resolved image and averages over independent preparations. The count response is $R(t)=\left.\partial_\Gamma\langle Q(t)\rangle_\Gamma\right|_{0^+}$ at fixed drive.

\section{Entanglement throughout a passage}
Let $|\psi(t)\rangle$ solve the Schr\"odinger equation for the prescribed drive in the absence of dissipation. Write $P(t)=|\psi(t)\rangle\langle\psi(t)|$ and let $\rho(t)$ denote the unconditional state under the same drive and the collective bath. We use the squared convention for fidelity with a pure reference state, $F_{\rm id}=\operatorname{Tr}P\rho$. Write the Schmidt decomposition of $|\psi\rangle$ across a physical cut $C|\bar C$ as $\sum_j\sqrt{\lambda_j}|j_C j_{\bar C}\rangle$, where $\lambda_j$ are eigenvalues of the reduced density operator. The variational characterization of the largest singular value gives
\begin{equation}
 \max_{u_C,v_{\bar C}}|\langle u_C v_{\bar C}|\psi\rangle|^2
 =\lambda_{\max}(\operatorname{Tr}_{\bar C}P).
\end{equation}
A biseparable state is a convex mixture of pure states that factorize across bipartitions, which may differ between terms. Linearity of $\operatorname{Tr}P\rho$ bounds this mixture by the maximum over cuts, $b(t)$. The corresponding Schmidt product vector attains the bound. Thus $b(t)\mathbb I-P(t)$ is an entanglement witness with expectation value $b-F_{\rm id}$, and $m_{\min}=\min_{0\leq t\leq T}(F_{\rm id}-b)>0$ certifies GME throughout the passage.

Let $\Phi(t,s)$ be the open-system propagator and $\mathcal L_{\rm dis}$ the dissipative generator. Variation of constants gives
\begin{align}
 \rho(t)-P(t)&=\Phi(t,0)[\rho(0)-P(0)]
   +\int_0^t\Phi(t,s)\mathcal L_{\rm dis}(s)[P(s)]\,ds,\\
 1-F_{\rm id}(t)&\le D(\rho(t),P(t))
 \le D(\rho(0),P(0))+\tfrac12\int_0^t
           \|\mathcal L_{\rm dis}(s)[P(s)]\|_1\,ds .
 \label{eq:supp-gme-bound}
\end{align}
Here $D=\|\rho-P\|_1/2$. The first inequality follows by measuring the projector $P$. The second follows from contractivity of the trace distance under the completely positive, trace-preserving propagator $\Phi(t,s)$. Whenever the right-hand side stays below $1-b(t)$, the witness certifies GME of the unconditional state. The reported minimum uses the reference state and witness of each individual disorder realization.

\subsection{Twelve-spin calculation and a continuous-time numerical check}
Six horizontal dimers in an open $4\times3$ physical array form a $2\times3$ encoded lattice. In the basis $|\uparrow\downarrow\rangle,|\downarrow\uparrow\rangle$, the two orientations are eigenstates of $Z_i$. In units of the coupling scale the drive is $h(t)\sum_i X_i+\sum_{\langle ij\rangle}[u(t)+\zeta_{ij}]Z_iZ_j$. The global flip $\prod_iX_i$ commutes with this Hamiltonian. Starting from the lowest even-parity state at $(h,u)=(4.2,0.775)$ gives 32 amplitudes. A cut that splits a dimer has two orthogonal orientation sectors of equal probability by global parity, so its squared Schmidt coefficients are at most $1/2$. All other physical cuts reduce to the 31 inequivalent whole-dimer cuts. Diagonalizing the reduced density matrices for these 31 bipartitions, together with the bound $1/2$, covers all 2047 physical bipartitions.

The seven bonds in row order are $(01),(02),(13),(23),(24),(35),(45)$ with zero-based dimer labels. We use 12 fixed realizations with $\zeta_{ij}$ uniform on $[-1,1]$ (NumPy PCG64, seed 20261204). Each row below specifies a linear segment from the previous endpoint. The first segment prepares the starting point of the closed trajectory in Fig.~2(a). $\Gamma\tau_0=10^{-3}$ during all five segments.
\begin{center}
\begin{tabular}{cccc}\toprule
Segment & $h_{\rm end}$ & $u_{\rm end}$ & $\Delta t/\tau_0$\\\midrule
1&0.52971307044995&0.775&2.387270588221841\\
2&0.4&0.775&0.084369479535780\\
3&0.4&0.775&0.685\\
4&4.294639878981628&5.3&0.045\\
5&4.294639878981628&5.3&0.231195050671676\\\bottomrule
\end{tabular}
\end{center}

We use Eq.~\eqref{eq:supp-gme-bound} to bound the fidelity loss due to dissipation on each time interval. For a normalized state at a time node $\phi$, write $\Delta_\phi H=\|(H-\langle H\rangle_\phi)\phi\|$. Over a time step of duration $\delta$, the Fubini--Study angle between the exact state and the normalized state at the node is at most
\begin{equation}
 \theta=\arcsin e+\delta\left(\Delta_\phi H_{\rm left}
                 +\tfrac12\Delta_\phi(H_{\rm right}-H_{\rm left})\right)
 \label{eq:supp-angle}
\end{equation}
in units $\hbar=1$, given an upper bound $e$ on the state-vector error at the node. To see this, compare the propagating state to the fixed vector after removing its scalar dynamical phase, or propagate the fixed ray backward and integrate its instantaneous speed. The triangle inequality for the Fubini--Study angle encloses $1-b(t)$ from below by $\sin^2[\max(0,\arcsin\sqrt{1-b(\phi)}-\theta)]$. For the Schr\"odinger step we integrate a degree-13 Taylor polynomial $p$ and add $\int\|(i\partial_t-H)p\|dt$ and the normalization change to the accumulated state-vector error. The script includes absolute error estimates for double-precision arithmetic.

For a tighter dissipative estimate define the triplet number operator $k=\sum_i(1+X_i)/2$ on antiparallel dimers and $A=S_x^2+S_y^2$. In a product with $k$ triplets of magnetic quantum number zero, $\langle A\rangle=2k$. In $A|\phi\rangle$ each distinct unordered pair of these triplets can acquire the two opposite unit projections, each with amplitude two. Hence $\langle A^2\rangle=4k^2+8\binom{k}{2}=8k^2-4k$. The operator $A$ preserves the total spin of each dimer. In a coherent superposition the moments are therefore averages over these total-spin sectors, weighted by their probabilities. Positivity of the jump term and $\|AP\|_1=\sqrt{\langle A^2\rangle}$ give the bound
\begin{equation}
 \tfrac12\|\mathcal L_{\rm dis}(P)\|_1\le
 \frac{\Gamma}{2N}\left(2\langle k\rangle+
                  \sqrt{\langle8k^2-4k\rangle}\right).
\end{equation}
Within one time interval the two moments differ from their initial values by at most $6\sin\theta$ and $264\sin\theta$, their spectral ranges times the trace-distance bound (capped by the spectral maxima). We subtract the cumulative integral from the lower bound on $1-b(t)$ on each interval and retain the minimum over all intervals to time $t$. This construction includes the times between the 401 sampling times.
\begin{figure}[htbp]
\centering\includegraphics[width=.86\linewidth]{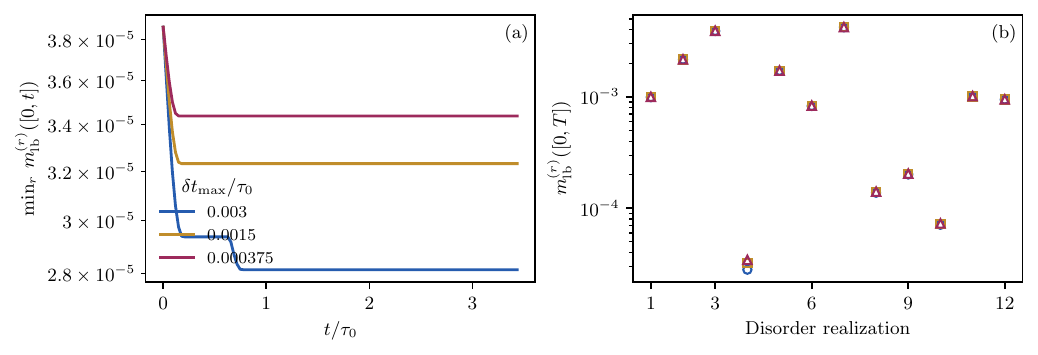}
\caption{Lower bound on $F_{\rm id}-b$ throughout the evolution in Fig.~2(a) of the Letter. (a) Lower bound on the running minimum over all cuts, times, and 12 fixed disorder realizations. (b) Final value for each realization. Three calculations use maximum interval widths $0.003$, $0.0015$, and $0.000375$ in units of $\tau_0$. The smallest lower bounds are $2.81457$, $3.23145$, and $3.43854$ in units of $10^{-5}$. Smaller intervals give tighter bounds along the same trajectories.}
\label{fig:supp-gme}\end{figure}

\subsection{Staggered correlations and spin autocorrelation along the trajectory of Fig.~2(a)}
On the ideal driven state let $C_{ij}=\langle Z_iZ_j\rangle$, $\eta_i=(-1)^{x_i+y_i}$, and $M=6$. The mean staggered spin correlation and the mean squared spin correlation over distinct sites are $s=\sum_{i<j}\eta_i\eta_j C_{ij}/15$ and $o=\sum_{i<j}C_{ij}^2/15$ for each realization. For two independent copies with the same quenched disorder, $C_{ij}^2=\langle (Z_i^{(1)}Z_i^{(2)})(Z_j^{(1)}Z_j^{(2)})\rangle$. Hold the Hamiltonian fixed at its value at the time of measurement and average $\sum_i\operatorname{Re}\langle Z_i(\tau)Z_i(0)\rangle/M$ separately over $\tau/\tau_0\in[2,6],[4,12]$. Take $c$ as the smaller of the two disorder-averaged values. The vector $(\bar s,\bar o,c)$ is assigned to the nearest of $(0,0,0)$ (quantum disordered, QD), $(0,1,1)$ (spin glass, SG), and $(1,1,1)$ (spin-density wave, SDW) in Euclidean distance; the SG assignment also requires a realization containing a frustrated plaquette, on which the four bond energies cannot all be minimized simultaneously. These criteria classify spatial correlations and the persistence of the spin autocorrelation in this finite array over the specified delays. Using distances in dimer lattice spacings, the second-moment correlation length on the horizontal axis is
\begin{equation}
 (\xi_0/a)^2=\frac{\overline{A_2}}{4\overline{A_0}},\qquad
 A_0=1+5s,\quad A_2=\tfrac{2}{M}\sum_{i<j}
   |{\bf r}_i-{\bf r}_j|^2\eta_i\eta_j C_{ij}.
\end{equation}
The vertical coordinate integrates the difference between the quasistatic and driven expectation values of the exchange operator with the normalization of main-text Eq.~(4). The trajectory in Fig.~2(a) closes in the plane of these two observables. The control parameters have different initial and final values. In temporal order the criteria identify QD, SG, SDW, and then QD correlations. The background summarizes 10\,023 readings from other preparation histories in 336 cells of the two-dimensional histogram. Background and path labels differ at 153 of the 321 sampling times shown. Bootstrap resampling of the 12 draws reproduces the original classifications in fractions 0.556 and 0.561 of resamples at the selected SG and SDW points, respectively. Removing each draw in turn preserves the SG classification in all 12 subsets. The selected SDW point satisfies the SDW criteria in six subsets and the SG criteria in six. The four QD points each retain their label in all 12 subsets. These tests quantify the sampling sensitivity of the order labels. The witness tests each of the 12 actual realizations separately.

\section{Entanglement depth conditional on the preparation record}
A state is $k$-producible if it is a mixture of pure states each factorizable into groups of at most $k$ atoms. The smallest such $k$ defines its depth $D$. A state separable over a specified partition $\mathcal P$ satisfies $D\leq\max_{G\in\mathcal P}|G|$. If one largest group's reduced state has GME over all its atoms, then $D\geq |G|$, since partial trace preserves $k$-producibility. Matching the upper and lower bounds gives the exact depth for a recorded partition.

In Fig.~2(b--d) of the main text, the six dimers are ordered $(0,1,3,2,4,5)$. Each of five preparation links opens independently with probability $p$. In each preparation, the record $z$ identifies the active bonds. The connected components of this chain define the groups $G$. Atoms 1--8 form array $B$ and atoms 9--12 form array $A$. In the decoupled preparation limit a group begins in $c_0|n_G\rangle+e^{i\varphi_G}s_0|\bar n_G\rangle$, with complementary staggered configurations, $c_0^2=(1+m)/2$, $s_0^2=(1-m)/2$, $m=0.88474294$. The phase is zero for one dimer and $\pi/2$ for larger groups. The controls include local dimer rotations about $X$. Subsequent intradimer coherent evolution and balanced collective noise preserve separability between groups when the interdimer coupling is zero: the two dissipators can be written with Hermitian jump operators that generate common stochastic rotations, and each realized unitary factorizes over dimers. Across whole-dimer cuts in a group, the two complementary configurations bound the largest squared Schmidt coefficient by $c_0^2$. Cuts that split a dimer have orthogonal orientation sectors with weights at most $c_0^2$ for these preparations and rotations. For the pure state of each group, $1-b$ is therefore at least $(1-m)/2$. With $\Gamma\tau_0=10^{-5}$ the conservative bound on fidelity loss under dissipation $7\Gamma T$ follows from $\|S^\pm\|^2=42$ and the two dissipators. Consequently $F_{\rm id}-b$ remains positive for every group at each selected parameter point.

For the extension to weak positive interdimer coupling $\epsilon$, add a small coherent preparation amplitude $\eta$ on the product of the states orthogonal to the original state in each group. Across cuts joining complete groups this pure input has Schmidt rank two for $\eta>0$; the inequality $F_{\rm id}-b>0$ within each group persists by continuity. The measurement protocol ends with a constant intradimer exchange and distinct Ising couplings $U_i=11,\ldots,16$. The singlet and triplet of each dimer form invariant sectors at $\epsilon=0$. In the triplet, the two directed raising transitions on each dimer have distinct signed frequencies across the array. Repeated commutation of the collective raising and lowering operators with the drift Hamiltonian isolates the individual transitions by Vandermonde inversion and generates independent $\mathfrak{su}(3)$ actions on the six triplets. Common transverse noise during a finite interval at fixed Hamiltonian then has support with nonempty interior on the product group: the iterated control brackets span its tangent space. All combinations of singlet and triplet sectors have positive weights in the prepared product of groups. If a nonzero Hermitian operator with nonnegative expectation in every product state of the groups had zero expectation in the averaged state, its nonnegative expectation would vanish on this open set and hence, by analyticity, on the entire group. The Haar average is a mixture of products of normalized singlet/triplet projectors, with every pattern present. Its positive weights include a strictly positive multiple of the identity with a remainder separable across the specified groups. The identity is in the interior of the cone of operators separable across these groups, giving a contradiction. Thus for sufficiently small $\eta,\epsilon>0$ the output remains separable over the recorded groups, while $F_{\rm id}-b$ stays positive within each group. This continuity argument supplies an existence range at fixed nonzero dissipation rate. The plotted coordinates use its $\eta,\epsilon\to0^+$ limit.

If $z$ has $l$ open links, its probability is $p^l(1-p)^{5-l}$. Write $d_z=2\max_G n_G$, where $n_G$ counts dimers. The sums of $d_z$ over preparation records with $l=0,\dots,5$ are $(2,20,48,64,42,12)$. A uniformly drawn cross-array atom pair belongs to the same group with conditional probability $\sum_G|G\cap A||G\cap B|/(N_A N_B)$. Summing independent link probabilities gives
\begin{align}
 \overline D(p)&=\sum_{l=0}^5(2,20,48,64,42,12)_l\,p^l(1-p)^{5-l},\\
 p_{AB}(p)&=\tfrac18p(1+p)(1+p+p^2+p^3).
\end{align}
The first expression averages exact integer depths conditional on the preparation record. The unconditioned mixture has its own convex decomposition problem. For $p=0.7$ the two quantities are 7.77108 and 0.37678375 in the three regimes identified by the correlation criteria. At the same parameter point classified as QD two records each have depth four: one contains the group $\{3,4,7,8\}\subset B$, the other $\{5,6,9,10\}$ across the interface. Group membership thus locates the entanglement within or across arrays at fixed depth and order label.

\section{Kibble--Zurek scaling of the parallel-pair count response}
\subsection{A collective spin jump in the zero-magnetization subspace of the dimers}
Equation~\eqref{sm:project} gives $H_{\rm c}(t)=h(t)X+H_{zz}$ up to an additive constant, with $X=\sum_jX_j$ and fixed $H_{zz}$ on the scaling ramp. The microscopic operator $X_j=s_{j1}^+s_{j2}^-+s_{j1}^-s_{j2}^+$ exchanges the two antiparallel configurations of dimer $j$. The count of Eq.~\eqref{sm:q} can also be written $Q=\sum_j m_j^2$.

Write $S^\pm=\sum_i s_i^\pm$. In the paired subspace a single $S^\pm$ produces a superposition of configurations with exactly one parallel pair. Components in which different dimers flip lie in orthogonal subspaces. On a given dimer the two amplitudes add on the zero-magnetization triplet and cancel on the singlet. Consequently the operator for the total jump rate, projected onto the paired subspace and divided by $\Gamma$, is

\begin{equation}
 \frac{1}{2N}P_0(S^-S^++S^+S^-)P_0
 =\frac{1}{N}P_0(M+X)P_0.
\end{equation}

For a pure initial state in the paired subspace, let $P(t)$ denote the density matrix under unitary evolution. To first order in $\Gamma$ the jump probability in $dt$ is $\Gamma[M+\langle X\rangle_t]\,\mathrm{d}t/N$. The coherent propagator following a jump conserves $Q$ and the state propagated to time $T$ after a jump is orthogonal to the range of $P(T)$. In the perturbative density matrix, the anticommutator has zero trace against $Q$ because $QP(t)=0$. Its trace against $P(T)$ after propagation gives the first-order loss of fidelity. Thus the same time integral controls two observables,

\begin{align}
 R(T)&=\left.\partial_\Gamma\langle Q(T)\rangle\right|_{0^+}
 =\frac1N\int_0^T [M+\langle X\rangle_t]\,\mathrm{d}t,\label{eq:sm-kz-R}\\
 1-F_{\rm id}(T)&=\Gamma R(T)+O(\Gamma^2) .
\end{align}

Here $R$ has units of time, and the expansion is at a fixed drive schedule and duration. $F_{\rm id}$ is the fidelity with respect to the pure state obtained at the same time under unitary evolution. To evaluate the fidelity with respect to the original input after the ramp, we specify the recovery operation.

\subsection{Work and residual energy in a linear ramp}
Let the exchange decrease linearly as $h(t)=h_i-|\dot h|t$ with a constant ramp rate $|\dot h|>0$. The quasistatic count response $R_{\rm qs}$ uses Eq.~\eqref{eq:sm-kz-R} with the instantaneous paired-sector ground state at every time on the same schedule. Define the residual energy (also called excess energy) as $E_{\rm exc}(t)=\langle H(t)\rangle_t-E_0[h(t)]$ in this sector. Unitary evolution and the Hellmann--Feynman theorem on a differentiable ground-state branch give

\begin{align}
 \frac{d E_{\rm exc}}{dt}
 &=-|\dot h|(\langle X\rangle_t-\langle X\rangle_{\rm gs,t}),\\
 R_{\rm qs}-R&=\frac{E_{\rm exc}(T)-E_{\rm exc}(0)}{N|\dot h|}.
 \label{eq:sm-work}
\end{align}

For an initial ground state the numerator equals $E_{\rm exc}(T)\geq0$. With exchange unit $K$, $\tau_0=\hbar/K$, $v=\tau_0|\dot h|/K$ and $\Delta R=R-R_{\rm qs}$, the dimensionless ordinate of the Letter is $Y=-\Delta R/\tau_0=E_{\rm exc}(T)/(NKv)$. In particular, the lower bound on $F_{\rm id}-b$ at the final time increases by $\Gamma\tau_0Y$ to first order relative to the estimate using quasistatic loss. To test for GME throughout the evolution we minimize this lower bound over time. If a longitudinal bond $K_b(t)$ is driven as well, the energy derivative acquires $\sum_b\dot K_b[\langle Z_b\rangle_t-\langle Z_b\rangle_{\rm gs,t}]$, where $Z_b=\partial_{K_b}H$. For a nonlinear exchange ramp the energy formula instead weights the time integral by the instantaneous $\dot h(t)$. Thus the factor $1/|\dot h|$ in Eq.~\eqref{eq:sm-work} applies to a linear drive of $h$ at fixed longitudinal couplings.

\subsection{Finite-size exponent difference and bulk critical response}
At fixed $N$, when both observables are evaluated on the same ramp at each rate, $\log Y=\log[E_{\rm exc}/(NK)]-\log v$. Logarithmic slopes obtained with identical weights therefore differ by one, including effective slopes of curved finite-size data. We test the identity by independently evaluating the integrated count response and the final residual energy. For the thermodynamic scaling limit, define the reduced control parameter $\epsilon=(h-h_c)/K$, equilibrium correlation length $\xi/a\sim|\epsilon|^{-\nu}$ and relaxation time $\tau/\tau_0\sim(\xi/a)^z$. Here $\nu$ is the correlation-length exponent and $z$ the dynamic critical exponent. Equating $\tau$ and $|\epsilon/\dot\epsilon|$ gives $\hat\xi/a\sim v^{-\nu/(1+z\nu)}$. For fixed scaled initial and final couplings and array aspect ratio, hyperscaling gives a scaling dimension of $d+z$ for the singular part of the residual energy per spin, where $d$ is the spatial dimension~\cite{schmitt2022}. Finite-size and finite-rate scaling enter through the dimensionless arguments~\cite{zhai2025},

\begin{align}
 \frac{E_{\rm exc,sing}}{NK}
 &= (\hat\xi/a)^{-(d+z)}
 \Phi\!\left( L/\hat\xi,\epsilon_f(\hat\xi/a)^{1/\nu},
                         \epsilon_i(\hat\xi/a)^{1/\nu}\right),\\
 Y_{\rm sing}&\propto v^{(d\nu-1)/(1+z\nu)} .
 \label{eq:sm-bulk}
\end{align}

The power in the second line applies when the dimensionless scaling function approaches a nonzero constant. Regular energy backgrounds enter the measured $Y$ through the same work relation. At $d=2$, replacing $v$ by $\hat\xi$ gives $Y_{\rm sing}\propto(\hat\xi/a)^{1/\nu-2}$. The exponent $z$ therefore cancels from the relation between $Y_{\rm sing}$ and $\hat\xi$. If the measured $\xi_0$ tracks $\hat\xi$ with a fixed metric factor, normalization at $\xi_0/a=32$ gives the five curves $[\xi_0/(32a)]^{1/\nu-2}$ in Fig.~1(c), which coincide at $\nu=1/2$. Here $a$ is the spacing of dimer centers. The measured $\xi_0$ is the second-moment correlation length of the staggered spins. For an open array with uniform couplings, with dimer positions $\mathbf r_i$, staggered signs $\eta_i$ and dimer Pauli operators $Z_i$, it is

\begin{equation}
 \xi_0^2=\frac{\sum_{ij}|\mathbf r_i-\mathbf r_j|^2\eta_i\eta_j\langle Z_iZ_j\rangle}
 {2d\sum_{ij}\eta_i\eta_j\langle Z_i Z_j\rangle}.
\end{equation}

\paragraph{Exchange-scale dependence in Fig.~1(b).}
The eight-spin example uses an open $2\times2$ array of dimers with uniform exchange, driven from $h_i/J=5.5$ to $h_f/J=2.5$. Upon multiplying all energies by $\lambda=J/J_0$, the isolated Schrödinger equation has the same solution at fixed $w=\hbar|\dot h|/J^2$. In common reference units $v_0=\hbar|\dot h|/J_0^2$ and $\tau_{\rm ref}=\hbar/J_0$, the dimensionless response transforms as $Y_\lambda(v_0)=\lambda^{-1}Y_1(v_0/\lambda^2)$, where $Y_\lambda=(R_{\rm qs}-R)/\tau_{\rm ref}$. The physical peak moves as $|\dot h|_{\rm p}(J)=\lambda^2 |\dot h|_{\rm p}(J_0)$, and the height in reference units varies as $\lambda^{-1}$. The numerical reference peak is $(v_{0,\rm p},Y_{1,\rm p})=(16.3922,0.000614264)$ for these endpoints. This turnover concerns a fixed finite array and the full response.

\subsection{Independent propagation and sensitivity of the slope difference}
For Fig.~3(a,b) of the Letter, the open dimer lattices are $2\times3,3\times3,3\times4,4\times6,6\times8$ for $N=12,18,24,48,96$. In units $K=\hbar=1$ the array with uniform couplings starts in the ground state at $h_i=4.2$, and the ramp ends at $h_f=3.04438-0.5v^{1/1.63}$. Here $3.04438$, $\nu=0.630$ and $z=1$ set the schedule. For $N\le24$ we solve the Schrödinger equation in the zero-magnetization subspace of the dimers. The 48-spin series has two exact points. Remaining large-array points use matrix product states (MPS) evolved using the two-site time-dependent variational principle (TDVP). At the sampled rates $\xi_0/a$ spans approximately $0.78$--$0.90$ at $N=48$ and $0.93$--$1.24$ at $N=96$. The following comparisons test Eq.~\eqref{eq:sm-work} in these finite geometries. Extracting the bulk exponent in Eq.~\eqref{eq:sm-bulk} requires separating the singular contribution in the critical scaling regime $a\ll\hat\xi\ll L$.

\paragraph{Small arrays.}
For an open two-dimer column ($N=4$) and a three-dimer L shape ($N=6$), we propagated the full physical-spin density matrix on the same schedule at nine rates $v=2^{k/4}$, $k=-4,\ldots,4$. We solve the Schrödinger equation separately and subtract the final ground-state energy to obtain the residual energy. The intradimer diagonal penalty is $5K\sum_j(m_j^2-1/2)$. Neighboring horizontal dimers have a $-K\sigma^z_{i2}\sigma^z_{j1}$ bond and vertical dimers have a $+K\sigma^z_{i1}\sigma^z_{j1}$ bond. This sign convention gives the same positive logical Ising coupling on both directions. Let $g=\Gamma\tau_0$ and $Y(g)=R_{\rm qs}/\tau_0-\langle Q\rangle_g/g$. Extrapolating $2Y(g/2)-Y(g)$ cancels the correction linear in the dimensionless dissipation rate $g$. Reducing $g$ from $10^{-3}$ to $5\times10^{-4}$ changes $p_E-p_R$ from $0.999943$ to $0.999986$ at $N=4$ and from $0.999960$ to $0.999990$ at $N=6$. The refined maximum pointwise relative errors in $Y$ are $2.14\times10^{-5}$ and $1.85\times10^{-5}$, respectively. Counts and energies are outputs of separate propagations, with no fitted amplitude.

\begin{figure}[tbp]
\centering
\includegraphics[width=0.93\linewidth]{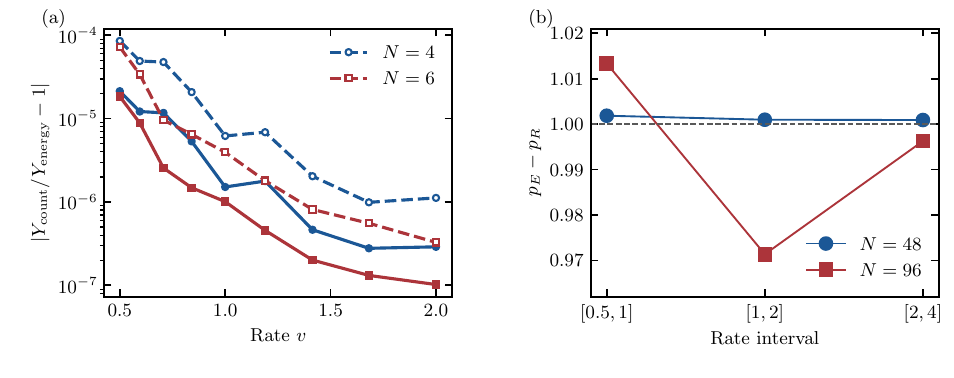}

\caption{Numerical tests of the finite-array work identity. (a) Relative difference between the dimensionless count response difference $Y$ and the independent estimate $E_{\rm exc}/(NKv)$. Dashed open symbols use $g=10^{-3}$ and $g/2$. Solid filled symbols use $g/2$ and $g/4$. (b) Exponents fitted separately to final residual energy and the count response difference on the common 48- and 96-spin rate grid. The horizontal line denotes a difference of one.}

\label{fig:sm-kz-check}
\end{figure}

\paragraph{Large arrays.}
For each size, the two observables are read from the same tensor-network trajectory. We evaluate the energy at the final time and integrate the exchange expectation over time to obtain $R$. Taking the largest available bond dimension at each rate, we refitted unweighted log slopes on the common rate grid for 48 and 96 spins. The three intervals in Fig.~\ref{fig:sm-kz-check}(b) contain four, five, and five points. Across all rates calculated for each size the largest relative differences between $E_{\rm exc}/(NKv)$ and $Y$ are $0.373\%$ and $3.77\%$, respectively. Varying the bond dimension between the two largest values available at each point changes the energy estimator by up to $28.45\%$ and $15.53\%$. The bond-dimension comparison probes tensor truncation, while the independent fits test Eq.~\eqref{eq:sm-work}. At $\Gamma\tau_0=10^{-3}$ the GME inequality holds at every time for all 29 sampled rates $v=2^{k/4}$, $k=-20,\ldots,8$, through $h/K=0.70$. Taking the minimum over these rates of the estimated lower bound on $F_{\rm id}-b$ over time gives positive lower bounds $0.0030208$, $0.0027439$, and $0.0024348$ for $N=12,18,24$, respectively. Thus GME holds at every time for each of these sampled passages. At $N=48$ the lower bound on $F_{\rm id}-b$ remains positive up to $h_f$ at $v=1,2$. Sections~\ref{sec:n96cross} and~\ref{sm:original96all} give the corresponding 96-spin entanglement tests.

\section{Oscillation frequencies of the parallel-pair count}
Figure~3(c) of the Letter keeps $h/K=3.04438$ fixed after a weak exchange pulse $\exp(-i\epsilon X)$, with $X=\sum_d(s^+_{d1}s^-_{d2}+s^-_{d1}s^+_{d2})$. This protocol measures the frequencies to which the count couples. Write $M=N/2$. On physical operators the balanced bath acts as $\mathcal L_{\rm dis}^{\dagger}O=-(\Gamma/2N)\sum_{a=x,y}[S_a,[S_a,O]]$. For $q_d=(1+\sigma^z_{d1}\sigma^z_{d2})/2$ evaluating the double commutator on the two spins gives $\mathcal L_{\rm dis}^{\dagger}q_d=(\Gamma/N)(1+X_d^{\rm phys}-2q_d)$. The Hamiltonian conserves $Q$. Consequently
\begin{equation}
 \frac{d\langle Q\rangle}{dt}+\frac{2\Gamma}{N}\langle Q\rangle
   =\frac{\Gamma}{N}(M+\langle X\rangle).
 \label{sm:kernel}
\end{equation}
For a given $\langle X(t)\rangle$, contributions to the count from earlier times $s$ decay with the kernel $\exp[-2\Gamma(t-s)/N]$. Individual spectral peaks are weighted by matrix elements of $X$.

Write $u=t/\tau_0$, $g=\Gamma\tau_0$, and $\omega_n=(E_n-E_0)/K$. To first order in the pulse area, the change under unitary evolution in $\langle X(u)\rangle$ is $-i\epsilon\langle[X(u),X]\rangle_0$. Inserting energy eigenstates and integrating Eq.~\eqref{sm:kernel} at leading order in $g$ gives
\begin{equation}
 \left.\partial_g\partial_\epsilon\langle Q(u)\rangle\right|_{0}
  =-2\sum_{n>0}\frac{|\langle n|X|0\rangle|^2}{N}
             \frac{1-\cos(\omega_n u)}{\omega_n}.
 \label{sm:freq}
\end{equation}
Completeness gives $\sum_{n>0}|\langle n|X|0\rangle|^2/N=\mathrm{Var}_0(X)/N$. This sum rule checks the weight entering the signal. For $N=12$, the lowest-frequency line with nonzero spectral weight has $\omega_1=8.55372$ and carries $52.99\%$ of the variance. The full trace uses all lines with nonzero spectral weight for $N=12,24$, Krylov-subspace time evolution for $N=48$, and two-site TDVP for the MPS for $N=96$. For $N=96$ the time records at bond dimensions 32 and 48, with dimensionless TDVP time steps 0.02 and 0.04, agree within the specified absolute tolerances for the count and its time derivative (0.0025 and 0.025) through $u=2.12$. The open symbols denote the later times at which the calculations exceed these tolerances. Spectral weights in Eq.~\eqref{sm:freq} refer to fixed exchange. The exponent in the Letter is extracted by changing the exchange ramp rate.

\section{Thermodynamic limits at fixed and increasing subsystem size}
In Fig.~4 each site of the effective square lattice is a physical dimer. Let $L_A,L_B$ denote the physical side lengths and $\ell_A=L_A/a$, $\ell_B=L_B/a$ the respective numbers of dimers per side. Attach the $\ell_A\times\ell_A$ array to one edge of the $\ell_B\times\ell_B$ lattice, with equal interface and bulk bonds. Then $N_A/N_B=(L_A/L_B)^2$. If $\ell_A=2$, the four dimers of $A$ remain at a finite distance from the interface as $L_B$ grows. If $L_A\to\infty$ with $L_A/L_B\to0$, the fraction of sites in $A$ within a fixed distance of the boundary vanishes. For bulk critical scaling in $A$ one takes $a\ll\hat\xi\ll L_A\ll L_B$.

\paragraph{Symmetric solution of the real-time mean-field equations.}
Measure energies in $K$, set $x=h/K$, and rotate the sublattice so that the effective Ising bonds are ferromagnetic. In a product-state variational description let $\langle X_d\rangle=-\cos\theta_d$ in the physical exchange convention and let $\sin\theta_d$ be the staggered longitudinal order. Relative to the symmetric solution, the energy is
\begin{equation}
 e(\theta)=x\sum_i(1-\cos\theta_i)-\sum_{\langle ij\rangle}\sin\theta_i\sin\theta_j.
 \label{sm:mf}
\end{equation}
A solution of the real-time mean-field equations initialized at $\theta_i=0$ remains at $\theta_i=0$. The quasistatic reference minimizes $e$ at each $x$. In the uniform bulk, stationarity gives $\cos\theta_{\rm eq}=x/4$ for $0\le x<4$ and $\theta_{\rm eq}=0$ above 4. At the final exchange coupling $x_f=4-v^{2/3}/2$, dividing the count-response difference by the spin fraction $N_A/N$ gives
\begin{equation}
 \frac{N(R_{A,\rm qs}-R_A)}{N_A\tau_0}
 =\frac1v\int_{x_f}^{4}\frac{1-\cos\theta_{\rm eq}}{2}\,dx
 =\frac{(4-x_f)^2}{16v}=\frac{v^{1/3}}{64}.
 \label{sm:mf-bulk}
\end{equation}
For $N_A=8$, the integrand is averaged over its four dimers after minimizing Eq.~\eqref{sm:mf} on a finite lattice approximating the half-plane. We use two boundary conditions, setting the order parameter outside the finite lattice either to zero or to its bulk equilibrium value. We test convergence with $L_B/a=24,48,64$ and respectively $94,154,240$ integration intervals in $\sqrt{4-x}$. At $v=1/8$ the values for $L_B/a=64$ span $4.2807$ to $4.2869$ in units of $10^{-5}$, whereas the uniform-bulk prediction is $0.0078125$. The $1/3$ power in Eq.~\eqref{sm:mf-bulk} describes this symmetric product-state solution at the prescribed final coupling.

\paragraph{Imaginary-time quantum Monte Carlo and a small-system comparison.}
The insets use quantum Monte Carlo (QMC) for the nondissipative effective Ising Hamiltonian with uniform couplings with Ising coupling strength $K$. A $+X$ product state in the rotated convention is projected for dimensionless imaginary time $1.5$ at $x_i=4.2$, followed by a linear imaginary-time drive to $x=3.044330$ at rate $v_{\rm im}$. The ket and its adjoint define an imaginary-time lattice, with observables measured at its midpoint. In a symmetric second-order Trotter decomposition, neighboring equal spins on slice $k$ are joined with probability $1-\exp[-(\delta_{k-1}+\delta_k)]$; equal spins on neighboring imaginary-time slices are joined with probability $1-\tanh(x_{k+1/2}\delta_k)$. Here $\delta$ is the dimensionless imaginary-time step, at most 0.05 in the main data. Flipping each connected cluster independently with probability $1/2$ samples this lattice. The probability that two sites belong to the same cluster at the midpoint of the imaginary-time evolution gives the rotated longitudinal correlation $C_{ij}$. The spatial second-moment correlation length is
\begin{equation}
 (\xi_A/a)^2=\frac{\sum_{i,j\in A}|{\bf r}_i-{\bf r}_j|^2 C_{ij}}
 {4\sum_{i,j\in A} C_{ij}},
 \qquad {\bf r}_i\ \text{in units of } a .
\end{equation}
The sums include self pairs, with minimum-image distances for lattices with periodic boundary conditions. Delete-one-chain jackknife errors are obtained by omitting each independent Markov chain in turn and recomputing the ratio of the pooled moments. For $N_A=8$, we average the three open boundary estimates at $L_B/a=12,16,20$. For increasing $N_A$, rates $1/2,1,2,4$ use the mean of periodic lattices with $L/a=36,48$. At $1/8,1/4$ we fit $\xi(L)=\xi_\infty-c(L/L_0)^p\exp[-(L-L_0)/\ell]$ to the measured lengths. The central fit uses $L_0/a=20$, $p=0.75$. Varying $L_0/a=14,20$ and $p=0,0.75,1.5$ gives the range of extrapolated values across these fits. At $v_{\rm im}=1/8$, $\xi_\infty/a=4.189\pm0.157$ (statistical error), with fit values $4.079$--$4.468$. A separate five-dimer calculation at $v_{\rm im}=1$ gives $\xi_B/a=0.296357$ from continuous imaginary-time propagation. QMC gives $0.30425(231)$ at step $0.10$ and $0.29739(484)$ at $0.05$. These comparisons test the length estimator and time discretization. The real-time count response and its rate exponent are obtained from the separate dynamics in Fig.~3.

\begin{figure}[tbp]
\centering\includegraphics[width=.82\linewidth]{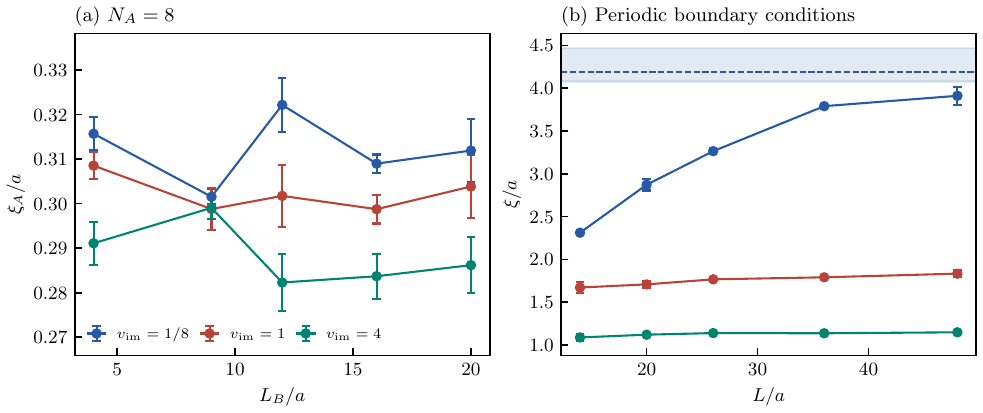}
\caption{Spatial second-moment correlation length measured after imaginary-time evolution as a function of system size. (a) Four dimers in subsystem $A$ coupled to successively larger arrays with open boundaries. (b) Square lattices with periodic boundaries at the same three rates. The horizontal axes show the number of lattice spacings per side. Bars are between-chain jackknife standard errors. The dashed line and shaded band in (b) give the central extrapolation and the range over six fit choices at $v_{\rm im}=1/8$. Comparing the finite-lattice results with the extrapolated value estimates the finite-size effects in the correlation lengths in Fig.~4 of the Letter.}
\label{sm:qmc-size}
\end{figure}

\section{Return fidelity under collective dissipation}
\label{sec:echo}
Let $P=|\psi\rangle\langle\psi|$ be the initial state, $U(t)$ the forward unitary in the absence of dissipation, and $P_t=U(t)PU^\dagger(t)$. In the squared convention the fidelity with the time-dependent ideal pure state is $F_{\rm id}(t)=\operatorname{Tr}(P_t\rho_t)$. Collective raising and lowering at equal rates give the same dissipative generator as the two Hermitian jump operators $A_a=S_a/\sqrt{N}$, $a=x,y$, each with rate $\Gamma$. In the interaction picture let $\sigma_t=U^\dagger(t)\rho_t U(t)$ and $B_a(t)=U^\dagger(t)A_a U(t)$. They obey
\begin{equation}
 \dot\sigma_t=-\frac{\Gamma}{2}\sum_a[B_a(t),[B_a(t),\sigma_t]],\qquad
 R_\psi(t)=\int_0^t\! ds\sum_a\big(\langle A_a^2\rangle_{P_s}-\langle A_a\rangle_{P_s}^2\big).
 \label{eq:s-echo-r}
\end{equation}
For an input in the antiparallel dimer sector, the mean transverse spin vanishes and each nonzero post-jump vector belongs to the subspace with exactly one parallel spin pair. The first derivative of the mean count with respect to $\Gamma$ at zero dissipation is then $R=R_\psi$. The variance integral also applies to pure inputs outside this sector.

\paragraph{A bound at nonzero dissipation rate.}
Write $f=1-\operatorname{Tr}(P\sigma_t)$ for the infidelity and $p=1-\operatorname{Tr}(\sigma_t^2)$ for the loss of purity. Using the Hilbert--Schmidt inner product, differentiation gives
\begin{align}
 p&=\Gamma\int_0^t\!ds\sum_a\|[B_a,\sigma_s]\|_2^2,\nonumber\\
 f&=\frac{\Gamma}{2}\int_0^t\!ds\sum_a
 \operatorname{Re}\operatorname{Tr}\big([B_a,P]^\dagger[B_a,\sigma_s]\big).
 \label{eq:s-purity}
\end{align}
The squared norm $\|[B_a,P]\|_2^2$ is twice the variance in $P$. Cauchy--Schwarz applied to the time integral and the sum over $a=x,y$ gives $f^2\le\Gamma R_\psi p/2$. The identity $2f-p=\|\sigma_t-P\|_2^2$ then yields $f\le\Gamma R_\psi$ and $p\le2\Gamma R_\psi$. Expanding $\sigma_s=P+O(\Gamma)$ in the integrals gives $f=\Gamma R_\psi+O(\Gamma^2)$ and $p=2\Gamma R_\psi+O(\Gamma^2)$ at fixed $t$.

\paragraph{Reversing the Hamiltonian.}
On the reverse evolution take $H_{\rm b}(s)=-H_{\rm f}(T-s)$ for $0\le s\le T$ and keep the same balanced jumps. The dissipator is self-adjoint in the Hilbert--Schmidt inner product. Thus each short step on the return is the adjoint of the corresponding forward step, and the steps occur in reverse order. If $\mathcal E$ denotes the forward channel, the return channel equals $\mathcal E^\dagger$. At any dissipation rate the overlap with the original input is therefore
\begin{equation}
 F_{\rm ret}=\operatorname{Tr}[P\mathcal E^\dagger\mathcal E(P)]
 =\operatorname{Tr}[\mathcal E(P)^2],\qquad 1-F_{\rm ret}\le 2\Gamma R_\psi(T).
 \label{eq:s-echo-purity}
\end{equation}
When the ideal state reaches $P_t$ during the reverse evolution, the accumulated variance integral from the start equals $2R_\psi(T)-R_\psi(t)$. Hence $\Gamma[2R_\psi(T)-R_\psi(t)]<1-b(t)$ at each $t$ guarantees $F_{\rm id}>b$ throughout the forward and reverse evolution. The one-way condition is $\Gamma R_\psi(t)<1-b(t)$. For a ground state in the antiparallel dimer subspace and a linear decreasing exchange ramp, write $\chi_{\rm ret}=\partial_\Gamma(1-F_{\rm ret})|_0$. The relation between the parallel spin-pair count and work gives
\begin{equation}
 \chi_{\rm ret}=2R,\qquad (\chi^{\rm qs}_{\rm ret}-\chi_{\rm ret})/\tau_0=2E_{\rm exc}^{(0)}/(NKv).
\end{equation}
The difference $(\chi^{\rm qs}_{\rm ret}-\chi_{\rm ret})/\tau_0$ therefore scales with one less power of $v$ than the residual energy. Testing a fixed pulse in place of the sign-reversed Hamiltonian requires the resulting channel to be propagated explicitly.

\paragraph{Rates that satisfy the GME criterion throughout the evolution.}
For a pure input, the bound at nonzero dissipation rate $1-F_{\rm id}\leq\Gamma R_{\psi}$ gives a sufficient condition on the driving rate. For a schedule indexed by $v$, use $u=t/\tau_0$ and define
\begin{equation}
 g_{\rm cert}(v)=\inf_{\{u:\, I_v(u)>0\}}
        \frac{1-b_v(u)}{I_v(u)},\qquad
 I_v(u)=R_{\psi,v}(\tau_0 u)/\tau_0,\qquad  g=\Gamma\tau_0 .
 \label{sm:speed}
\end{equation}
Here the infimum runs over the forward passage, with $\inf\varnothing=+\infty$. At times with $I_v=0$ the coherent state must satisfy $b_v<1$. For a given dimensionless dissipation rate $g$, the forward evolution preserves GME at every rate $v$ satisfying $g<g_{\rm cert}(v)$. For the reverse evolution replace the denominator at the corresponding forward time by $2I_v(T/\tau_0)-I_v(u)$ and take the infimum over the forward and reverse evolution. This follows pointwise from the fidelity bounds above and includes the time at which $F_{\rm id}-b$ reaches its minimum. For an input in the antiparallel dimer subspace the derivative of the mean parallel spin-pair count with respect to $\Gamma$ at $\Gamma=0$ supplies $R_{\psi,v}$. Evaluating this inequality at the rate of maximum response tests whether that protocol preserves GME.

\paragraph{Independent six-spin check.}
We built the spin operators directly on the $2^6$-dimensional physical Hilbert space, retained all density-matrix blocks coupled by the jumps whose row and column states have equal total excitation number, and integrated the master equation for the density matrix on both passages. With time in units of $\tau_0$ and energy in units of $K$, the three dimers $(0,1),(2,3),(4,5)$ form an L. The Hamiltonian is $5(Q-3/2)-Z_1Z_2+Z_0Z_4+h\sum_d X_d$, where $Z_i$ is the Pauli matrix and $X_d$ exchanges the two opposite orientations. The ground state in the antiparallel dimer subspace at $h=4.2$ is ramped to $0.2$ at $v=1$ and returned. An independent Schr\"odinger integration of the ideal ket and the variance integral gives $R/\tau_0=0.1693185842$. The DOP853 solver used relative and absolute tolerances $2\times10^{-11}$ and $4\times10^{-15}$. Table~\ref{tab:s-echo-check} gives the independently calculated return fidelities and forward-state purities at nonzero dissipation rates. The largest difference between return fidelity and purity at the end of the forward evolution over seven dissipation rates was $4.9\times10^{-14}$. The full-precision numerical values and the stand-alone solver accompany this material.
\begin{table}[htbp]
\centering
\caption{Six-spin echo under reversal of the Hamiltonian. The third column is obtained by propagating the reverse evolution. The last column is the first-order loss and also an upper bound. The inequality $1-F_{\rm ret}\le1$ supplies the tighter bound at large $\Gamma$.}
\label{tab:s-echo-check}
\begin{tabular}{rrrr}
\hline
$\Gamma\tau_0$ & $\operatorname{Tr}\rho(T)^2$ & $F_{\rm ret}$ & $2\Gamma R$ \\ \hline
0.00025 & 0.999915347 & 0.999915347 & 0.000084659 \\
0.001   & 0.999661456 & 0.999661456 & 0.000338637 \\
0.1     & 0.967038490 & 0.967038490 & 0.033863717 \\
1       & 0.733332358 & 0.733332358 & 0.338637168 \\
10      & 0.225299332 & 0.225299332 & 3.386371685 \\ \hline
\end{tabular}
\end{table}

\section{Four-atom pulse calculation and entanglement readout}
\label{sec:pulser}
Figure 5 of the Letter uses four atoms on a square of side $10.519425\,\mu\mathrm{m}$. The Hamiltonian used in Pulser includes the van der Waals interactions between all six atom pairs and the programmed drive at each site. Its eight exchange steps traverse the reference critical coupling of the two-dimensional model. It is a finite-array simulation. Both passages and the common $14.800\,\mu\mathrm{s}$ recovery pulse use $L_\pm=\sqrt{\Gamma/8}\sum_i\sigma_i^\pm$, with $\Gamma=1.24370493\times10^{-6}\,\mu\mathrm{s}^{-1}$. The short passage lasts $13.312\,\mu\mathrm{s}$. Nine pulse schedules sampled $u+\beta\sin(2\pi u)/(2\pi)$ at the eight step midpoints, with $\beta=0,\ \pm1/16,\ \pm1/8,\ \pm3/8,\ \pm3/4$. We retained schedules for which the entanglement criterion held at all sampled times of the ideal trajectory and the recovery error for every input in the closed system was below $5\times10^{-5}$. Minimizing the largest integrated forward variance across the three inputs gave $\beta=-1/16$. The duration of each pulse is retained in the supplied sequence. The longer reference protocol repeats each pulse cycle of the equally spaced protocol $2^{23}$ times, for a forward duration of $111.669149696\,\mathrm{s}$.

The Bell input is a maximally entangled pair in a fixed local basis on atoms 0 and 2, with spectators 1 and 3 in $|00\rangle$. We read $\operatorname{Tr}[(P_{02}\otimes I_{13})\rho]$ with the appropriate site ordering and test the partial transpose of the reduced pair. For the four-atom GHZ and square-graph cluster inputs, the projection and the GME witness act on the entire array. The cluster edges are $(0,1),(0,2),(1,3),(2,3)$. On the short passage and its recovery, the interval lower bounds are $0.000450$ for the Bell pair (minus the smallest partial-transpose eigenvalue), $0.100446$ for the GHZ input and $0.003890$ for the cluster input (negative expectation value of the four-party witness, rounded down). The unrounded endpoint fidelities are archived. With the common pulse the return fidelities for the shorter protocol are $0.999984669$, $0.999979140$, and $0.999978886$, respectively. For the shorter protocol we use fourth-order commutator-free unitary stepping and symmetric dissipative splitting, cross-checked by a separate QuTiP master-equation propagation using Pulser's public Hamiltonian. Replaying the supplied waveform with this independent solver reproduces the three fidelities at the end of the forward evolution and after recovery within $5.6\times10^{-8}$ and $1.9\times10^{-10}$, respectively.

For the longer reference protocol, repeated interior pulse cycles are propagated by powers of $\operatorname{Ad}_U\exp(-\Gamma K_j)$, where $K_j$ is the time integral of the negative dissipative generator per unit $\Gamma$ in the interaction picture. In the first and last pulse cycles, the calculation includes interpolation between adjacent pulses. The calculated return fidelities are $0.250000$, $0.062503$, and $0.062500$. The cumulative bound on the Hilbert--Schmidt error of replacing the time-ordered dissipative propagator by the exponential for each pulse cycle is $0.004615$. A separate contraction bound for the time-ordered dissipative propagator certifies loss of entanglement. On the traceless subspace let $k_j$ be a lower bound on the smallest eigenvalue of $K_j$ and $T_j$ the cycle time. Duhamel expansion and $\|\mathcal D/\Gamma\|_{2\to2}\le4$ bound the contraction factor of each interior pulse cycle by $c_j=1-\Gamma k_j+(4\Gamma T_j)^2/2$. Indeed, in the interaction picture the first-order operator is $I-\Gamma K_j$. On the traceless subspace its norm is $1-\Gamma k_j$ or smaller since $\Gamma\|K_j\|<1$. One further time integration bounds the remainder by $(4\Gamma T_j)^2/2$ using contractivity of the exact propagator. The remaining steps are unital and contractive. After $m$ copies per stage the distance from the maximally mixed state is bounded by
\begin{equation}
 \|\rho-I/16\|_2\le\sqrt{15/16}\prod_{j=1}^{8}c_j^{m-2}\le0.009156\qquad(m=2^{23}).
\end{equation}
This lies inside the separable ball for each fixed bipartition, of radius $1/\sqrt{16\cdot15}$~\cite{smgurvits}. The reduced two-qubit state has positive partial transpose and is therefore separable, since its smallest partial-transpose eigenvalue is at least $1/4-2\|\rho-I/16\|_2$. For a readout projector $M$ of rank $r$, the traceless part satisfies $\|M-(r/16)I\|_2=\sqrt{r-r^2/16}$. The ranks $1$ and $4$ therefore bound the four-atom fidelity by $0.071366$ and the reduced Bell fidelity by $0.265859$, including the recovery. The two columns therefore compare different evolution times at the same dissipation rate. These simulated return fidelities characterize the specified preparation and recovery protocol. The count exponent concerns the response to weak dissipation for an initial state in the antiparallel dimer subspace and a linear exchange ramp.

\paragraph{Comparison at equal evolution times.}
At the same $13.312\,\mu\mathrm{s}$ duration, the uniform and selected schedules both preserve target entanglement. For $\beta=0$ the three return fidelities are $0.999986095$, $0.999980620$, and $0.999980275$. Choosing $\beta=-1/16$ reduces the largest forward variance integral from $8.595821$ to $8.594194\,\mu\mathrm{s}$. At fixed recovery the uniform schedule gives slightly higher return fidelities. Subtracting each schedule's own infidelity in the absence of dissipation leaves a difference in dissipative loss below $3.6\times10^{-9}$ for each input. Thus evolution time, the accumulated dissipative loss, and the coherent error of the recovery pulse all affect the return fidelity. The rate exponent is obtained from the difference between the dynamic and quasistatic count responses. In particular, the large contrast of the two columns in Fig.~5 is observed when the longer protocol drives the system close to the maximally mixed state.

\section{Entanglement, parallel spin-pair count, and return fidelity in a four-spin array}
\label{sm:joint}
The same four physical spins and the same linear decrease in intradimer exchange are used for the entanglement, count, and return-fidelity observables in this test. Choose the two dimers $(1,2),(3,4)$ in a square, with
\begin{equation}
 H/K=2.5(\sigma_1^z\sigma_2^z+\sigma_3^z\sigma_4^z)
       +\sigma_1^z\sigma_3^z + x(u)X,\quad x(u)=4.2-vu,\qquad
 x_f=3.04438-\tfrac12v^{1/1.63}.
\end{equation}
The exchange ramp crosses the critical coupling of the infinite disorder-free lattice. The four-spin calculation gives the finite-array dynamics across that value. The spins start in the ground state at $x=4.2$. The collective raising and lowering rates remain equal throughout. During the echo, the Hamiltonian changes sign and the controls are applied in reverse order. For each $v=1/4,1,4$ and $g=\Gamma\tau_0=10^{-4},3\times10^{-4},10^{-3},3\times10^{-3}$, we integrate the Lindblad master equation for the $16\times16$ density matrix during the forward and return evolutions. A separate Schrödinger evolution gives the count response $R$ from the integrated expectation value of the exchange operator. For each parameter pair, we record the mean count, forward and echo infidelities, forward purity loss, and the bounds below. The final ideal energy relative to the final ground state enters the numerical check of the count--work relation.

\begin{figure}[!htbp]
\centering\includegraphics[width=.81\linewidth]{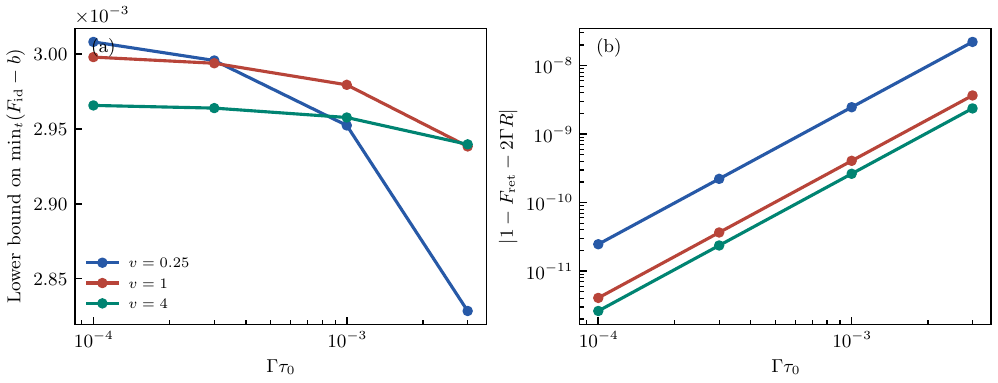}
\caption{Entanglement and fidelity for the same finite-system passages. (a) Lower bound from Eq.~\eqref{sm:jointcert} throughout the forward and reverse evolution. Positive values certify genuine four-spin entanglement throughout. (b) Absolute difference between the full echo infidelity and $2\Gamma R$ at the same three exchange ramp rates and four dissipation rates. For $v=1$, reducing $g$ from $10^{-3}$ to $10^{-4}$ reduces the difference from $4.07\times10^{-10}$ to $4.06\times10^{-12}$. Each symbol is a separate unconditioned evolution.}
\label{sm:figjoint}
\end{figure}

\paragraph{Numerical error between successive integration times.}
In the even sector use the two normalized symmetric superpositions of encoded orientations that are equal or opposite. Removing a scalar leaves the two-dimensional Hamiltonian $Z+2xX$ (here $X,Z$ are Pauli matrices in this two-state basis). If its amplitudes are $c_1,c_2$, all physical cuts splitting one dimer have largest squared Schmidt coefficient at most $1/2$. For the cut between dimers the eigenvalues of the reduced density matrix are $1/2\pm\operatorname{Re}(c_1^*c_2)$. The maximum overlap of the reference-state projector with a biseparable state and the integrand of $R/\tau_0$ are thus
\begin{equation}
 b=\tfrac12+|\operatorname{Re}(c_1^*c_2)|,\qquad
 r=\tfrac12+\operatorname{Re}(c_1^*c_2).
\end{equation}
Both functions change by at most the trace distance between two ideal states: $b$ is a supremum of projector expectations, and $0\le (M+X)/N\le 1$ in the antiparallel dimer subspace in the physical exchange convention. Denote the dimensionless one-way duration by $U$ and take an equal grid of spacing $\delta\le10^{-4}$. At grid nodes a midpoint matrix exponential has accumulated state-vector error at most $2vU\delta/4$ by Duhamel's formula. Any point is within $\delta/2$ of a node, giving an additional $\sqrt{1+4(4.2)^2}\,\delta/2$ in norm. Let $e$ be the sum of these terms with a $10^{-8}$ allowance for floating-point accumulation. Integrating the value of $r$ at the nearest grid point gives the trapezoid sum $I_\delta$ on the equal grid. Hence $R(T)/\tau_0\le I_\delta+Ue$. Eq.~\eqref{eq:s-echo-purity} and the forward fidelity bound during the forward and reverse evolution then give a lower bound on the minimum of $F_{\rm id}-b$ for the complete echo,
\begin{equation}
 m_{\min}^{\rm echo}\ \ge\ 1-\max_{j} b_j-e-2g(I_\delta+Ue).
 \label{sm:jointcert}
\end{equation}
The minimum of this lower bound across the twelve calculations is $2.8283\times10^{-3}$ (rounded down). Two integrator tolerances differing by a factor of ten change the physical observables by at most $1.2\times10^{-13}$. Across all twelve runs, the directly propagated echo fidelity differs from the purity at the end of the forward evolution by at most $2.9\times10^{-14}$.

\section{Entanglement, count response, and final residual energy for a 96-spin ramp with fixed endpoints}
\label{sec:n96cross}
\def\nPe{0.07685}
\def\nPr{-0.92500}
\def\nDiff{1.00186}
\def\nPoint{0.292}
\def\nDlow{1.00270}
\def\nRefineEn{ With six time steps, raising the bond dimension to 48 gives an exponent difference of 1.00186 and changes the count response difference by at most 0.47\%. At $v=1/8,1/4,1/2$, doubling the number of intervals at fixed $\chi=32$ changes the exponent difference fitted at those three rates from 1.00196 to 1.00049.}
\def\nRefineZh{ 固定为六个时间步，将键维数增至 48，所得指数差为 1.00186，计数响应差在各速率下的相对变化最多为 0.47\%。固定 $\chi=32$，在 $v=1/8,1/4,1/2$ 三个驱动速率上把时间区间数加倍，在这三个点拟合所得的指数差从 1.00196 变为 1.00049。}

We keep the clean open $8\times6$ lattice of dimers, the collective spin-raising and spin-lowering operators $S^\pm$ and $g=\Gamma\tau_0=10^{-3}$. A linear ramp crosses $h_c/K=3.04438$ between fixed endpoints $x_i=3.05338$ and $x_f=3.03538$, where $x=h/K$. Nine speeds $v=2^{k/4}/8$, $k=0,\ldots,8$, traverse the same interval. The state starts in the ground state of even spin-flip parity. At each rate we test for GME throughout the evolution and calculate both the count response and the final residual energy. The fixed endpoints probe the finite array close to the bulk critical coupling. The bulk exponent in Eq.~\eqref{eq:sm-bulk} additionally involves the scaling limit of the residual energy.

\paragraph{A witness covering all times and all bipartitions of the physical spins.}
In the rotated convention the paired Hamiltonian is $H/K=-\sum_{\langle ij\rangle}X_iX_j-x\sum_iZ_i$ and $M=48$. Let $c_e=\langle X_iX_j\rangle$ on a nearest-neighbor edge. In the $X$ basis the imaginary-time Trotter representation has positive ferromagnetic spatial and temporal bonds. The second Griffiths--Kelly--Sherman inequality makes an equal-slice two-spin expectation nondecreasing in each spatial bond [D. G. Kelly and S. Sherman, J. Math. Phys. \textbf{9}, 466 (1968), \href{https://doi.org/10.1063/1.1664600}{doi:10.1063/1.1664600}]. Keeping just edge $e$, and taking the continuous imaginary-time and ground-state limits, bounds $c_e(0)$ below by the isolated two-site value $c_0=(1+4x_i^2)^{-1/2}$. It follows by differentiating the two-site ground energy $-\sqrt{J^2+4x_i^2}$ with respect to $-J$ at $J=1$.

Use dimensionless time $u=t/\tau_0$. Duhamel's formula comparing the driven dynamics with the constant initial Hamiltonian bounds the norm of the difference between the two state vectors after removing the phase of the initial eigenstate, by $\int_0^u Mvs\,ds=Mvu^2/2$. The change in the expectation of a norm-one edge operator is at most twice that distance. On the present protocols $c(u)=c_0-Mvu^2$ stays positive and bounds each $c_e(u)$ from below. For a cut partitioning complete dimers, any spanning tree contains a crossing edge. The conserved even spin-flip parity decomposes the state into two local-parity sectors with probabilities $p$ and $1-p$. The crossing $X_iX_j$ exchanges them, so $|c_e|\le2\sqrt{p(1-p)}$. The largest squared Schmidt coefficient is bounded by $\max(p,1-p)$. For a cut splitting a physical dimer the orthogonal dimer orientations on the two sides have equal weights by parity, giving a largest squared Schmidt coefficient of at most $1/2$. Finally $R_\psi/\tau_0\le u$ since $0\le(M+X_{\rm phys})/N\le1$. Together the bounds give
\begin{equation}
 m_{\min}([0,u])\geq
 \frac{c(u)^2}{2(1+\sqrt{1-c(u)^2})}-g u .
 \label{sm:n96lo}
\end{equation}
The right side decreases along each passage. At the longest duration $T/\tau_0=0.144$ it is $2.0179\times10^{-4}$, rounded down. The positive bound establishes GME of the unconditional state at every time for all nine rates, independently of tensor truncation.

\paragraph{Count response and residual energy in the same evolution.}
For the count response we integrate the total jump rate divided by $\Gamma$, evaluated in the state undergoing unitary evolution. This dimensionless integrand is $(M+\langle X_{\rm phys}\rangle)/N$. The quasistatic count response is obtained separately by Simpson integration of ground-state exchange measurements at $x_i,(x_i+x_f)/2,x_f$. To calculate the residual energy we evaluate $\langle H_f\rangle$ at the final time and subtract the independently optimized ground-state energy at the same final coupling. The count fit uses $Y=(R_{\rm qs}-R)/\tau_0$, and the energy fit uses $E_{\rm exc}/(NK)$. The count response is the derivative with respect to the dissipation rate at $\Gamma=0$. Equation~\eqref{sm:n96lo} establishes GME throughout the evolution at nonzero dissipation.

We used parity-preserving finite MPS. We first optimized the ground state by density matrix renormalization group (DMRG), then used one-site TDVP with the Hamiltonian evaluated at the midpoint of each time step. At bond dimension $\chi=32$ with six evolution intervals, separate equal-weight fits of the logarithms of the nine energy and count values against $\log v$ give $p_E=\nPe$, $p_R=\nPr$, and $p_E-p_R=\nDiff$. The largest pointwise fractional discrepancy between $Y$ and $E_{\rm exc}/(NKv)$ is $\nPoint\%$. With $\chi=16$ and four intervals the fitted difference is $\nDlow$.\nRefineEn\ These effective exponents describe $1/8\le v\le1/2$ at fixed endpoint couplings. Equation~\eqref{sm:n96lo} tests GME throughout the evolution, and the two independent fits test the exponent difference.

\begin{figure}[htbp]\centering
\includegraphics[width=.81\linewidth]{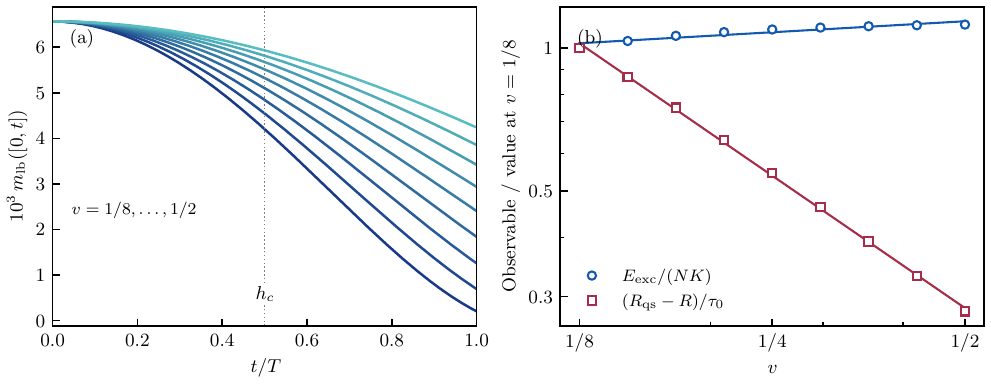}
\caption{Joint 96-spin test at fixed endpoints across the bulk critical coupling. (a) Analytic lower bound on $m_{\min}$ up to each time for nine speeds. The vertical dotted line marks $x=x_c$. (b) The final residual energy and the count response difference $Y$ are normalized to their respective readings at $v=1/8$ for display. Points show tensor-network results and lines show independent linear fits on logarithmic axes.}
\label{fig:n96cross}\end{figure}

\section{Pair-count response, final residual energy, and entanglement during the same 96-spin evolution}
\label{sm:wide96}
\newcommand{\wideBondChange}{0.01089}
\newcommand{\wideHeadroom}{0.04204}
\newcommand{\widePE}{2.02324}
\newcommand{\widePR}{1.02360}
\newcommand{\wideShift}{0.99964}

We repeated the open $8\times6$ dimer calculation on the full interval of Fig.~3 of the Letter. Each of five rates $v=2^{k/4}$ ($k=4,\ldots,8$) has the same initial coupling $h_i/K=4.2$ and the prescribed endpoint $h_f/K=3.04438-0.5v^{1/1.63}$. For each rate and bond dimension $\chi$, a single parity-preserving two-site TDVP trajectory provides (i) the exchange expectation value, (ii) all 82 nearest-neighbor correlations $\langle X_iX_j\rangle$, and (iii) the final energy evaluated with the Hamiltonian in matrix product operator (MPO) form. In the rotated dimer basis the dimensionless Hamiltonian is $-\sum_{\langle ij\rangle} X_iX_j-(h/K)\sum_i Z_i$. We measured the count integrand $(48-\sum_i\langle Z_i\rangle)/96$ at every step. Simpson integration along the trajectory gives $R/\tau_0$. The equilibrium reference $R_{\rm qs}$ uses independently optimized ground-state energies at the initial and final couplings. The final residual energy is the final Hamiltonian expectation minus the ground-state energy at the same coupling. The calculations share a ground-state reference, while the time integral and final energy expectation are evaluated separately.

\paragraph{Entanglement across all bipartitions from nearest-neighbor correlations.}
For a cut that splits an antiparallel dimer, global spin-flip parity fixes its two orientation sectors to equal weight, so the largest squared Schmidt coefficient is at most $1/2$. For a cut into whole dimers, choose a nearest-neighbor bond crossing the cut. Let $p$ be the probability of even parity in the first subsystem. Global parity correlates the even and odd sectors across the cut, so every squared Schmidt coefficient is bounded by $\max(p,1-p)$. If $i$ and $j$ lie on opposite sides, $X_iX_j$ exchanges these two sectors. Cauchy--Schwarz gives $|C_{ij}|=|\langle X_iX_j\rangle|\le 2\sqrt{p(1-p)}$. A lower bound $c$ for the magnitude on every nearest-neighbor bond therefore guarantees $1-b\ge [1-\sqrt{1-c^2}]/2$ for all cuts. The dimensionless dissipation rate is $g=\Gamma\tau_0=10^{-3}$. An energy inequality bounds the cumulative fidelity loss due to dissipation. Write $H/K=-B-xZ$, where $B$ sums the 82 Ising bonds, $Z=\sum_i Z_i$ and $x=h/K$. Define $u=t/\tau_0$ and $L(u)=\langle H(u)/K\rangle+48x(u)$. The trial state polarized along $Z$ gives $L(0)=\langle H(0)/K\rangle+48x_i\le0$ for the ground-state input. On the linear ramp, $dL/du=-v(48-\langle Z\rangle)\le0$. As $\langle B\rangle\le82$ and $x>0$, the instantaneous count integrand satisfies $(48-\langle Z\rangle)/96\le82/(96x)$. Thus the fidelity loss over the full evolution is at most $q=g[82/(96v)]\ln(x_i/x_f)$. Subtracting $q$ from the lower bound on $1-b$ gives a lower bound on $F_{\rm id}-b$. The data also give the estimate at $g=10^{-4}$ obtained using the total evolution time.

For $u=t/\tau_0$, the Heisenberg equation gives
$C_{ij}''=i\langle[\partial_u(H/K),X_iX_j]\rangle-\langle[H/K,[H/K,X_iX_j]]\rangle$.
Every Ising bond commutes with $X_iX_j$. Only the single-site exchange terms at $i,j$ enter the inner commutator. With $d_i,d_j$ their coordination numbers and $x_i=h_i/K$ the initial exchange, summing the noncommuting Pauli terms gives
$|C_{ij}''|\le B_{ij}=4v+16x_i^2+4x_i(d_i+d_j)$.
Over an interval of width $\delta u$ the exact signal differs from its linear interpolant by at most $B_{ij}\delta u^2/8$. We subtract this amount from the smaller of the two positive readings and minimize over intervals and edges. The plotted lower bound on $F_{\rm id}-b$ uses finite-$\chi$ correlation functions and includes this interpolation error. Across all five ramps and all sampled times and bonds, increasing $\chi$ from 16 to 32 changes $C_{ij}$ by at most $\wideBondChange$. If every bond correlation at $\chi=32$ is reduced by $\wideHeadroom$, the lower bound on $F_{\rm id}-b$ reaches zero for at least one drive rate. This comparison quantifies the sensitivity of the numerical witness to errors in the bond correlations evaluated at discrete times.

\begin{figure}[htbp]
\centering\includegraphics[width=.88\linewidth]{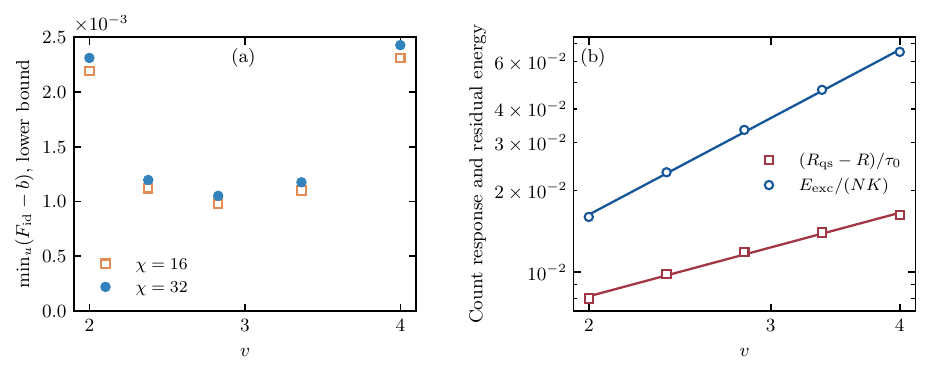}
\caption{Dynamics of the 96-spin array for $2\le v\le 4$. (a) Minimum of the estimated lower bound on $F_{\rm id}-b$ from the 82 bond correlations, including time interpolation error and fidelity loss under collective dissipation. The two symbol sets show bond dimensions 16 and 32. The lowest and highest rates use a finer time grid ($\delta u\le0.024$) than the three interior rates ($\delta u\le0.035$), so their interpolation error bound is smaller. (b) Independent $\chi=32$ estimates of the pair-count response difference and final residual energy at the same five speeds. Straight lines are separate, unweighted log--log fits over $2\le v\le4$. The slopes are $p_R=\widePR$ and $p_E=\widePE$; their difference is $\wideShift$.}
\label{fig:wide96}
\end{figure}

\paragraph{Short-time analytical bound for ramps starting at $h_i/K=4.2$.}
The initial ground state at $h_i/K=4.2$ has $c_e(0)\ge(1+4\times4.2^2)^{-1/2}$ on each edge by the same ferromagnetic comparison used in Sec.~\ref{sec:n96cross}. An independent bound on the subsequent exact evolution follows from locality. Write $V=-\sum_i Z_i$ in the rotated dimer basis and let $\tau_s$ denote Heisenberg evolution at the initial coupling. Differentiation of $\langle\tau_{u-s}(X_iX_j)\rangle_{\psi_v(s)}$ bounds the change of the edge correlation by $v\int_0^u s\|[V,\tau_{u-s}(X_iX_j)]\|\,ds$. In the interaction picture of the onsite field all bond terms have norm one and retain their two-site support. Let $C_e(s)$ bound the commutator with $V$ for a unit-norm observable on edge $e$. The initial bound is $4$. Integrating the Heisenberg commutator equation and using the Jacobi identity gives $C_e(s)\le4+2\sum_{f:\, f\cap e\ne\varnothing}\int_0^s C_f(r)\,dr$. At most seven bonds meet $e$, including $e$ itself. Iteration gives $C_e(s)\le4\exp(14s)$, hence the following uniform lower bound,
\begin{equation}
 c_e(u)\ge c_e(0)-\frac{4v}{14^2}\big(e^{14u}-1-14u\big).
 \label{sm:n96wideprefix}
\end{equation}
Inserting this expression in the bounds for all bipartitions and for fidelity loss of Eq.~\eqref{sm:n96lo}, with $g=10^{-3}$, gives a strictly positive lower bound on $F_{\rm id}-b$ over at least the first $11.93\%$ of the evolution at $v=2$ and the first $15.24\%$ at $v=4$ (endpoint fractions rounded down). This short-time bound is independent of tensor truncation. Estimates over the full duration also depend on the numerical errors in the bond correlations. As an independent check of the initial MPS approximation we contracted $\|(H_i-\langle H_i\rangle)\psi_\chi\|/K$. This gives $0.77865$, $0.13208$, and $0.02885$ at $\chi=16,32,48$. For a nondegenerate ground state, a lower bound on the distance between the trial energy and the excited-state spectrum converts this residual into an upper bound on the norm of the component orthogonal to the ground state.

\section{Entanglement, pair-count response, and final residual energy at twelve drive rates in the 96-spin array}
\label{sm:original96all}
\newcommand{\fullR}{1.2804}
\newcommand{\fullE}{2.2688}
\newcommand{\fullGap}{0.9884}
\newcommand{\fullRF}{1.3052}
\newcommand{\fullEF}{2.2536}
\newcommand{\fullGapF}{0.9483}
\newcommand{\fullRW}{1.0236}
\newcommand{\fullEW}{2.0232}
\newcommand{\fullGapW}{0.9996}
\newcommand{\fullMargin}{8.328\times10^{-4}}
\newcommand{\fullStress}{6.573\times10^{-4}}
\newcommand{\fullMarginHi}{8.351\times10^{-4}}
\newcommand{\fullGateSlow}{4.675\times10^{-4}}
\newcommand{\fullGateSlowHi}{4.574\times10^{-4}}

The twelve speeds used in Fig.~3 are $v=2^{k/4}$ for $k=-4,-2,-1,0,1,2,3,4,5,6,7,8$. Every run starts at $h_i/K=4.2$, crosses the bulk critical coupling $h_c/K=3.04438$, and ends at $h_f/K=3.04438-0.5v^{1/1.63}$. The slowest and fastest ramps end at $2.7176$ and $1.8740$, respectively. The two balanced collective channels have $\Gamma\tau_0=10^{-3}$ for the entanglement test. The count response is the derivative of the expected parallel-pair count with respect to the dissipation rate at $\Gamma=0$, with the drive rate, endpoints, and initial state held fixed.

\begin{figure}[htbp]\centering
\includegraphics[width=.90\linewidth]{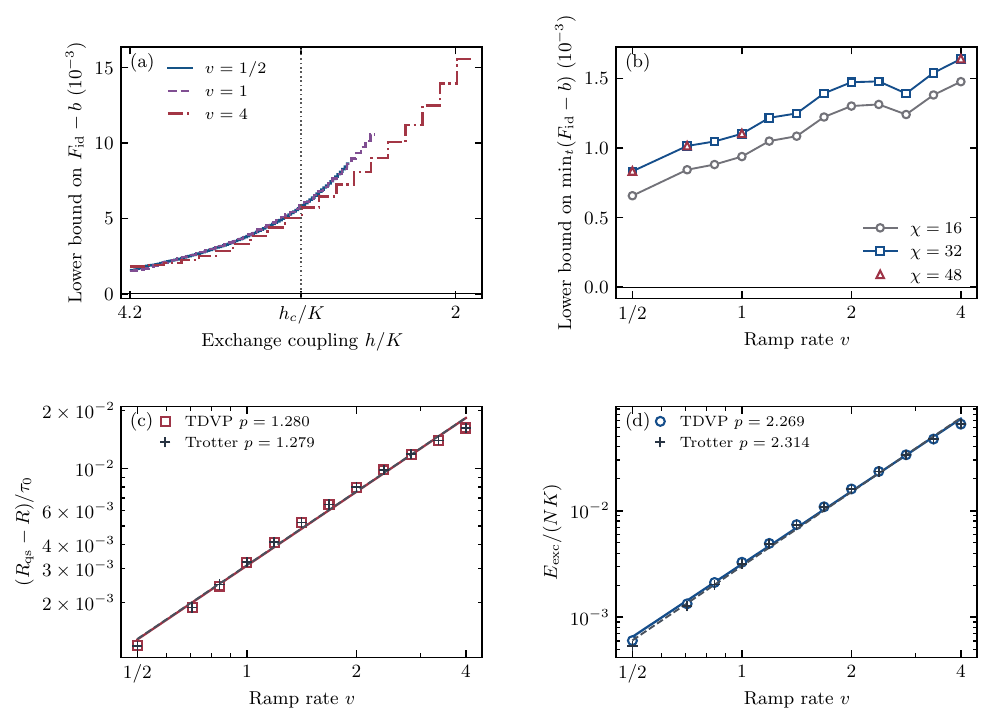}
\caption{Dynamics of the 96-spin array for linear exchange ramps starting at $h_i/K=4.2$. (a) Numerical lower estimate of $F_{\rm id}-b$ on each time interval for three speeds, plotted against the decreasing exchange. The dotted line marks the bulk critical coupling. Every step spans the interval between consecutive time nodes. (b) Minimum over the whole passage at all twelve speeds. Triangles show additional bond-dimension-48 results. (c) Count response differences $(R_{\rm qs}-R)/\tau_0$ obtained by integrating triplet probabilities in the reference and driven states. (d) Final Hamiltonian expectation minus the ground-state energy at the final coupling. Panel (a) uses the exchange coupling in each interval and the bound on fidelity loss up to its end. Panel (b) uses the initial coupling and the upper bound on fidelity loss over the entire evolution. Each pair of data points in (c,d) uses the same ramp; open symbols show the time-dependent variational calculation, crosses show the independently extrapolated gate calculation, and lines give their respective equal-weight fits.}
\label{fig:wide96all}
\end{figure}

\paragraph{Entanglement along the full interval.}
To track all twelve passages we used a second numerical propagation, starting from the open-boundary DMRG ground state. A symmetric second-order Suzuki--Trotter decomposition applies half the transverse rotation at the exchange coupling at the time-step midpoint, all spatial $XX$ gates, and the other half rotation. The spatial terms commute. Swaps bring each pair together and restore the initial site order. Each gate update retains the largest singular values in the combined parity sectors. At every node we contract all 82 bond expectations and the 48 local triplet probabilities. The time step is at most $0.032\tau_0$. Combining the interpolation bound of Sec.~\ref{sm:wide96} with the bound on fidelity loss under collective dissipation gives a positive numerical lower bound on $F_{\rm id}-b$ throughout the evolution at every rate [Fig.~\ref{fig:wide96all}(a,b)]. At bond dimension 32 the smallest is $\fullMargin$, at $v=1/2$. To measure sensitivity, at each time and bond we subtract the absolute change between bond dimensions 16 and 32 before repeating the interpolation and minimization. The smallest lower bound in this test is $\fullStress$. Both calculations include cuts separating whole dimers and cuts through a physical dimer. These bounds combine a continuous-time inequality with tensor-network estimates at the time nodes. The analytic bound in Sec.~\ref{sec:n96cross} holds throughout the ramp from $h_i/K=3.05338$ to $h_f/K=3.03538$ independently of tensor truncation.

\paragraph{Quasistatic count response and fits of the count response and energy exponents.}
The quasistatic reference can be determined directly from the dimer triplet populations. For each exchange coupling we measure the triplet population $n_i^{\mathrm t}=(1-\langle Z_i\rangle)/2$ on each of the 48 dimers. A single collective jump makes one parallel pair. Consequently, in units of $\tau_0$ the quasistatic count response is
\begin{equation}
 \frac{R_{\rm qs}}{\tau_0}
 =\frac{1}{48v}\int_{h_f/K}^{4.2} \sum_{i=1}^{48} n_{i,\rm gs}^{\mathrm t}(x)\,dx .
 \label{sm:wide-static-readout}
\end{equation}
We integrate the equilibrium populations using piecewise cubic Hermite interpolation that preserves monotonicity. A separate time quadrature uses the populations along each driven trajectory. Their difference gives $Y=(R_{\rm qs}-R)/\tau_0$. The final Hamiltonian expectation and its ground-state reference supply $E_{\rm exc}/(NK)$ independently. We fit the logarithms of these two signals separately, with equal weight at the same ramp rates. The fit to all twelve rates uses the two-site variational data at the largest bond dimension calculated for each rate ($48$ at the two lowest speeds, $32$ at the other ten). Keeping bond dimension 32 throughout gives a separate estimate of sensitivity to the propagation.

\begin{center}\begin{tabular}{lrrr}\toprule
Rates and variational data & $p_R$ & $p_E$ & $p_E-p_R$\\\midrule
$1/2\le v\le4$, highest available & \fullR & \fullE & \fullGap\\
$1/2\le v\le4$, fixed $\chi=32$ & \fullRF & \fullEF & \fullGapF\\
$2\le v\le4$, refined, $\chi=32$ & \fullRW & \fullEW & \fullGapW\\\bottomrule
\end{tabular}\end{center}
The last row repeats both count integrals for the independently refined five-speed runs of Sec.~\ref{sm:wide96}. At the slow end the integrated responses $R_{\rm qs}$ and $R$ are close and their difference is sensitive to the numerical propagation. For example, at $v=1/2$ the gate evolution at $\chi=32$ and $48$ gives $Y=\fullGateSlow$ and $\fullGateSlowHi$ using the static count integral. The corresponding lower estimates of $F_{\rm id}-b$ from nearest-neighbor correlations are $\fullMargin$ and $\fullMarginHi$. For the swap-based gates at fixed $\chi=32$ and step at most $0.032\tau_0$, the full-range slope difference is $0.645$, compared with $0.948$ from the variational propagation at the same bond dimension. This discrepancy is largest in the small count response difference at low ramp rates. The table reports effective slopes of this finite array. Extracting the bulk scaling exponent in Eq.~\eqref{eq:sm-bulk} further requires that the lattice spacing, freeze-out correlation length, and system size satisfy $a\ll\hat\xi\ll L$.

\paragraph{Independent evolution with two-dimer interaction gates.}
In the rotated dimer basis all $X_iX_j$ terms commute during the bond part of a symmetric time step. Each of the 82 bonds, including a bond spanning different rows in the matrix-product ordering, is applied as an operator with two product terms
\[
 e^{i\delta u X_iX_j}=\cos(\delta u)I+i\sin(\delta u)X_iX_j .
\]
Both half steps for the single-site term use the exchange coupling at the time-step midpoint. We move the global orthogonality center to the first site, multiply the two-term operator on the interval of the MPS, bring the enlarged right tensors into canonical form by QR factorization, and sweep left to right, truncating the Schmidt spectrum at each MPS bond. The register keeps its original site order. At fixed time step an untruncated four-effective-spin implementation agrees with dense products of the same gates within $1.1\times10^{-15}$ in state-vector norm. Against continuous Schr\"odinger propagation of a linear ramp, 16, 32 and 64 intervals give errors $1.48\times10^{-3}$, $3.68\times10^{-4}$ and $9.20\times10^{-5}$. Applying a whole zero-duration layer to the original 96-atom ground-state approximations at $\chi=16,32$ changes every bond reading by less than $4.3\times10^{-15}$.
To estimate $F_{\rm id}-b$ at nonzero dissipation, we use the same nearest-neighbor correlations and time interpolation as in the variational calculation. Tensor contraction gives the expectation of the final Hamiltonian. We integrate the instantaneous dimer triplet populations to obtain $R$ and the independently sampled equilibrium triplet populations to obtain $R_{\rm qs}$ at matching $\chi$. At $\chi=32$ we fit both observables on each of two grids and repeat the fits after second-order Richardson extrapolation at each rate. For an observable $A$, the extrapolated estimate is $A_b+(A_b-A_c)/[(\delta u_c/\delta u_b)^2-1]$. At the two lowest rates we also use a third, finer time grid to check the convergence order and its sensitivity to tensor truncation.

The table compares effective slopes on identical sets of ramp rates. Here $\Delta p=p_E-p_R$, $n_v$ counts ramp rates, $b$ labels the baseline grid, and $0$ labels extrapolation on the same two meshes at each ramp rate. Column $1$ uses the finer pair of meshes wherever a third mesh is available ($v=0.5,\,2^{-1/2},\,4$). On the coarsest mesh the count response differences at the two lowest rates are negative. At $v=0.5$, successive meshes give $Y=-0.001956,\ 0.0003964,\ 0.0009469$, whereas each of $R/\tau_0$ and $R_{\rm qs}/\tau_0$ is close to $0.076$. Subtracting these two responses increases the relative time-discretization error in $Y$. At the three rates with an additional time grid the observed orders for $Y$ are $2.09$, $2.11$, and $2.13$; changing the mesh pair changes its extrapolation by $3.94\%$, $2.43\%$, and $0.064\%$, respectively. The corresponding observed orders for energy are $3.38$, $2.91$ and $1.83$.
\begin{center}\small
\begin{tabular}{crrrrrr}\hline
$v$ & $n_v$ & $\Delta p_{b}$ & $p_{E,0}$ & $p_{R,0}$ & $\Delta p_{0}$ & $\Delta p_{1}$ \\\hline
$[0.5,4]$ & 12 & 0.649 & 2.314 & 1.279 & 1.036 & 1.010 \\
$[0.5,1]$ & 4 & -0.371 & 2.572 & 1.457 & 1.114 & 0.985 \\
$[1,2]$ & 5 & 0.841 & 2.325 & 1.302 & 1.023 & 1.023 \\
$[2,4]$ & 5 & 0.972 & 2.025 & 1.021 & 1.004 & 1.005 \\
\hline\end{tabular}
\end{center}

On the baseline mesh the minimum estimated lower bound on $F_{\rm id}-b$ over all twelve trajectories is $8.33\times10^{-4}$. At $v=0.5$, increasing $\chi$ from 32 to 48 and using the respective equilibrium population grids changes the final residual energy by $3.09\%$ and the count response difference by $13.05\%$. At $v=4$ these changes are $-0.059\%$ and $-0.065\%$. The exponent difference fitted over $0.5\le v\le4$ is less sensitive to the time step than the count response difference at the lowest rate.

\section{Quenched disorder and observation-time dependence of SDW, SG, and QD correlations}
\label{sm:disorderscan}
We repeated the order measurements in Fig.~2(a) in the same twelve-atom array with open boundaries. The dimensionless longitudinal exchange on each bond is $j_z+\zeta_{ij}$. Its disorder average is $j_z$, and the seven bond offsets $\zeta_{ij}$ are independent and uniform on $[-1,1]$. During the first three stages of preparation we hold $j_z$ constant, ramp the transverse exchange with the time dependence specified above, and read out at $t_1/\tau_0=2.891203$ and $t_2/\tau_0=3.156640$. The original path has $j_z=0.775$. We used 23 values $j_z=0.500,0.525,\ldots,1.050$. Two independent batches of 512 quenched samples use the same random bonds across settings within each batch. This pairing preserves the covariance of neighboring points. The 12 original samples serve separately to reproduce the archived values.

\paragraph{Staggered correlations, squared spin correlations, and spin autocorrelation.}
The average staggered correlation over distinct sites gives $s$. The corresponding average of the squared correlations is $o=\sum_{i<j}\langle Z_i Z_j\rangle^2/15$. For independent replicas 1 and 2 prepared with the same disorder, each squared correlation equals $\langle O_iO_j\rangle$ with $O_i=Z_i^{(1)}Z_i^{(2)}$ the local overlap. Holding the Hamiltonian fixed, measure the dimer orientation $Z_i$ twice on the same realization and average the product of the two outcomes over sites and lag. For two successive projective measurements of $Z_i$, the mean product equals the symmetrized autocorrelation $\langle\{Z_i(\tau),Z_i(0)\}\rangle/2$ before the site and delay averages. For a delay interval $I=[l,3l]$ call its disorder average $\overline C_I$. Use $l=2,4,8,16,32$ in units of $\tau_0$ and take $c$ to be the smaller mean on $[l,3l]$ and $[2l,6l]$. Thus the original comparison ends at lag 12 and the longest ends at 96. In the paired subspace $Z_i$ reverses parity under global spin flip. Exact diagonalization of the two 32-dimensional parity blocks gives the mean on each interval using the factor $e^{i\omega(l+3l)/2}\operatorname{sinc}[\omega(3l-l)/2]$ for a difference $\omega$ of dimensionless eigenenergies, with $\operatorname{sinc}x=\sin(x)/x$. Halving the step of the order-15 propagation during preparation changed the two readouts by less than $1.2\times10^{-13}$ in 48 checks. Independent evaluation of the 12 archived draws at $j_z=0.775$ reproduced the observables at both original measurement times to $6.8\times10^{-14}$.

Subtracting squared distances to the three reference points gives the following criteria in terms of measurable correlations,
\begin{align}
 {\rm SG}:&\quad \bar s<\tfrac12,\quad \bar o+c>1,\qquad
 {\rm SDW}:\quad \bar s>\tfrac12,\quad \bar s+\bar o+c>\tfrac32,\nonumber\\
 {\rm QD}:&\quad \bar o+c<1,\qquad \bar s+\bar o+c<\tfrac32 .
 \label{sm:regimecontrast}
\end{align}
For this finite array the SG label denotes spin-glass correlations satisfying the stated criteria, with frustrated plaquettes present in the disorder ensemble. As $j_z$ increases, an interval satisfies the SG criteria if $\bar o+c$ exceeds 1 before $\bar s$ reaches $1/2$. At fixed preparation, the equal-time observables $s$ and $o$ remain unchanged as the delay increases. Decay of the spin autocorrelation $c$ can reverse the order in which the two thresholds are reached.

\begin{figure}[!htbp]
\centering\includegraphics[width=.90\linewidth]{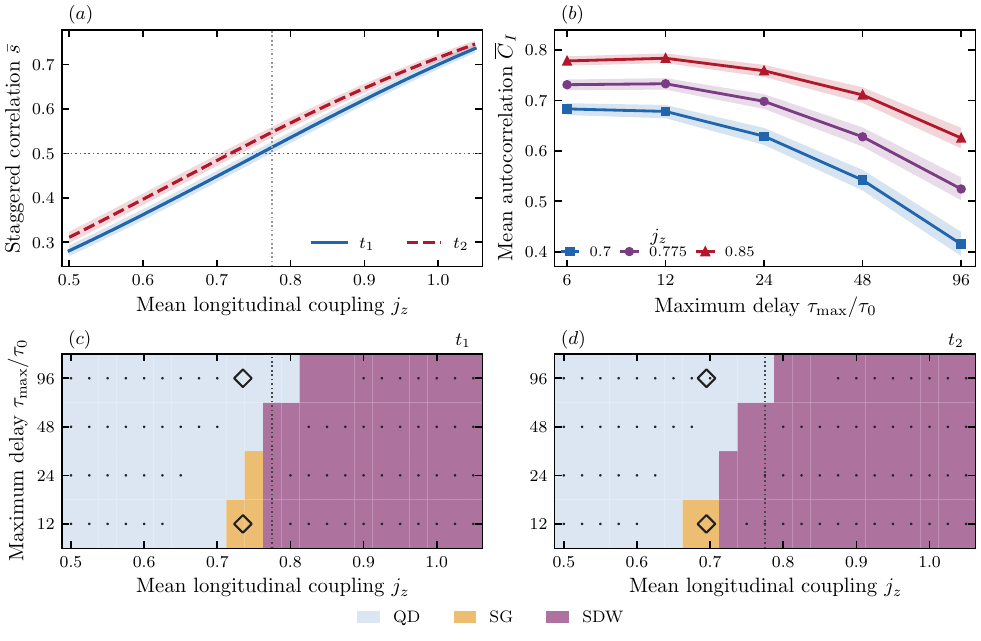}
\caption{Classification of twelve-spin correlations as a function of mean longitudinal exchange and observation delay. (a) The staggered correlation at the two preparation times. The dotted lines locate $j_z=0.775$ and $\bar s=1/2$. (b) Spin autocorrelation at fixed Hamiltonian after preparation at $t_2$, averaged over $[\tau_{\max}/3,\tau_{\max}]$. Shading in (a,b) gives pointwise 95\% paired-bootstrap intervals. (c,d) Classification according to Eq.~\eqref{sm:regimecontrast} for 1,024 independent realizations. Each row uses the two delay intervals, with the larger upper limit indicated on the vertical axis. Small black dots identify assignments that also hold with $\Gamma\tau_0=10^{-3}$ after including the bound on dissipation and the simultaneous confidence intervals. Open diamonds mark settings with independent confirmation at both short and long delays under nonzero dissipation. The vertical dotted line locates the original coupling.}
\label{sm:figdisorderplus}
\end{figure}

At $t_2$ a maximum delay of $12\tau_0$ gives an SG interval from $j_z=0.6623$ to $0.7184$. Paired resampling of 1,024 whole disorder draws (4,096 resamples) gives 95\% confidence intervals $[0.6427,0.6815]$ and $[0.7039,0.7325]$ for its two ends, using linear interpolation between adjacent grid points. Interpolating the two 512-draw batches separately gives $0.7180$ and $0.7189$ for the SG--SDW crossing. With a maximum delay of 96, QD borders SDW at $0.7810$ $[0.7660,0.7958]$. At $t_1$ the SG--SDW boundary at a maximum delay of $12\tau_0$ and the QD--SDW boundary at $96\tau_0$ are $0.7589$ $[0.7445,0.7731]$ and $0.8039$ $[0.7889,0.8181]$. At both readouts all 4,096 resamples have a finite SG interval at maximum delays 12 and 24. At maximum delays 48 and 96 each resample instead crosses directly from QD to SDW. These crossing values refer to the stated twelve-spin preparation and observation times.

At the original $j_z=0.775$, the ensemble average satisfies the SDW criteria at both preparation times for a maximum delay of $12\tau_0$ with bootstrap frequencies 0.987 and 1.000. At a maximum delay of $96\tau_0$, the point estimates satisfy the QD criteria with frequencies 1.000 and 0.780. At $t_2$, for example, $\bar s=0.5480$ and $\bar o=0.4106$, while $\overline C_{[2,6]}-\overline C_{[32,96]}=0.2068$ $[0.1904,0.2228]$. At $t_1$, the original twelve realizations and the enlarged ensemble give different estimates of the disorder-averaged correlations and hence different classifications.

\paragraph{Collective raising and lowering at equal rates.}
For the experimental orientation measurement extend $Z_i$ to $\sigma^z_{i1}$ outside the paired sector. At $g=\Gamma\tau_0$, the trace distance between the dissipative and ideal states after a duration $u=t/\tau_0$ is bounded by $D_u=\beta g u$, where $\beta=(12+\sqrt{264})/24$ follows by maximizing the bound on the dissipative generator in the antiparallel dimer subspace above. This applies to all paired initial states by convexity. The spectral range of the operator for the mean staggered correlation between different sites is $6/5$. The two-replica operator $\sum_{i<j}O_iO_j/15$ for the mean squared spin correlation has the same spectral range, and the trace distance of product copies is bounded by twice the one-copy distance. The respective errors in $s$ and $o$ are therefore at most $1.2D_u$ and $2.4D_u$. To bound the error in the spin autocorrelation, write $\{Z,\rho\}/2=P_+\rho P_+-P_-\rho P_-$ with $P_\pm=(1\pm Z)/2$. The two subnormalized post-measurement states from an ideal paired input are paired and their traces sum to one. Contractivity of the measurement with its outcome recorded bounds the initial error by $2D_u$. A further evolution for a dimensionless time $w$ contributes at most $2\beta g w$. For a delay interval $I$ the total error in the mean autocorrelation is at most $2\beta g(u+\overline w_I)$.

For Fig.~\ref{sm:figdisorderplus}(c,d) we added these physical bounds to a simultaneous 95\% bootstrap band over all three contrasts, 23 couplings, two readouts and four pairs of delay intervals (maximum standardized deviation). At 142 of the 184 parameter points, the same criteria hold under continuous dissipation, including 59 QD and 83 SDW assignments. The 42 remaining cells locate the region where the combined uncertainty includes a classification boundary. Numerical uncertainties, individual draws, interpolated boundaries and the bound on dissipation for each criterion accompany the figure.

\paragraph{Independent tests at short and long observation times under dissipation.}
From the 1,024-draw scan we selected $j_z=0.735,0.740,0.745$ at $t_1$ and $j_z=0.695,0.700,0.705$ at $t_2$ for a separate confirmation. Three new independent batches of 4,096 draws (12,288 in total) were shared across the six settings. On each draw we evaluated five contrasts. For the SG test with maximum delay $12\tau_0$ these were $1/2-s$, $o+C_{[2,6]}-1$, and $o+C_{[4,12]}-1$. For the QD test with maximum delay $96\tau_0$ they were $1-o-C_{[32,96]}$ and $3/2-s-o-C_{[32,96]}$. Positivity of the latter two is sufficient because the smaller of two means over the specified delays enters Eq.~\eqref{sm:regimecontrast}. We formed two-sided Student $t$ intervals for the 30 means, using a Bonferroni adjustment for simultaneous 95\% coverage in the large-sample approximation, then subtracted each bound on the error due to dissipation above. All five lower endpoints were positive at $(t_1,0.735)$, $(t_2,0.695)$ and $(t_2,0.700)$. For example, at $(t_2,0.695)$ the smallest lower confidence bounds in the tests at short and long delays were $0.0048$ and $0.0379$, respectively (rounded down). The same state preparation and bath strength therefore give spin correlations satisfying the SG criteria up to a maximum delay of $12\tau_0$ and the QD criteria at a maximum delay of $96\tau_0$. Figure~\ref{sm:figdisorderplus}(a) shows that the staggered order is measured before the added delay. The decay of the spin autocorrelation with delay changes the classification of this finite array.

\bibliographystyle{apsrev4-2}
\bibliography{references-sm}